\pdfoutput=1
\documentclass[a4paper,11pt]{article}

\usepackage[margin=2.5cm]{geometry}
\usepackage[T1]{fontenc}
\usepackage{lmodern}
\usepackage{amsmath, amssymb}
\usepackage{amsthm}
\usepackage[english]{babel}
\usepackage{parskip}
\usepackage{setspace}
\usepackage{graphicx}
\usepackage{booktabs}
\usepackage{tikz}
\usepackage[authoryear,round]{natbib}
\usepackage[hidelinks]{hyperref}

\newtheorem{theorem}{Theorem}
\newtheorem{proposition}{Proposition}
\newtheorem{lemma}{Lemma}
\newtheorem{example}{Example}
\theoremstyle{definition}
\newtheorem{definition}{Definition}

\renewcommand{\P}{\mathbb{P}}
\newcommand{\E}{\mathbb{E}}

\title{Test martingales for right-censored data}

\author{Dante de Roos\textsuperscript{1,*} \and Tijn Jacobs\textsuperscript{2,*}}

\date{\small
\textsuperscript{*}Both authors contributed equally.\\[1ex]
\textsuperscript{1}Centrum Wiskunde \& Informatica, Amsterdam, The Netherlands; \texttt{dante.de.roos@cwi.nl}\\
\textsuperscript{2}Department of Mathematics, Vrije Universiteit Amsterdam, Amsterdam, The Netherlands; \texttt{t.jacobs@vu.nl}\\[2ex]
\normalsize\today}

\begin{document}

\maketitle

\begin{abstract}
We develop a class of two-sample tests for the equality of hazards with right-censored data that can be used to target both proportional and nonproportional hazard alternatives. 
The tests are based on test martingales and are valid at every sample size. 
We completely characterize all test martingales for this problem. 
Specifically, all test martingales arise from a predictable weight process, which can be chosen to target alternatives of interest. 
The power of the tests tends to one under mild regularity assumptions. 
We derive the optimal weight against any specific alternative and work out two examples: delayed treatment effects and crossing hazards. 
We study the power of the proposed tests through simulations and apply the tests to the VITAL trial which aims to detect a late treatment effect of vitamin D on cancer death.
\end{abstract}


\section{Introduction}
\label{s:intro}

The log-rank test is the standard method for comparing survival between two groups with right-censored data.
It is asymptotically most efficient under proportional hazards~\citep{schoenfeld1981}.
It nevertheless has two major limitations.
The first limitation concerns validity: the type I error can exceed the nominal level in small samples.
The test replaces the unknown exact null distribution by a normal approximation that holds only asymptotically.
The test also controls the type I error only at a single prespecified analysis time.
Every additional look at the data inflates the type I error.
The second limitation concerns power: the test has reduced efficiency against alternatives with nonproportional hazards.
The hazards of the two groups are nonproportional when their ratio varies over time.
Delayed treatment effects~\citep{chen2013immuno} and crossing hazards~\citep{dormuth2022crossing} are two important examples.
Under a delayed effect the early events carry no information about the treatment and dilute the late differences.
Under crossing hazards the early and late differences have opposite signs and cancel.
The most powerful weight depends on the shape of the hazard ratio over time~\citep{schoenfeld1981}, which is rarely known in advance.

None of the available alternatives to the log-rank test resolves these limitations simultaneously.
Weighted log-rank tests of the Fleming--Harrington class offer some flexibility by emphasizing early or late events~\citep{harrington1982class}.
These tests require a weight chosen in advance and are valid only asymptotically.
Combination tests such as MaxCombo combine several Fleming--Harrington statistics and gain power under nonproportional hazards~\citep{lee2007versatility}.
Their validity is asymptotic, and they can reject the null hypothesis in favor of a treatment with uniformly inferior survival~\citep{magirr2023maxcombo}.
Permutation and exact versions of the log-rank test improve the type I error control in small samples~\citep{ditzhaus2020more}.
Group sequential designs allow interim analyses~\citep{jones1979sequential} but rely on the same normal approximation.
The anytime-valid log-rank test~\Citep{terschure2024anytime} is valid in finite samples and at data-dependent stopping times, but it is targeted specifically at proportional hazards.

We construct a class of tests that address both limitations.
The tests are based on test martingales~\citep{ramdas2023gametheoretic}.
A test martingale is a nonnegative martingale with initial value one under the null hypothesis.
Ville's inequality bounds the probability that a test martingale ever exceeds $1/\alpha$ by $\alpha$~\citep{ville1939}.
A test that rejects as soon as the test martingale exceeds $1/\alpha$ is therefore valid at every sample size.
The guarantee holds even if the analyst inspects the data after every event and stops at a data-dependent stopping time.
Test martingales are a special case of e-processes~\citep{ramdas2022testing}.
E-processes are the basis of a well-developed and rapidly growing framework for hypothesis testing~(\citealp*{grunwald2024safe}; \citealp{ramdas2023gametheoretic}).

Each test in the class is defined by a predictable weight process.
The choice of this weight addresses the second limitation: the weight determines the power of the test and does not affect its validity.
We derive the oracle weight for a given alternative and give conditions under which the power of the test tends to one.
The oracle weight induces a test martingale that is growth-rate optimal among all test martingales.
Under proportional hazards it yields the anytime-valid log-rank test.
The oracle weight requires a hazard ratio that is rarely known in advance.
We therefore use mixtures and plug-in estimates: mixtures encode clinical knowledge through a mixture distribution, whereas plug-in estimates learn the hazard ratio from the past data.
Neither approach affects the type I error guarantee.
We derive the oracle weights and the mixtures for delayed treatment effects and crossing hazards.

The counting-process formulation of survival analysis is a well-developed martingale framework~\citep{andersen1993statistical}.
We connect this framework directly to test martingales: we weight the difference of the Nelson--Aalen estimators and take its stochastic exponential.
The weighted stochastic exponential is a test martingale because the difference is a martingale under the null hypothesis.
This holds for every predictable weight for which the stochastic exponential is nonnegative.
We show in the two-sample problem that the converse also holds: every test martingale for the null hypothesis arises from some predictable weight process.
The design of a test therefore reduces to the choice of the weight.
The same construction applies to other counting-process martingales and could yield test martingales for competing risks, stratified tests and multistate models.

We compare the tests with the log-rank test, MaxCombo and the anytime-valid log-rank test in simulations and in the VITAL trial~\citep{manson2019}.
VITAL tested daily supplements of vitamin D and of marine omega-3 fatty acids.
We study only the effect of vitamin D on death from cancer.
The log-rank test does not reject the null hypothesis at level 0.05.
Our mixture test rejects it without a large-sample approximation or a prespecified analysis time.

\section{A framework for tests with censored data}
\label{s:framework}

\subsection{Setup and null hypothesis}
\label{s:setup}

We consider two groups of right-censored time-to-event observations.
The control group ($j=1$) contains $n_1$ subjects and the treatment group ($j=2$) contains $n_2$ subjects.
We denote the event time and the censoring time of subject~$i$ in group~$j$ by $T_{ij}$ and $C_{ij}$.
We observe the follow-up time $\widetilde{T}_{ij}:=\min(T_{ij},C_{ij})$ and the event indicator $\delta_{ij}:=\mathbf{1}\{T_{ij}\le C_{ij}\}$.
The event times are independent, and the event times in group~$j$ are identically distributed with hazard $\alpha_j$ and cumulative hazard $A_j(t):=\int_0^t\alpha_j(s)\,ds$.
Under this assumption, no two events occur at the same time.
In practice, this can be violated, and we show how to deal with tied event times in Appendix~\ref{s:ties}.
We define the event counting process $N_j(t):=\sum_{i=1}^{n_j}\mathbf{1}\{\widetilde{T}_{ij}\le t,\ \delta_{ij}=1\}$, the censoring counting process $N_j^c(t):=\sum_{i=1}^{n_j}\mathbf{1}\{\widetilde{T}_{ij}\le t,\ \delta_{ij}=0\}$ and the at-risk process $Y_j(t):=\sum_{i=1}^{n_j}\mathbf{1}\{\widetilde{T}_{ij}\ge t\}$ of group~$j$.
Moreover, for the combined processes, we write $N:=N_1+N_2$ and $Y:=Y_1+Y_2$.
We suppress the time argument of a process when no confusion arises.
All statements are with respect to the filtration $(\mathcal{F}_t)_{t\ge0}$ generated by $(N_1,N_2,N_1^c,N_2^c)$. We assume independent censoring, which ensures that the compensated counting processes $M_j(t):=N_j(t)-\int_0^tY_j(s)\alpha_j(s)\,ds$ are mean-zero martingales with respect to $(\mathcal{F}_t)_{t\ge0}$ \citep{andersen1993statistical}.
Additionally, we assume that the censoring counting processes admit intensities.
These two assumptions define a statistical model for $(N_1, N_2, N_1^c, N_2^c)$, where each distribution is uniquely identified by the hazards $\alpha_1$ and $\alpha_2$, and the censoring process intensities.
We test the null hypothesis $H_0:\alpha_1(t)=\alpha_2(t)$ for all $t\ge0$ against the two-sided alternative $H_1:\alpha_1(t)\neq\alpha_2(t)$ for some $t\ge0$.

\subsection{Construction and validity}
\label{s:construction}
Let $J(t):=\mathbf{1}\{Y_1(t)>0,\ Y_2(t)>0\}$ and $\tau:=\inf\{t\ge0:J(t)=0\}$, such that $[0,\tau]$ is the interval on which both groups have subjects at risk.
The process $X(t):=\widehat{A}_1(t\wedge\tau)-\widehat{A}_2(t\wedge\tau)$, where $\widehat{A}_j$ is the Nelson--Aalen estimator of $A_j$, is a mean-zero martingale under $H_0$ \citep{andersen1993statistical}.
To target specific alternatives, we integrate a predictable process $W$ \citep{jacod1975} with respect to $X$, which yields another mean-zero martingale $Z(t) := \int_0^{t\wedge \tau}W(s)\, dX(s)$ under suitable assumptions on $W$.
The predictable process $W$ \emph{weights} the local differences $\Delta\widehat{A}_1(s)-\Delta\widehat{A}_2(s)$ using only the data observed before $s$.

Classical weighted log-rank tests \citep{fleming1991counting} rely on large-sample approximations of the distribution of $Z$.
We, however, compute the \emph{Dol\'eans-Dade exponential} of $Z$ (Appendix~\ref{s:validity}):
\begin{equation}\label{eq:dd}
\mathcal{E}(Z)_t=\prod_{s \le t \wedge \tau} [1 + \Delta Z(s)] = \prod_{s\le t\wedge\tau}[1+W(s)(\Delta\widehat{A}_1(s)-\Delta\widehat{A}_2(s))].
\end{equation}
Processes of this form constitute the \emph{test martingales} for this testing problem.
While test martingales have been introduced in both continuous \citep{shafer2011test} and discrete time \citep{ramdas2023gametheoretic}, we provide a slightly different definition.
\begin{definition}[Test martingale]\label{def:test-martingale}
A \textit{test martingale} for $H_0$ is a nonnegative process $(E_t)_{t\ge0}$ with c{\`a}dl{\`a}g paths and $E_0=1$ that is a (local) martingale with respect to $(\mathcal{F}_t)_{t\ge0}$ under every distribution in $H_0$.
\end{definition}

Our definition deviates from \citet{shafer2011test} in three ways.
We require c{\`a}dl{\`a}g paths instead of right-continuous paths, without loss of generality \citep[VI.3(2)]{dellacherie_meyer1982}.
The filtration $(\mathcal{F}_t)_{t\geq 0}$ is right-continuous but not complete, since most distributions in $H_0$ are mutually singular.
We do not distinguish test martingales from local test martingales: by Theorem~\ref{thm:complete}, every process that satisfies Definition~\ref{def:test-martingale} is indistinguishable from a bounded process of the form \eqref{eq:dd}, and bounded local martingales are martingales.

Two classes of processes are slightly more general: the \emph{test supermartingales}, defined analogously, and the \emph{e-processes}.
An e-process is a nonnegative c{\`a}dl{\`a}g (or right-continuous) process $E$ with $\E[E_\sigma] \leq 1$ under $H_0$ for all bounded stopping times $\sigma$.
All test martingales and test supermartingales are e-processes by Doob's optional stopping theorem \citep{doob1953stochastic}, whereas not every e-process is a test supermartingale.
\citet{ramdas2022testing} give a counterexample in discrete time, and we give one in continuous time in Appendix~\ref{s:completeness-eproc}.

Every e-process $E$, and in particular every test martingale, gives a level-$\alpha$ test that rejects $H_0$ when $E$ exceeds $1/\alpha$.
For $\alpha\in(0,1]$ and a bounded stopping time $\sigma$, Markov's inequality yields $\P(E_\sigma\ge1/\alpha)\le\alpha$ under $H_0$.
Ville's inequality \citep{ville1939} extends this to a time-uniform bound: $\P(\exists t\ge0:E_t\ge1/\alpha)\le\alpha$ under $H_0$.
An analyst may therefore inspect the data at any data-dependent time, and reject $H_0$ as soon as $E \geq 1/\alpha$, without inflating the type I error.

The Dol\'eans-Dade exponential $\mathcal{E}(Z)$ in \eqref{eq:dd} is a test martingale only if $W$ is chosen such that $\mathcal{E}(Z)$ is nonnegative.
The jump of $Z$ equals $W(t)/Y_1(t)$ at an event in group 1 and $-W(t)/Y_2(t)$ at an event in group 2.
Every factor in \eqref{eq:dd} is therefore nonnegative if and only if:
\begin{equation}\label{eq:adm}
-Y_1(t)\le W(t)\le Y_2(t),\qquad t\le\tau.
\end{equation}
A predictable weight process $W$ satisfying \eqref{eq:adm} is called \textit{admissible}.
\begin{theorem}[Validity]\label{thm:validity}
Let $W$ be an admissible weight process.
Then $\mathcal{E}(Z)$ is a test martingale for $H_0$.
\end{theorem}
The full proof is in Appendix~\ref{s:validity}.
This theorem does not need the assumption that $N_1^c$ and $N_2^c$ have intensities.
The completeness result in the next section, however, relies on it.

\subsection{Completeness}
The converse of Theorem~\ref{thm:validity} also holds: every test martingale for $H_0$ has the form \eqref{eq:dd} for some admissible weight $W$.
\begin{theorem}[Completeness]\label{thm:complete}
Let $E$ be a test martingale for $H_0$.
Then there is an admissible weight $W$ such that $E_t=\mathcal{E}(Z)_t$ for all $t\ge0$, almost surely under every distribution in $H_0$.
\end{theorem}
We give the proof in Appendix~\ref{s:completeness}.
Theorems~\ref{thm:validity} and~\ref{thm:complete} together show that the processes \eqref{eq:dd} with admissible $W$ constitute all test martingales for $H_0$.
The design of a test based on a test martingale therefore reduces to the choice of the weight $W$: every admissible weight controls the type I error, whereas the power depends on how well the weight targets the alternative.

We show that all test supermartingales are bounded from above by a test martingale (Appendix~\ref{s:completeness-super}).
A test based on a test supermartingale therefore rejects no earlier than the test based on the dominating test martingale.
In contrast, we show that some e-processes are not bounded from above by any test martingale (Appendix~\ref{s:completeness-eproc}).
Some valid tests are therefore neither obtained nor dominated by a test that thresholds a test martingale at $1/\alpha$.
The characterization of all e-processes for this testing problem remains open.

\subsection{Asymptotic power}
Consider a sequence of trials indexed by the total sample size $n:=n_1+n_2$, with admissible weight $W_n$ and test martingale $\mathcal{E}(Z_n)$ in the $n$th trial.
The following result gives the asymptotic power under an alternative distribution $\P$ with hazards $\alpha_1$ and $\alpha_2$.
\begin{theorem}[Asymptotic power]\label{thm:power}
Let $T > 0$, and suppose that:
\begin{enumerate}
	\item There exist deterministic functions $y_1, y_2$ on $[0,T]$ that are continuous and bounded away from zero, such that:
	\begin{equation}
		\sup_{t \in [0,T]} |Y_j(t)/n - y_j(t)| \overset{\P}{\to} 0, \quad j=1,2.
	\end{equation}
	\item For every $\zeta > 0$, there exists some $\varepsilon \in (0,1)$, such that:
	\begin{equation}
		\liminf_{n \to \infty} \P(\forall t \in [0,T]:-(1-\varepsilon)Y_1(t) \leq W_n(t) \leq (1-\varepsilon)Y_2(t)) \geq 1 - \zeta.
	\end{equation}
	\item There exists some deterministic and measurable function $w$ on $[0,T]$, such that:
	\begin{equation}
		W_n(t)/n \overset{\P}{\to} w(t), \quad \text{for almost every $t \in [0,T]$}.
	\end{equation} 
	\end{enumerate}
	  Then, under a mild regularity assumption, $n^{-1}\log \mathcal{E}(Z_n)_T \overset{\P}{\to} G(T)$, where:
	\begin{equation}
		G(T) := \int_0^T \left[\alpha_1(s)y_1(s)\log\left(1+\frac{w(s)}{y_1(s)}\right) + \alpha_2(s)y_2(s)\log\left(1-\frac{w(s)}{y_2(s)}\right)\right]ds.
	\end{equation}
  If $G(T) > 0$, then $\P(\sup_{t\ge0}\mathcal{E}(Z_n)_t\ge1/\alpha)\to1$ for every $\alpha \in (0,1]$.
\end{theorem}
We give the rigorous statement and the proof in Appendix~\ref{s:power}.
The proof decomposes $\log \mathcal{E}(Z_n)$ into a mean-zero martingale $\mu_n$, and a predictable drift:
\begin{equation}
	\Lambda_n(t) := \int_0^{t\wedge\tau_n} \left[\alpha_1(s)Y_1(s)\log\left(1+\frac{W_n(s)}{Y_1(s)}\right) + \alpha_2(s)Y_2(s)\log\left(1-\frac{W_n(s)}{Y_2(s)}\right)\right]ds,
\end{equation}
where $\tau_n$ is the time $\tau$ of Section~\ref{s:construction} in the $n$th trial.
The martingale $\mu_n$ grows at a sublinear rate in $n$, so $n^{-1} \log \mathcal{E}(Z_n)_T = n^{-1}\Lambda_n(T) + o_{\P}(1)$.
The drift $n^{-1}\Lambda_n(T)$ converges to $G(T)$ in probability.
The proof essentially amounts to taking limits under the integral sign, which the three conditions of Theorem~\ref{thm:power} justify.

The first condition of Theorem~\ref{thm:power} is standard, and when the censoring times $C_{ij}$ are independent and identically distributed within their respective groups, it follows directly from a Glivenko--Cantelli argument.
The second condition ensures that, with probability arbitrarily close to one, the weight $W_n$ is sufficiently far away from its admissibility bounds in \eqref{eq:adm}.
If $W_n$ approaches these bounds, a single event can multiply $\mathcal{E}(Z_n)$ by a factor arbitrarily close to zero, which precludes the convergence of $n^{-1}\log\mathcal{E}(Z_n)_T$.
The condition is mild, since the distance to the bounds may depend on the required probability $1-\zeta$.
It allows, for example, weights that rest on few events early in the trial, such as the plug-in weight of Section~\ref{s:mixtures}.
The third condition requires the weight to stabilize on the scale of the at-risk processes.
Together with $G(T)>0$, it ensures that the weight learns the direction and the magnitude of the hazard difference $\alpha_1-\alpha_2$ sufficiently well.

\section{Choice of the weight} \label{s:weights}
Under the conditions of Theorem~\ref{thm:power}, $\log\mathcal{E}(Z_n)_T$ grows linearly in $n$ at the rate $G(T)$, and the test rejects as soon as $\log\mathcal{E}(Z_n)_t$ exceeds $\log(1/\alpha)$.
Heuristically, a larger $G(T)$ means that the test needs fewer subjects to reject, or that it rejects earlier.
This suggests choosing the weight that maximizes the finite-sample counterpart of $nG(T)$: the \emph{growth rate} $\E\log\mathcal{E}(Z)_T$ \citep{grunwald2024safe}.

\subsection{Partial likelihood ratio representation}
\label{s:lr}
We represent the test martingale $\mathcal{E}(Z)$ in an alternative form to simplify the maximization of the growth rate.
The representation follows the derivation of the partial likelihood by \citet{cox1972regression}.

Conditional on the past $\mathcal{F}_{t-}$ and on an event at time $t$, only the group label $j\in\{1,2\}$ of the event remains random.
The event occurs in group~1 with probability:
\begin{equation}
	p(t):= \frac{Y_1(t)\alpha_1(t)}{Y_1(t)\alpha_1(t)+Y_2(t)\alpha_2(t)}.
\end{equation}
Under $H_0$ this probability equals $p_0(t):=Y_1(t)/Y(t)$: the fraction of the subjects at risk that belong to group~1.
We define the \emph{prediction probability} $p_W(t):=(Y_1(t)+W(t))/Y(t)$ of the weight $W$.
The weight $W$ is admissible if and only if $p_W(t)\in[0,1]$ for $t\le\tau$.
The test martingale $\mathcal{E}(Z)$ can be written in the following form:
\begin{equation}\label{eq:lr}
\mathcal{E}(Z)_t=\prod_{s\le t\wedge\tau}\left(\frac{p_W(s)}{p_0(s)}\right)^{\Delta N_1(s)}\left(\frac{1-p_W(s)}{1-p_0(s)}\right)^{\Delta N_2(s)}.
\end{equation}
At an event in group~1 the process is multiplied by $p_W/p_0$, and at an event in group~2 by $(1-p_W)/(1-p_0)$.
The process increases when $p_W$ assigns a higher probability to the observed group than $p_0$ does.
A choice of the weight $W$ thus corresponds to a prediction $p_W(t)$ of the group of the next event, based on the data before $t$.

\subsection{Growth rate and the oracle weight}\label{s:oracle}
From the representation \eqref{eq:lr} we obtain the growth rate of $\mathcal{E}(Z)$ at a bounded stopping time $\sigma$:
\begin{equation}\label{eq:growth}
\E\log\mathcal{E}(Z)_\sigma=\E\int_0^{\sigma\wedge\tau}\lambda(t)[\mathrm{KL}(p(t)\,\|\,p_0(t))-\mathrm{KL}(p(t)\,\|\,p_W(t))]dt \in [-\infty, n\log(n)],
\end{equation}
where $\lambda:=Y_1\alpha_1+Y_2\alpha_2$ and $\mathrm{KL}(q\,\|\,r):=q\log(q/r)+(1-q)\log[(1-q)/(1-r)]$ is the Kullback--Leibler divergence between Bernoulli distributions with parameters $q$ and $r$.
We derive the growth rate in Appendix~\ref{s:growth}.
Notably, the derivation requires no integrability assumptions, so \eqref{eq:growth} holds in full generality.

The first term in \eqref{eq:growth} does not depend on the weight process $W$.
The second term is nonpositive and vanishes if and only if $p_W=p$.
The weight therefore affects the growth rate only through the Kullback--Leibler divergence between its prediction $p_W$ and the true probability $p$.
Hence, \eqref{eq:growth} is maximized by taking $W$ such that $p_W = p$.
We call the admissible weight function for which this equality holds the \emph{oracle weight} and it is given by:
\begin{equation}\label{eq:oracle}
W^\ast(t) := \frac{(1-\theta(t))Y_1(t)Y_2(t)}{Y_1(t)+\theta(t)Y_2(t)}.
\end{equation}
when the hazard ratio $\theta(t) =: \alpha_2(t)/\alpha_1(t)$ is defined.
The growth rate of the test martingale induced by the oracle weight is  $\E\int_0^{\sigma\wedge\tau}\lambda(t)\,\mathrm{KL}(p(t)\,\|\,p_0(t))dt$.
For a constant hazard ratio $\theta$ the oracle weight gives the anytime-valid log-rank test of \Citet{terschure2024anytime}.

The oracle weight has two desirable properties.
First, it maximizes the integrand in \eqref{eq:growth} pointwise in $t$, and thus maximizes the growth rate simultaneously for every bounded stopping time $\sigma$.
By Theorem~\ref{thm:complete}, every test martingale has a growth rate of the form \eqref{eq:growth}.
In the spirit of \citet{grunwald2024safe}, we call the test martingale induced by the oracle weight \emph{growth-rate optimal among the test martingales}.
Test supermartingales are bounded from above by test martingales, so this test martingale is also \emph{growth-rate optimal among the test supermartingales}.
Second, the oracle weight satisfies the conditions of Theorem~\ref{thm:power} under mild assumptions (Appendix~\ref{s:power}).
The induced test therefore has asymptotic power one, so maximizing the growth rate does not come at the expense of power.

\subsection{Encoding (a lack of) clinical knowledge: mixtures and plug-ins}
\label{s:mixtures}
As it stands, the practical use of the oracle weight is limited, since it depends on the unknown hazard ratio $\theta(t)$.
Clinical knowledge or earlier studies, however, often suggest a vague form or shape of the hazard ratio.
For example, if a treatment effect is known to be delayed, researchers often have some idea of when the hazard ratio starts to diverge from one.

To encode this knowledge, we describe the alternative by a family $\{\theta_\eta(t) \mid \eta \in H\}$ of hazard ratios, usually a parametric one, and use the oracle weights $W_\eta$ of its members.
We emphasize that such a family is a working approximation of the alternative rather than a statistical model for the data.
Its choice affects the power of the resulting test, but leaves the type I error guarantee intact.

Ideally, the family is rich enough to contain a hazard ratio $\theta_\eta(t)$ that is close to the true $\theta(t)$.
In that case, the test martingale $\mathcal{E}(Z^\eta)$ induced by the oracle weight $W_\eta$ has a positive growth rate.
We can adaptively learn $\eta$ from the data, such that the resulting test requires only vague knowledge of the alternative.
Two common approaches serve this purpose: mixtures of the test martingales $\mathcal{E}(Z^\eta)$, and a predictable estimate that replaces $\eta$ in $W_\eta$.

Let $\pi$ be a probability distribution on $H$.
We define the \emph{mixture test martingale} as:
\begin{equation}\label{eq:mixture}
	\mathcal{E}(Z^\pi)_t := \int \mathcal{E}(Z^\eta)_t \pi(d\eta).
\end{equation}
A mixture of test martingales is again a test martingale, and its weight is given by:
\begin{equation}\label{eq:mixture-weight}
W_\pi(t) := \int W_\eta(t)\pi_{t-}(d\eta), \quad \text{with} \quad \pi_{t-}(d\eta) := \frac{\pi(d\eta)\mathcal{E}(Z^\eta)_{t-}}{\mathcal{E}(Z^\pi)_{t-}}.
\end{equation}
which is a consequence of Bayes' rule.
The mixture weight averages the weights $W_\eta(t)$ over $\pi_{t-}$.
The distribution $\pi_{t-}$ reweights the mixture distribution $\pi$ by the value $\mathcal{E}(Z^\eta)_{t-}$ of each test martingale just before $t$.
Over time, $\pi_{t-}$ puts most of its mass on the values of $\eta$ whose test martingales have collected the most evidence against $H_0$.
The mixture distribution $\pi$ can reflect additional clinical knowledge.
For a delayed treatment effect, for instance, $\pi$ can be a distribution on the onset.
In this sense, $\pi$ plays a role similar to that of a prior distribution on a parameter of interest.
We emphasize that the choice of $\pi$ does not affect the type I error guarantee.

The mixture test martingale attains asymptotic power one without knowledge of the true parameter value.
It suffices that $\pi$ assigns positive mass to every neighborhood of a value $\eta_0$ whose test martingale has a positive asymptotic growth rate.
Under this condition, the asymptotic growth rate of the mixture test martingale is at least that of $\mathcal{E}(Z^{\eta_0})$ (Appendix~\ref{s:power}).

The integral in \eqref{eq:mixture} rarely has a closed form.
We can approximate it by the Monte Carlo average $\mathcal{E}(Z^B)_t:=B^{-1}\sum_{b=1}^B\mathcal{E}(Z^{\eta_b})_t$ over $B$ draws $\eta_1,\ldots,\eta_B$ from $\pi$.
When we augment the filtration $(\mathcal{F}_t)$ with these draws, this average is again a test martingale whenever these draws are independent of the data.
The approximation therefore does not affect the validity of the induced test.

Alternatively to taking mixtures, we can also replace $\eta$ in $W_\eta$ by a predictable estimate $\widehat{\eta}$:
\begin{equation}
	W_{\hat{\eta}}(t) := \frac{(1-\theta_{\hat{\eta}(t)}(t))Y_1(t)Y_2(t)}{Y_1(t) + \theta_{\hat{\eta}(t)}Y_2(t)}.
\end{equation}
This is known as \emph{the prequential plug-in method}, which goes back to \cite{dawid1984present}.
The predictability of $\widehat{\eta}$ is necessary to ensure that $W_{\hat{\eta}}(t)$ only depends on observations just before time $t$, which implies that $W_{\hat{\eta}}(t)$ is an admissible weight.

The prequential plug-in can incorporate clinical knowledge only through the estimator of $\eta$, whose construction is not straightforward.
A mixture distribution is the more natural way to encode clinical knowledge.
The prequential plug-in is useful when such knowledge is lacking.
With little or no clinical knowledge of the alternative, we cannot specify a family $\{\theta_\eta \mid \eta \in H\}$.
In that case, we can use the prequential plug-in with a nonparametric predictable estimate $\widehat{\theta}$ of the hazard ratio.

A natural choice for $\widehat{\theta}$ is the ratio of two nonparametric or smoothed estimates of the hazards $\alpha_2$ and $\alpha_1$, made predictable through their left-continuous versions.
The ratio can be noisy when events are sparse, since its denominator can come close to zero.
A weight built from the resulting extreme ratio lies close to the admissibility bounds and can drive the test martingale close to zero.
Our primary aim is therefore not an accurate estimate of $\theta(t)$ but a predictable estimate $\widehat{\theta}(t)$ with a high growth rate.
We seek an estimator that is stable rather than sharp, because a few erratic values can cost more than many accurate ones earn.
To that end, we propose the following estimator:
\begin{equation}\label{eq:preq}
\widehat{\theta}_h(t):=\frac{a+\int_{[0,t)}e^{-(t-u)/h}\,p_0(u)\,dN_2(u)}{a+\int_{[0,t)}e^{-(t-u)/h}(1-p_0(u))dN_1(u)}.
\end{equation}
The estimator is an adaptation of the generalized rank estimators \citep{andersen1983comparing, begun1983estimating}.
The terms $e^{-(t-u)/h}$ discount events older than the width $h>0$, and the constant $a>0$ shrinks the estimate toward one when the window contains few events.
For $h\to\infty$ all past events receive equal weight and the estimate targets a constant hazard ratio.
We can also average the plug-in test martingales over a grid of widths, for example one that includes $h=\infty$.
We call the test based on this average the \emph{time-varying prequential test}.
We derive the estimator and prove its uniform consistency in Appendix~\ref{s:prequential}.
In Appendix~\ref{s:sim-estimators} we compare the estimator in simulations with classical estimators of a time-varying hazard ratio.
In Appendix~\ref{s:power-preq} we show that, like the tests based on mixtures, the time-varying prequential test has asymptotic power one under mild assumptions.
The time-varying prequential test is therefore a suitable choice when no clinical knowledge is available.

\subsection{Example 1: Delayed effects}
\label{s:delayed}
A treatment effect sometimes appears only after a delay, for instance in immuno-oncology~\citep{chen2013immuno}.
We describe a delayed effect by equal hazards up to an onset $t_0$ and proportional hazards afterwards: $\alpha_2(t)=\alpha_1(t)$ for $t<t_0$ and $\alpha_2(t)=\theta^\ast\alpha_1(t)$ for $t\ge t_0$, where $\theta^\ast$ is the hazard ratio of treatment to control after the onset.
The parameters are $\eta=(t_0,\theta^\ast)$ with hazard ratio $\theta_\eta(t)=1$ for $t<t_0$ and $\theta_\eta(t)=\theta^\ast$ for $t\ge t_0$.
The oracle weight is:
\begin{equation}\label{eq:delayed-weight}
W_\eta(t)=\mathbf{1}\{t\ge t_0\}\frac{(1-\theta^\ast)Y_1(t)Y_2(t)}{Y_1(t)+\theta^\ast Y_2(t)}.
\end{equation}
This weight is zero before the onset $t_0$, because the events before $t_0$ carry no information about the treatment effect.
After the onset it equals the proportional-hazards oracle at hazard ratio $\theta^\ast$.
If we assume that treatment can only be beneficial under the alternative, we may restrict $\theta^\ast$ to the interval $(0,1)$.
The weight is then positive and the test martingale grows when events occur in the control group.

The onset and the hazard ratio are often unknown in practice.
Clinical knowledge can restrict the onset to a time interval or even a few plausible values.
We can then place a mixture distribution on this set.
We can either mix over the hazard ratio $\theta^\ast$ as well or replace it by a predictable estimate.

\subsection{Example 2: Crossing hazards}
\label{s:crossing}

Hazards cross when one group has the higher hazard early and the lower hazard late, for example when a treatment with early toxicity has a later benefit.
The hazard ratio of two Weibull distributions approximates such a hazard ratio reasonably well.
Let group~$j$ have a Weibull hazard $\alpha_j(t)=k_jb_j^{-k_j}t^{k_j-1}$ with shape $k_j$ and scale $b_j$.
The hazard ratio is then a power of time:
\begin{equation}\label{eq:crossing}
\theta_\eta(t)=\left(\frac{t^\ast}{t}\right)^{\gamma},
\qquad \text{with} \qquad
\gamma:=k_1-k_2,
\qquad
t^\ast:=\left(\frac{k_2b_1^{k_1}}{k_1b_2^{k_2}}\right)^{1/\gamma},
\end{equation}
which only depends on the parameters $\eta=(t^\ast,\gamma)$.
The hazards cross at $t^\ast$, where $\theta_\eta(t^\ast)=1$, and the exponent $\gamma$ sets the direction and the speed of the crossing.
For $\gamma>0$ the treatment group has the higher hazard before $t^\ast$ and the lower hazard afterwards, and the order is reversed for $\gamma < 0$.
The hazard ratio moves through one faster for larger $|\gamma|$.
The oracle weight is:
\begin{equation}\label{eq:crossing-weight}
W_\eta(t)=\frac{(1-(t^\ast/t)^{\gamma})Y_1(t)Y_2(t)}{Y_1(t)+(t^\ast/t)^{\gamma}Y_2(t)}.
\end{equation}
For $\gamma>0$ the weight is negative before the crossing and positive after it.
The test martingale then grows at events in the treatment group before $t^\ast$ and at events in the control group after $t^\ast$.
The weight vanishes at the crossing, where the hazards are equal.

To incorporate clinical knowledge, we can mix over $t^\ast$ with a distribution, for instance a uniform one, on a time interval in which the crossing is expected.
When the direction of the crossing is known, the mixture distribution of $\gamma$ can be restricted to positive or to negative values.
The mixture can then detect an early benefit followed by harm or the reverse.

\section{Simulation study}
\label{s:sim}

\subsection{Setup}
\label{s:sim-design}

The simulation study has two aims: we check the type I error at small sample sizes, and we compare the power under a delayed effect and under crossing hazards.
This section outlines the design and presents the main results.
Appendix~\ref{s:sm-sim} gives the full details and the complete results.

We simulate continuous, nonnegative event times and independent censoring times.
The censoring time is the minimum of an exponential dropout time and the end of follow-up.
We compare six tests: two classical tests, three test martingales and the oracle test martingale.
The classical tests are the log-rank test and MaxCombo, which takes the maximum of four standardized Fleming--Harrington statistics~\citep{lee2007versatility,lin2020alternative}.
MaxCombo has relatively robust power when the pattern of nonproportional hazards is unknown~\citep{lin2020alternative}.
The three test martingales are the anytime-valid log-rank test~\Citep{terschure2024anytime}, the time-varying prequential test martingale and a test martingale specific to the setting.
For the time-varying prequential test martingale, we use the shrinkage constant $a=1/2$ and average over the five widths of Appendix~\ref{s:prequential}.
The oracle test martingale uses the oracle weight \eqref{eq:oracle} with the true hazard ratio $\theta(t)$.
It requires knowledge of the alternative and serves only as a benchmark.
Under the null hypothesis, the oracle has weight zero and never rejects.
We monitor the test martingales continuously and reject as soon as they exceed $1/\alpha=20$ during follow-up.
The classical tests reject when their $p$-value at the end of follow-up is at most $\alpha=0.05$.
We run $50{,}000$ replications for each scenario and sample size.

We consider five data-generating processes (Appendix~\ref{s:sim-null}) under the null hypothesis and average the results.
Both groups share either a constant hazard or an inverted bathtub hazard.
We vary the allocation ratio and the censoring distribution across the generating processes.
Two generating processes have different censoring in the control and treatment group.
We vary the size of the control group from 5 to 200 on the logarithmic scale.
The treatment group is one to nine times as large, according to the allocation ratio of the scenario.

We investigate the power under a delayed treatment effect scenario.
We simulate a constant hazard $\alpha_1(t)=2$ in the control group.
The treatment group has the same hazard until the onset $t_0=0.7$.
After the onset its hazard is $0.8$, so the hazard ratio is $\theta^\ast=0.4$.
We draw exponential censoring times with a rate that censors 20\% of the subjects on average.
We use the delayed-effect mixture of Section~\ref{s:delayed} as the scenario-specific mixture.
We mix uniformly over the onsets $0.25,0.30,\ldots,0.75$ and with a normal distribution over $\log\theta^\ast$, with mean zero and standard deviation $0.5$.
The normal distribution is symmetric around $\log\theta^\ast=0$, so the mixture detects both a benefit ($\theta^\ast<1$) and a harm ($\theta^\ast>1$) of the treatment.
The number of subjects per group ranges from 20 to 500.

We also investigate the power under a crossing hazards scenario.
We simulate a constant hazard $\alpha_1(t)=1$ in the control group.
The treatment group follows the Weibull family \eqref{eq:crossing} with crossing time $t^\ast=0.4$ and exponent $\gamma=-1/2$, so that $\alpha_2(t)=(t/0.4)^{1/2}$.
The treatment lowers the hazard before $t^\ast$ and raises it afterwards.
We use the crossing mixture of Section~\ref{s:crossing} as the scenario-specific mixture.
We mix uniformly over the crossing times $0.05,0.15,\ldots,0.95$ and the exponents $\gamma\in\{-2,-1.75,\ldots,2\}$.
The exponents are symmetric around $\gamma=0$, so the mixture detects an early benefit followed by harm as well as the reverse.
The number of subjects per group ranges from 20 to 500.

\subsection{Results}
\label{s:sim-results}

\begin{figure}[tb]
\centering
\includegraphics[width=0.85\textwidth]{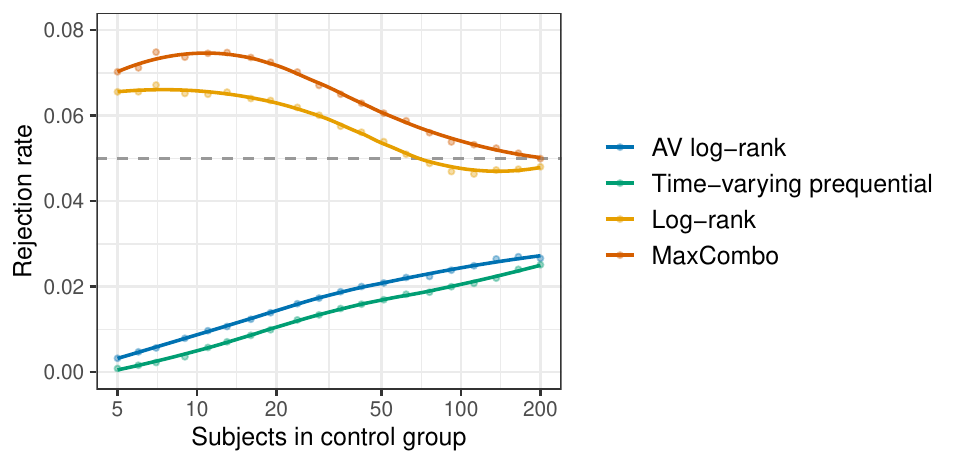}
\caption{Rejection rates under the null hypothesis averaged over the five scenarios. The horizontal axis shows the number of subjects in the control group on the logarithmic scale. The dashed line marks $\alpha=0.05$.}
\label{fig:sim-null}
\end{figure}

Figure~\ref{fig:sim-null} shows the rejection rates under the null hypothesis.
The classical tests exceed the nominal level at small sample sizes.
The log-rank test has a rejection rate of about 0.065 and MaxCombo of up to 0.075 when there are at most 20 subjects in the control group.
The log-rank test reaches the nominal level at about 60 subjects in the control group, and MaxCombo around 200.
In single scenarios the rejection rates reach 0.089 for the log-rank test and 0.094 for MaxCombo (Appendix~\ref{s:sim-null}).
The test martingales stay below the nominal level at every sample size.

\begin{figure}[tb]
\centering
\includegraphics[width=\textwidth]{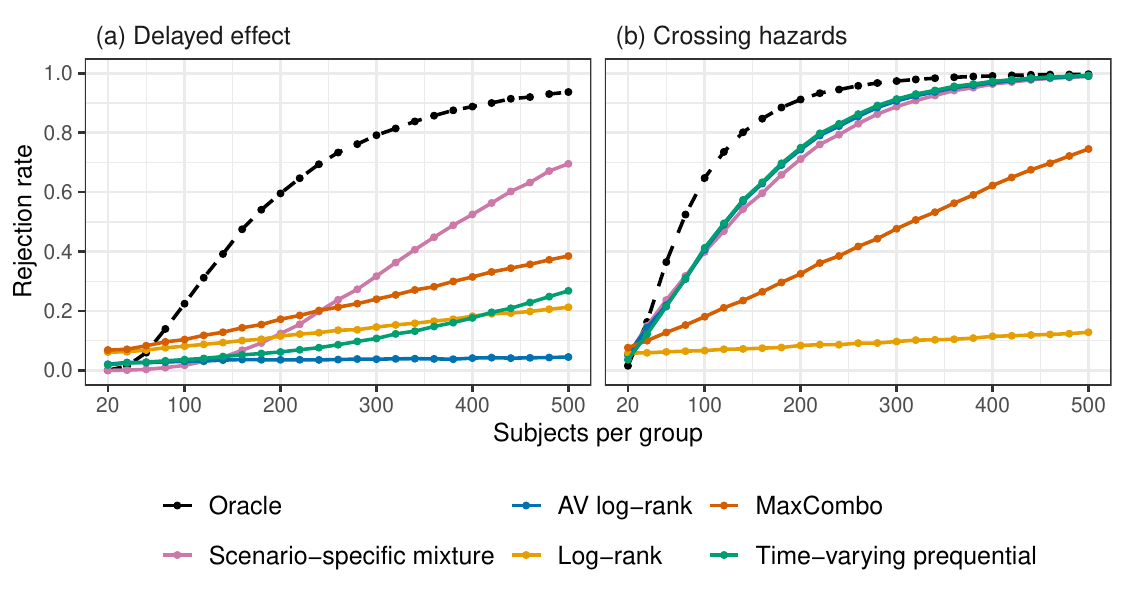}
\caption{Rejection rates against the number of subjects per group under (a) the delayed effect and (b) crossing hazards. The scenario-specific mixture is the delayed-effect mixture of Section~\ref{s:delayed} in panel (a) and the crossing mixture of Section~\ref{s:crossing} in panel (b). The oracle (dashed black line) uses the true hazard ratio.}
\label{fig:sim-power}
\end{figure}

Figure~\ref{fig:sim-power}(a) shows the rejection rates under the delayed effect.
The delayed-effect mixture has the highest power of the tests that do not know the alternative from about 250 subjects per group onward.
At 500 subjects per group the delayed-effect mixture has a rejection rate of 0.70, against 0.39 for MaxCombo and 0.21 for the log-rank test.
The oracle has a rejection rate of 0.94 at 500 subjects per group.
The anytime-valid log-rank test has a rejection rate of at most 0.05 at every sample size.
Its estimate of the hazard ratio uses all past events and therefore stays close to one.
The time-varying prequential test follows the change in the hazard ratio and reaches 0.27 at 500 subjects per group.
The classical tests have more power with fewer than 200 subjects per group, since the mixture then observes too few events after the onset. 

Figure~\ref{fig:sim-power}(b) shows the rejection rates under crossing hazards.
The log-rank test has little power, with a rejection rate of at most 0.13 at every sample size.
MaxCombo gains power from its early and late weights and reaches a rejection rate of 0.48 at 300 and 0.75 at 500 subjects per group.
The test martingales have more power than both classical tests from 60 subjects per group onward.
The test martingales have rejection rates between 0.89 and 0.91 at 300 subjects per group.
The scenario-specific mixture, the time-varying prequential test and the anytime-valid log-rank test have the highest and almost identical power from 200 subjects per group onward.
Continuous monitoring allows the test martingales to reject on the evidence from the early benefit, before the late harm offsets it.
The oracle reaches 0.97 at 300 subjects per group.
At 20 subjects per group its rejection rate is only 0.015, because it maximizes the growth rate rather than the power at a fixed sample size.

\section{Effect of vitamin D on cancer death}
\label{s:vital}

VITAL is a randomized $2\times 2$ factorial trial of daily vitamin D3 and omega-3 marine fatty acids in 25{,}871 adults without cancer or cardiovascular disease at entry~\citep{manson2012,manson2019}.
Each participant received vitamin D or its placebo and, independently, omega-3 fatty acids or their placebo.
Median follow-up is 5.3 years~\citep{manson2019}.
We compare all participants assigned to vitamin D with all participants assigned to its placebo, regardless of the omega-3 assignment.
Randomization balances the omega-3 assignment between these two groups, and omega-3 fatty acids had no effect on death from cancer (hazard ratio 0.97, 95\% confidence interval 0.79 to 1.20)~\citep{manson2019omega}.
We analyze this prespecified secondary endpoint and censor deaths from other causes.
We measure time in years since randomization.
Before the VITAL results, meta-analyses of randomized trials that lasted two to seven years found no effect of vitamin D on the incidence of cancer (pooled relative risk 1.00)~\citep{bjelakovic2014, keum2014}.
The same meta-analyses suggested a reduction in death from cancer (pooled relative risk 0.88, 95\% confidence interval 0.78 to 0.98).
This pattern agrees with the hypothesized mechanism: vitamin D acts at later stages of carcinogenesis through effects on tumor invasion and metastasis~\citep{feldman2014, manson2012}.
An effect on invasion and metastasis lowers the hazard of death from cancer only after the supplement has acted on existing tumors for some time.
Any benefit of vitamin D on mortality therefore appears after a delay.
The design of VITAL and the earlier trials indicate the length of this delay.
The VITAL investigators anticipated a latency of the effect on cancer outcomes and expected benefits within the five years of treatment~\citep{manson2012}.
They prespecified analyses of the primary endpoints that exclude the first two years of follow-up~\citep{manson2019}.
A meta-analysis of 42 trials found no reduction in overall mortality in trials shorter than three years, and a reduction of 6\% in trials of three years or longer~\citep{zheng2013}.
We therefore expect vitamin D to lower the hazard of death from cancer, with an effect that starts between two and four years after randomization.

We encode the clinical knowledge in the alternative and in the weight process.
We label placebo as group~1 and vitamin D as group~2.
The alternative has equal hazards up to an onset $t_0$ and proportional hazards $\alpha_2(t)=\theta^\ast\alpha_1(t)$ for $t\ge t_0$, where $\theta^\ast\in(0,1)$ is the hazard ratio of vitamin D to placebo after the onset.
For fixed $(t_0,\theta^\ast)$ the oracle weight of Section~\ref{s:oracle} is zero before the onset and equals the proportional-hazards oracle afterwards.
We construct two test martingales based on this oracle weight.
In both cases, we mix uniformly over onsets of 2, 3 and 4 years.
The first also mixes over $\theta^\ast$ with a Beta(5,5) distribution on $(0,1)$.
This mixture distribution concentrates on hazard ratios between about 0.3 and 0.7 and therefore targets a substantial benefit of vitamin D.
We approximate this mixture with $B=100{,}000$ Monte Carlo draws of $\theta^\ast$ for each onset $t_0$.
For the second case, we replace the mixture over $\theta^\ast$ by a prequential estimate of $\theta^\ast$.

\begin{figure}[tb]
\centering
\includegraphics[width=\textwidth]{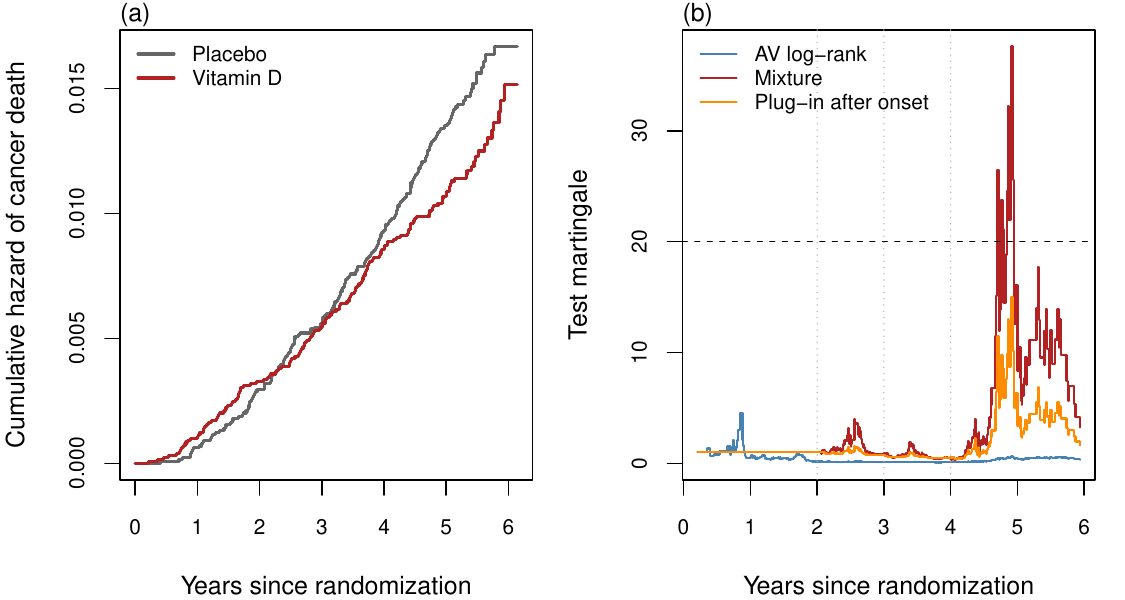}
\caption{Death from cancer in VITAL: (a) Nelson--Aalen estimates of the cumulative hazard by arm and (b) test martingales over follow-up. The dashed line marks the threshold $1/\alpha=20$. Dotted vertical lines mark the onsets in the mixture.}
\label{fig:vital}
\end{figure}

We compare the two test martingales with the anytime-valid (AV) log-rank test~\Citep{terschure2024anytime} and with weighted log-rank tests.
The weighted log-rank tests are the log-rank test, the Fleming--Harrington tests FH(1,0), FH(0,1) and FH(1,1), the Gehan--Breslow test, the Tarone--Ware test \citep{fleming1991counting} and the MaxCombo test \citep{lee2007versatility}.
We compute a $p$-value from each test martingale as $1\wedge 1/\sup_t\mathcal{E}_t$.
Figure~\ref{fig:vital} shows the cumulative hazards and the paths of the test martingales.
Table~\ref{tab:vital} compares the $p$-values of all tests.

The tests that emphasize late events reject the null hypothesis.
The Nelson--Aalen estimates in Figure~\ref{fig:vital}(a) overlap in the first few years and separate afterwards.
The log-rank test does not reject at level 0.05.
Our mixture test and the FH(0,1), FH(1,1) and MaxCombo reject the null hypothesis.

\begin{table}
\begin{center}
\begin{tabular}{lc}
\toprule
Test & $p$-value \\ \midrule
Log-rank & 0.075 \\
Fleming--Harrington FH(1,0) & 0.076 \\
Fleming--Harrington FH(0,1) & \textbf{0.031} \\
Fleming--Harrington FH(1,1) & \textbf{0.031} \\
Gehan--Breslow & 0.062 \\
Tarone--Ware & 0.062 \\
MaxCombo & \textbf{0.047} \\
\midrule
AV log-rank, prequential & 0.220 \\
Delayed effect, mixture & \textbf{0.027} \\
Delayed effect, plug-in after onset & 0.067 \\
\bottomrule
\end{tabular}
\end{center}
\caption{Tests for death from cancer in VITAL. Top: classical two-sided tests. Bottom: anytime-valid $p$-values $1\wedge 1/\sup_t\mathcal{E}_t$ of the test martingales. Bold: $p<0.05$.}
\label{tab:vital}
\end{table}

Figure~\ref{fig:vital}(b) shows how the weight determines the accumulation of evidence.
The AV log-rank test gains evidence from the early excess of deaths on vitamin D and loses it later.
Our two test martingales ignore the events before year two and gain most of their evidence near year five.
The mixture test martingale crosses 20 at 4.7 years after randomization.

Our findings agree with the published analysis of VITAL.
\citet{manson2020} report a hazard ratio of 0.75 (95\% confidence interval 0.59 to 0.96) after exclusion of the first two years of follow-up.
This analysis uses a fixed onset time.
Our mixture test averages over the onset and does not require the choice of a single lag.

\section{Discussion}
\label{s:discuss}

Our construction connects two martingale frameworks: the counting-process formulation of survival analysis and the theory of e-processes.
Every admissible weight induces a test martingale, and every test martingale for the null hypothesis arises from some weight process.
We rely only on the martingale property of the Nelson--Aalen difference under the null hypothesis.
Counting-process martingales also underlie competing risks, stratified tests and multistate models.
The same construction can transform each of them into a test martingale.
Such tests would have finite-sample validity under continuous monitoring in a wide range of survival settings.
We give the construction for competing risks in Appendix~\ref{s:competing}.

\section*{Acknowledgments}
We thank Hein Putter for insightful discussions in the early stages of this research.
We also thank Peter D. Gr{\"u}nwald, St{\'e}phanie L. van der Pas and Wessel N. van Wieringen for their careful reading of the manuscript and valuable commentary.

\section*{Funding}
This project has received funding from the European Research Council (ERC) under the European Union’s Horizon Europe program under Grant agreement No. 101074802 and No. 101142168. Views and opinions expressed are however those of the author(s) only and do not necessarily reflect those of the European Union or the European Research Council Executive Agency. Neither the European Union nor the granting authority can be held responsible for them.

\section*{Data availability}

The VITAL data (NCT01169259) are available from Project Data Sphere.
The R package \texttt{esurvival} contains a synthetic version of these data and a reproducible re-analysis of Section~\ref{s:vital}.
The results of this re-analysis do not replicate those in Section~\ref{s:vital} exactly, because the synthetic data differ from the original data.

The R package \texttt{esurvival} is available on CRAN at \url{https://CRAN.R-project.org/package=esurvival}.

\bibliographystyle{plainnat}
\bibliography{references}

\clearpage
\appendix
\setstretch{1.2}
\counterwithin{equation}{section}
\counterwithin{figure}{section}
\counterwithin{table}{section}
\counterwithin{theorem}{section}
\counterwithin{proposition}{section}
\counterwithin{lemma}{section}
\counterwithin{example}{section}
\makeatletter
\newcommand{\prefix@section}{Appendix~}
\renewcommand{\@seccntformat}[1]{\@nameuse{prefix@#1}\@nameuse{the#1}\quad}
\makeatother

\section*{Notation}
We use the notation of the main text, which we collect here with a few conventions.

\begingroup
\setstretch{1}
\noindent
\begin{tabular}{@{}p{0.25\textwidth}p{0.72\textwidth}@{}}
$n_j$, $n$ & number of subjects in group~$j$, with $j=1$ control and $j=2$ treatment; $n:=n_1+n_2$ \\
$T_{ij}$, $C_{ij}$ & event time and censoring time of subject~$i$ in group~$j$ \\
$\widetilde{T}_{ij}$, $\delta_{ij}$ & follow-up time $\min(T_{ij},C_{ij})$ and event indicator $\mathbf{1}\{T_{ij}\le C_{ij}\}$ \\
$\alpha_j$, $A_j$ & hazard and cumulative hazard of group~$j$ \\
$\theta(t)$ & hazard ratio $\alpha_2(t)/\alpha_1(t)$ of treatment to control \\
$N_j$, $N_j^c$ & event and censoring counting processes of group~$j$ \\
$Y_j$ & at-risk process of group~$j$ \\
$N$, $Y$ & combined processes $N_1+N_2$ and $Y_1+Y_2$ \\
$M_j$ & compensated counting process $N_j(t)-\int_0^tY_j(s)\alpha_j(s)\,ds$ \\
$(\mathcal{F}_t)_{t\ge0}$ & filtration generated by $(N_1,N_2,N_1^c,N_2^c)$ \\
$\P$, $\E$ & probability and expectation under the distribution of the data \\
$H_0$ & null hypothesis $\alpha_1(t)=\alpha_2(t)$ for all $t\ge0$ \\
$\alpha$ & significance level in $(0,1]$ \\
$J(t)$, $\tau$ & indicator $\mathbf{1}\{Y_1(t)>0,\ Y_2(t)>0\}$ and the first time $\inf\{t\ge0:J(t)=0\}$ at which a group has no subjects at risk \\
$\widehat{A}_j$ & Nelson--Aalen estimator of $A_j$ \\
$X(t)$ & difference $\widehat{A}_1(t\wedge\tau)-\widehat{A}_2(t\wedge\tau)$ \\
$W$ & predictable weight, admissible if $-Y_1(t)\le W(t)\le Y_2(t)$ for $t\le\tau$ \\
$Z(t)$ & weighted process $\int_0^{t\wedge\tau}W(s)\,dX(s)$ \\
$\mathcal{E}(Z)$ & Dol\'eans-Dade exponential of $Z$ \\
$\sigma$ & bounded stopping time \\
$\lambda$ & intensity $Y_1\alpha_1+Y_2\alpha_2$ of $N$ \\
$p(t)$ & probability $Y_1(t)\alpha_1(t)/\lambda(t)$ that an event at $t$ occurs in group~1 \\
$p_0(t)$, $p_W(t)$ & this probability under $H_0$, $Y_1(t)/Y(t)$, and the prediction $[Y_1(t)+W(t)]/Y(t)$ \\
$\mathrm{KL}(q\,\|\,r)$ & Kullback--Leibler divergence between Bernoulli distributions with means $q$ and $r$ \\
$W^\ast$ & oracle weight $Y(t)p(t)-Y_1(t)$ \\
$\theta_\eta$, $H$ & working family of hazard ratios with parameter $\eta\in H$ \\
$W_\eta$, $\mathcal{E}(Z^\eta)$, $\mathcal{E}(Z^\pi)$ & oracle weight for $\theta_\eta$, its test martingale, and their mixture over $\eta$ with mixture distribution $\pi$ \\
$\widehat{\theta}_h(t)$, $h$, $a$ & prequential hazard-ratio estimate, its width and its shrinkage constant \\
$W_n$, $Z_n$, $\tau_n$ & weight, weighted process and time $\tau$ in a trial with total sample size $n$ \\
$t-$ & left limit at $t$, as in $Y_j(t-)$ and $\mathcal{E}(Z)_{t-}$ \\
$\Delta$ & jump at $t$, as in $\Delta N_j(t):=N_j(t)-N_j(t-)$ \\
$\mathbf{1}\{A\}$ & indicator of an event $A$ \\
$\overset{\P}{\to}$, $o_\P(1)$, $O_\P(1)$ & convergence in probability and stochastic order symbols as $n\to\infty$ \\
almost every $t$ & all $t$ outside a set of Lebesgue measure zero \\
\end{tabular}
\endgroup

\newpage
\section{Validity}
\label{s:validity}

Theorem~\ref{thm:validity} states that $\mathcal{E}(Z)$ is a test martingale for $H_0$ when $W$ is admissible.
We work in the filtration $(\mathcal{F}_t)_{t\ge0}$ of Section~\ref{s:setup} and assume independent censoring and no tied event times.
The compensated counting processes $M_j(t)=N_j(t)-\int_0^tY_j(s)\alpha_j(s)\,ds$ are mean-zero martingales~\citep{aalen1978nonparametric}.
The proof rests on three facts: $X$ is a martingale under $H_0$, the Dol\'eans-Dade exponential of $Z$ reduces to a product over the event times, and admissibility makes that product nonnegative.

\begin{lemma}\label{lem:X-mart}
The Nelson--Aalen difference $X(t)=\widehat{A}_1(t\wedge\tau)-\widehat{A}_2(t\wedge\tau)$ is a mean-zero martingale on $[0,\tau]$ under $H_0$.
\end{lemma}

\begin{proof}
We write $X$ as an integral against the counting processes:
\begin{equation}
X(t)=\int_0^t\frac{J(s)}{Y_1(s)}\,dN_1(s)-\int_0^t\frac{J(s)}{Y_2(s)}\,dN_2(s).
\end{equation}
Substitution of $dN_j(s)=dM_j(s)+Y_j(s)\alpha_j(s)\,ds$ gives:
\begin{equation}
X(t)=\int_0^t\frac{J(s)}{Y_1(s)}\,dM_1(s)-\int_0^t\frac{J(s)}{Y_2(s)}\,dM_2(s)+\int_0^tJ(s)(\alpha_1(s)-\alpha_2(s))ds.
\end{equation}
The integrands $J/Y_j$ are predictable, since $J$ and $Y_j$ are adapted and left-continuous, and they are bounded by one, since $J$ vanishes wherever $Y_j=0$.
A stochastic integral of a bounded predictable process against a mean-zero martingale is again a mean-zero martingale~\citep[sec.~II.3]{andersen1993statistical}, so the first two terms are mean-zero martingales.
Under $H_0$ we have $\alpha_1=\alpha_2$, so the third term vanishes.
\end{proof}

\begin{lemma}\label{lem:product}
Let $W$ be admissible.
Then $Z(t)=\int_0^{t\wedge\tau}W(s)\,dX(s)$ is a mean-zero martingale with $Z(0)=0$, and its Dol\'eans-Dade exponential is:
\begin{equation}\label{eq:dd-app}
\mathcal{E}(Z)_t=\prod_{s\le t\wedge\tau}(1+W(s)(\Delta\widehat{A}_1(s)-\Delta\widehat{A}_2(s))).
\end{equation}
\end{lemma}

\begin{proof}
Admissibility bounds $|W|$ by $\max(Y_1,Y_2)$, which is at most the total sample size $n=n_1+n_2$.
So $W$ is a bounded predictable process on $[0,\tau]$.
By Lemma~\ref{lem:X-mart} and the same integration argument, $Z$ is a mean-zero martingale.
The Dol\'eans-Dade exponential $\mathcal{E}(Z)$ is the unique c\`adl\`ag solution of $\mathcal{E}(Z)_t=1+\int_0^t\mathcal{E}(Z)_{s-}\,dZ(s)$, and it is given by~\citep[Theorem~I.4.61]{jacod2002}:
\begin{equation}\label{eq:ddgeneral}
\mathcal{E}(Z)_t=\exp\left(Z(t)-\tfrac{1}{2}\langle Z^c\rangle_t\right)\prod_{s\le t}(1+\Delta Z(s))e^{-\Delta Z(s)}.
\end{equation}
Here $Z^c$ denotes the continuous martingale part of $Z$ and $\langle Z^c\rangle$ its predictable quadratic variation.
The process $Z$ is of finite variation, so it is purely discontinuous~\citep[Definition~I.4.11]{jacod2002}, and $Z^c$ is indistinguishable from zero~\citep[Lemma~I.4.14]{jacod2002}.
Furthermore, $Z(t)=\sum_{s\le t}\Delta Z(s)$, so the two exponential factors in \eqref{eq:ddgeneral} cancel.
This leaves $\mathcal{E}(Z)_t=\prod_{s\le t\wedge\tau}(1+\Delta Z(s))$.
Substitution of $\Delta Z(s)=W(s)(\Delta\widehat{A}_1(s)-\Delta\widehat{A}_2(s))$ gives \eqref{eq:dd-app}.
\end{proof}

\begin{lemma}\label{lem:nonneg}
Let $W$ be predictable.
Then $\Delta Z(t)\ge-1$ at every event time $t\le\tau$ if $W$ is admissible.
In that case $\mathcal{E}(Z)$ is nonnegative with $\mathcal{E}(Z)_0=1$.
\end{lemma}

\begin{proof}
Without ties, exactly one of $\Delta N_1(t)$ and $\Delta N_2(t)$ equals one at an event time $t$.
An event in group~1 gives $\Delta Z(t)=W(t)/Y_1(t)$, which is at least $-1$ if and only if $W(t)\ge-Y_1(t)$.
An event in group~2 gives $\Delta Z(t)=-W(t)/Y_2(t)$, which is at least $-1$ if and only if $W(t)\le Y_2(t)$.
Every factor in \eqref{eq:dd-app} is then nonnegative, and the empty product gives $\mathcal{E}(Z)_0=1$.
\end{proof}

\begin{proof}[Proof of Theorem~\ref{thm:validity}]
By Lemmas~\ref{lem:product} and~\ref{lem:nonneg}, $\mathcal{E}(Z)$ is nonnegative with $\mathcal{E}(Z)_0=1$.
It remains to show that $\mathcal{E}(Z)$ is a martingale under every distribution in $H_0$.
We first bound $\mathcal{E}(Z)$.
Admissibility gives $1+W/Y_1\le Y/Y_1\le n$ at an event in group~1 and $1-W/Y_2\le Y/Y_2\le n$ at an event in group~2.
There are at most $n$ events, so $0\le\mathcal{E}(Z)_t\le n^n$ for all $t$.
We now write $\mathcal{E}(Z)$ as a stochastic integral.
The defining equation $\mathcal{E}(Z)_t=1+\int_0^t\mathcal{E}(Z)_{s-}\,dZ(s)$ and the proof of Lemma~\ref{lem:X-mart} give under $H_0$:
\begin{equation}
\mathcal{E}(Z)_t=1+\int_0^t\frac{J(s)\mathcal{E}(Z)_{s-}W(s)}{Y_1(s)}\,dM_1(s)-\int_0^t\frac{J(s)\mathcal{E}(Z)_{s-}W(s)}{Y_2(s)}\,dM_2(s).
\end{equation}
The integrands are predictable, since $\mathcal{E}(Z)_{s-}$ is adapted and left-continuous.
They are bounded by $n^{n+1}$, since $|W|/Y_j\le\max(Y_1,Y_2)/Y_j\le n$ on $\{J=1\}$.
The two integrals are therefore mean-zero martingales~\citep[sec.~II.3]{andersen1993statistical}.
Hence $\mathcal{E}(Z)$ is a nonnegative martingale with initial value one, that is, a test martingale for $H_0$.
Optional stopping gives $\E[\mathcal{E}(Z)_\sigma]=1$ for every bounded stopping time $\sigma$, and Ville's inequality~\citep{ville1939} gives $\P(\exists t\ge0:\mathcal{E}(Z)_t\ge1/\alpha)\le\alpha$ for every $\alpha\in(0,1]$.
\end{proof}

\section{Completeness}
\label{s:completeness}
\subsection{Test martingales}
\label{s:completeness-tm}

\begin{theorem} \label{thm:completeness}
	Let $E \geq 0$ be a c{\`a}dl{\`a}g process adapted to the filtration $\mathcal{F}$ generated by $(N_1, N_2,\allowbreak N_1^c, N_2^c)$, with $E_0 = 1$.
	Then $E$ is a test martingale for $H_0$ if and only if there exists an admissible weight $W$ such that, under every $\P \in H_0$, $E$ is indistinguishable from $\mathcal{E}(Z)$.
\end{theorem}
For $a, b_1, b_2 > 0$, let $\P_{a,b_1,b_2}$ be the law of $(N_1, N_2, N_1^c, N_2^c)$ with predictable compensator $(\int_0^\cdot a Y_1(s)ds, \int_0^\cdot a Y_2(s)ds, \int_0^\cdot b_1 Y_1(s)ds, \int_0^\cdot b_2 Y_2(s)ds)$, and put $\P^0 := \P_{1,1,1}$.
Every law $\P \in H_0$ and every $\P_{a,b_1,b_2}$ satisfies $\P|_{\mathcal{F}_t} \ll \P^0|_{\mathcal{F}_t}$ for all $t \geq 0$.
This follows from \citet[Theorem~IV.4.16]{jacod2002}, applied to the process $(N_1, N_2, N_1^c, N_2^c)$ restricted to $[0,t]$.
By symmetry, the laws $\P_{a,b_1,b_2}$ are locally equivalent to $\P^0$.
Consequently, two $\mathcal{F}$-adapted c{\`a}dl{\`a}g processes that are $\P^0$-indistinguishable are $\P$-indistinguishable for every such $\P$: the event that they coincide on $[0,t]$ belongs to $\mathcal{F}_t$, and it suffices to take $t \in \mathbb{N}$ when letting $t \to \infty$.

To prove the theorem, we let $H_0' := \{\P_{1,1,1}, \P_{2,1,1}, \P_{1,2,1}, \P_{1,1,2}\}$, with $\P_{a,b_1,b_2}$ as above.
Every test martingale for $H_0$ is a test martingale for $H_0'$, as $H_0' \subset H_0$.
We show that every test martingale for $H_0'$ is $\P^0$-indistinguishable from $\mathcal{E}(Z)$ for some admissible $W$.
By the preceding paragraph, it is then indistinguishable from $\mathcal{E}(Z)$ under every $\P \in H_0$.

All statements regarding negligible sets are with respect to $\P^0$.
We say that a stochastic process $X$ has a property \textit{almost surely almost everywhere} if it has the property up to a $\P^0 \otimes \mathrm{Leb}$-negligible set when viewing $X$ as a mapping from $\Omega \times [0,\infty)$ into $\mathbb{R}$.

\begin{lemma} \label{lem:predictable-vanishing}
	Let $U$ be predictable.
	(i) If $U$ is nonnegative, then, for all $t$:
	\begin{equation}
		\E^0 \int_0^t U(s) dN_j(s) = \E^0 \int_0^t U(s)Y_j(s)ds.
	\end{equation}
	Consequently, $\int_0^\cdot U(s) dN_j(s)$ is indistinguishable from $0$ if and only if $UY_j = 0$ almost surely almost everywhere.
	(ii) If $U$ is of any sign and $UY_j = 0$ almost surely almost everywhere, then $\int_0^\cdot U(s)dN_j(s)$ is indistinguishable from $0$.
	Both statements also hold with $N_j^c$ in place of $N_j$.
\end{lemma}
\begin{proof}
	Statement (i) follows from the fact that $\int_0^\cdot Y_j(s)ds$ is the $\P^0$-compensator of $N_j$, and the equivalence stated thereafter follows from the fact that $\E^0 \int_0^t U(s)Y_j(s)ds$ is the integral of $\mathbf{1}\{s\le t\}U(s)Y_j(s)$ with respect to $\P^0 \otimes \mathrm{Leb}$, in conjunction with the monotonicity and right-continuity of $t \mapsto \int_0^t U(s)dN_j(s)$.
	Statement (ii) follows by applying statement (i) to $|U|$ and using $\sup_{s \leq t}|\int_0^s U(u)dN_j(u)| \leq \int_0^t |U(u)|dN_j(u)$.
	The argument can be repeated for $N_j^c$.
\end{proof}

\begin{proof}[Proof of Theorem~\ref{thm:completeness}]
	The ``if'' direction is Theorem~\ref{thm:validity}, so we prove the ``only if'' direction.
	Let $E$ be a test martingale for $H_0'$.
	Since $E - 1$ is a $\P^0$-martingale starting at $0$, \citet[Theorem~III.4.37]{jacod2002} yields predictable processes $h_1, h_2, k_1, k_2$ such that for all $t$:
	\begin{equation}
		\sum_{j \in \{1,2\}}\int_0^t (|h_j(s)| + |k_j(s)|)Y_j(s)ds < \infty \quad \text{almost surely,}
	\end{equation}
	and, up to indistinguishability:
	\begin{equation}\label{eq:integral-representation}
		E = 1+\sum_{j \in \{1,2\}}\int_0^\cdot h_j(s)dN_j(s) + \sum_{j \in \{1,2\}}\int_0^\cdot k_j(s)dN_j^c(s) - \int_0^\cdot \Sigma(s)ds,
	\end{equation}
	with $\Sigma := \sum_{j \in \{1,2\}}(h_j + k_j)Y_j$.
	By local equivalence, both statements also hold almost surely (up to indistinguishability) under each of the four laws in $H_0'$.

	Fix $(a,b_1,b_2) \in \{(2,1,1), (1,2,1), (1,1,2)\}$.
	Under $\P_{a,b_1,b_2}$, $M_j^a = N_j - a\int_0^\cdot Y_j(s)ds$ and $M_j^{c,b_j} = N_j^c - b_j \int_0^\cdot Y_j(s)ds$ are martingales.
	We substitute $dN_j(s) = dM^a_j(s) + aY_j(s)ds$ and $dN^c_j(s) = dM_j^{c,b_j}(s) + b_jY_j(s)ds$ into \eqref{eq:integral-representation}, yielding $E = 1+L_{a,b_1,b_2} + D_{a,b_1,b_2}$, with:
	\begin{equation}
	\begin{aligned}
		L_{a,b_1,b_2} &:= \sum_{j \in \{1,2\}}\int_0^\cdot h_j(s)dM_j^a(s) + \sum_{j \in \{1,2\}}\int_0^\cdot k_j(s)dM_j^{c, b_j}(s), \\
		D_{a,b_1,b_2} &:= \int_0^\cdot \left[(a-1)(h_1(s)Y_1(s) + h_2(s)Y_2(s)) + \sum_{j \in \{1,2\}}(b_j-1)k_j(s)Y_j(s)\right]ds.
	\end{aligned}
	\end{equation}
	Since $a\int_0^t |h_j(s)|Y_j(s)ds < \infty$ and $b_j\int_0^t |k_j(s)|Y_j(s)ds < \infty$ almost surely for every $t$, $L_{a,b_1,b_2}$ is a local martingale under $\P_{a,b_1,b_2}$ \citep[Theorem~II.T8]{bremaud1981}.
	Thus, $D_{a,b_1,b_2} = E-1-L_{a,b_1,b_2}$ is a local martingale under $\P_{a,b_1,b_2}$ as well.
	Because it is continuous, of finite variation and starts at $0$, $D_{a,b_1,b_2}$ is indistinguishable from $0$ under $\P_{a,b_1,b_2}$ \citep[Theorem~I.3.16]{jacod2002}, hence also under $\P^0$ by local equivalence.
	Thus, the integrand of $D_{a,b_1,b_2}$ vanishes almost surely almost everywhere.
	The three choices of $(a,b_1,b_2)$ give, almost surely almost everywhere:
	\begin{equation}\label{eq:vanishing-integrands}
		h_1Y_1+h_2Y_2 = 0, \quad k_1Y_1 = 0, \quad k_2Y_2 = 0.
	\end{equation}
	Consequently, $\Sigma = 0$ almost surely almost everywhere, so $\int_0^\cdot \Sigma(s)ds$ is indistinguishable from $0$, and Lemma~\ref{lem:predictable-vanishing}(ii), applied to $k_j$ and $N_j^c$, shows that $\int_0^\cdot k_j(s)dN_j^c(s)$ is indistinguishable from $0$ for $j = 1, 2$.
	Hence \eqref{eq:integral-representation} turns into:
	\begin{equation}
		E = 1+\int_0^\cdot h_1(s)dN_1(s) + \int_0^\cdot h_2(s)dN_2(s)
	\end{equation}
	up to indistinguishability.

	Let $J(s) = \mathbf{1}\{Y_1(s) > 0, \ Y_2(s) > 0\}$ and $\tau = \inf\{t \geq 0 \mid J(t) = 0\}$.
	Since $Y_1$ and $Y_2$ are left-continuous and nonincreasing, $\{J = 1\} = [0, \tau]$.
	On the set $\{J = 0, \ Y_1 > 0\}$ we have $Y_2 = 0$, so $h_1Y_1 = 0$ almost surely almost everywhere on this set by \eqref{eq:vanishing-integrands}.
	Thus, $(1-J)h_1Y_1 = 0$ almost surely almost everywhere, and similarly $(1-J)h_2Y_2 = 0$ almost surely almost everywhere.
	By Lemma~\ref{lem:predictable-vanishing}(ii), applied to $(1-J)h_1$ and $(1-J)h_2$, it follows that:
	\begin{equation}
		E = 1+ \int_0^\cdot J(s)h_1(s)dN_1(s) + \int_0^\cdot J(s)h_2(s)dN_2(s)
	\end{equation}
	up to indistinguishability.
	Define $V := Jh_1Y_1$, where we use the conventions $V/Y_1 := Jh_1$ and $V/Y_2 := Jh_1 Y_1/(Y_2 \vee 1)$.
	On the set $\{J=1\}$ we have $Y_2 \geq 1$ and $(h_2 + V/Y_2)Y_2 = h_2Y_2 + h_1Y_1$, which vanishes almost surely almost everywhere by \eqref{eq:vanishing-integrands}.
	Thus, applying Lemma~\ref{lem:predictable-vanishing}(ii) to $J(h_2 + V/Y_2)$, we may write:
	\begin{equation}
	\begin{aligned}
		E &= 1+ \int_0^\cdot J(s)h_1(s)dN_1(s) + \int_0^\cdot J(s)h_2(s)dN_2(s) \\
		&= 1+ \int_0^{\cdot \wedge \tau} J(s)h_1(s)dN_1(s) + \int_0^{\cdot \wedge \tau} J(s)h_2(s)dN_2(s) \\
		&= 1+ \int_0^{\cdot \wedge \tau} \frac{V(s)}{Y_1(s)}dN_1(s) - \int_0^{\cdot \wedge \tau} \frac{V(s)}{Y_2(s)}dN_2(s) \\
		&= 1 + \int_0^{\cdot \wedge \tau} V(s) dX(s) \\
		&= 1+\sum_{s\leq \cdot \wedge \tau} V(s)\Delta X(s)
	\end{aligned}
	\end{equation}
	up to indistinguishability, where $X = \int_0^{\cdot \wedge \tau} Y_1(s)^{-1}dN_1(s) - \int_0^{\cdot \wedge \tau} Y_2(s)^{-1}dN_2(s) = \widehat{A}_1(\cdot \wedge \tau) - \widehat{A}_2(\cdot \wedge \tau)$.
	Thus, $E$ is constant between event times and after $\tau$.

	Let $\xi := \inf\{t > 0 \mid E_{t-} = 0 \ \text{or} \ E_t = 0\}$.
	The process $E$ is a nonnegative c{\`a}dl{\`a}g $\P^0$-martingale, so \citet[Theorem~VI.17]{dellacherie_meyer1982} implies that $E$ vanishes on $[\xi, \infty)$ outside a null set $\Omega_0$.
	(The theorem is applied in the $\P^0$-completed filtration, with respect to which $E$ is still a martingale \citep[Theorem~VI.3]{dellacherie_meyer1982}.
	The exceptional set it provides is contained in an $\mathcal{F}_\infty$-measurable null set, which we take as $\Omega_0$.)
	In particular, outside $\Omega_0$, $E_{s-} = 0$ implies $E_s = 0$.
	Define the predictable process:
	\begin{equation}
		W(s) := \frac{V(s)}{E_{s-}}\mathbf{1}\{E_{s-} > 0\},
	\end{equation}
	and
	\begin{equation}
		Z := \int_0^{\cdot \wedge \tau} W(s)dX(s).
	\end{equation}
	Both $E$ and $\mathcal{E}(Z)$ are constant between event times and after $\tau$, and $E_0 = \mathcal{E}(Z)_0 = 1$.
	Outside $\Omega_0$, at an event time $s \leq \tau$ with $E_{s-} > 0$:
	\begin{equation}
		E_s = E_{s-} + V(s)\Delta X(s) = E_{s-}(1 + W(s)\Delta X(s)),
	\end{equation}
	while at an event time $s \leq \tau$ with $E_{s-} = 0$ we have $W(s) = 0$ and $E_s = 0$, so that:
	\begin{equation}
		E_s = 0 = E_{s-}(1 + W(s)\Delta X(s)).
	\end{equation}
	For $\mathcal{E}(Z)$ we always have at event times $s \leq \tau$:
	\begin{equation}
		\mathcal{E}(Z)_s = \mathcal{E}(Z)_{s-}(1+W(s)\Delta X(s)).
	\end{equation}
	Induction over the finitely many event times shows that $E$ and $\mathcal{E}(Z)$ coincide outside $\Omega_0$, that is, they are indistinguishable.

	It remains to show that $W$ can be replaced by an admissible weight.
	Let $U := J\mathbf{1}\{W < -Y_1\}\mathbf{1}\{E_- > 0\}$, which is predictable, where $E_-$ denotes the process of left limits of $E$.
	At a group-1 event time $s$ with $U(s) = 1$ we would have, outside $\Omega_0$, $E_s = E_{s-}(1 + W(s)/Y_1(s)) < 0$, which is impossible.
	Hence $\int_0^\infty U(s)dN_1(s) = 0$ almost surely, so $UY_1 = 0$ almost surely almost everywhere by Lemma~\ref{lem:predictable-vanishing}(i), and $U = 0$ almost surely almost everywhere because $Y_1 \geq 1$ on $\{J = 1\}$.
	In the same way, group-2 events, at which $E_s = E_{s-}(1 - W(s)/Y_2(s))$, show that $J\mathbf{1}\{W > Y_2\}\mathbf{1}\{E_- > 0\} = 0$ almost surely almost everywhere.
	Outside of $\{J = 1\} \cap \{E_- > 0\}$ we have $W = 0$.
	Consequently, the predictable process $\widetilde{W} := \max(-Y_1, \min(W, Y_2))$ satisfies $J(\widetilde{W} - W) = 0$ almost surely almost everywhere.
	Lemma~\ref{lem:predictable-vanishing}(ii), applied to $J(\widetilde{W} - W)/Y_1$ with $N_1$ and to $J(\widetilde{W} - W)/Y_2$ with $N_2$, shows that $\widetilde{Z} := \int_0^{\cdot \wedge \tau}\widetilde{W}(s)dX(s)$ is indistinguishable from $Z$, so $E$ is indistinguishable from $\mathcal{E}(\widetilde{Z})$.
	Since $-Y_1 \leq \widetilde{W} \leq Y_2$, the weight $\widetilde{W}$ is admissible.
\end{proof}

\subsection{Test supermartingales}
\label{s:completeness-super}
\begin{theorem}
	Let $E \geq 0$ be a c{\`a}dl{\`a}g process adapted to the filtration $\mathcal{F}$ generated by $(N_1,N_2,\allowbreak N_1^c,N_2^c)$, with $E_0 = 1$.
	If $E$ is a test supermartingale for $H_0$, then there exists an admissible weight $W$ such that, under every $\P \in H_0$, $E \leq \mathcal{E}(Z)$ up to indistinguishability.
	In words: every test supermartingale is bounded from above by a test martingale up to indistinguishability.
\end{theorem}
	\begin{proof}[Sketch of proof]
		Because $E$ is locally of class $(D)$ under $\P^0$, the Doob--Meyer decomposition~\citep[Theorem~I.3.15]{jacod2002} yields the existence of a mean-zero $\P^0$-local martingale $M$ and nondecreasing predictable process $C$, such that $E = 1 + M - C$.
		Similar to the proof of Theorem~\ref{thm:completeness}, $E$ admits the following decomposition:
		\begin{equation}
			E = 1 + \sum_{j \in \{1,2\}} \int_0^\cdot h_j(s)dN_j(s) + \sum_{j \in \{1,2\}} \int_0^\cdot k_j(s)dN^c_j(s) - \int_0^\cdot \Sigma(s)ds - C,
		\end{equation}
		up to indistinguishability, with $\Sigma(s)$ as in the proof of Theorem~\ref{thm:completeness}, and for every $t$:
		\begin{equation}
			\int_0^t \sum_{j \in \{1,2\}} (|h_j(s)| + |k_j(s)|)Y_j(s)ds < \infty \quad \text{almost surely.}
		\end{equation}
		By substituting $dN_j(s) = dM_j^a(s) + aY_j(s)ds$, and $dN_j^c(s) = dM_j^{c, b_j}(s) + b_jY_j(s)ds$, $j=1,2$, and taking appropriate limits along $a$, $b_1$ and $b_2$, one can infer that $t \mapsto \int_0^t \Sigma(s)ds + C$ is nondecreasing, and almost surely almost everywhere:
		\begin{equation}
			h_1Y_1+h_2Y_2 \leq 0, \quad k_1Y_1 \leq 0, \quad k_2Y_2 \leq 0.
		\end{equation}
		Repeated application of Lemma~\ref{lem:predictable-vanishing}(ii) then gives:
		\begin{equation}
			E = 1 + \int_0^{\cdot \wedge \tau} V(s)dX(s) - A,
		\end{equation}
		up to indistinguishability, with $X$, $V$, $J$ and $\tau$ as in the proof of Theorem~\ref{thm:completeness}, and where:
		\begin{equation}
		\begin{aligned}
			A &:= \sum_{j \in \{1,2\}} \int_0^\cdot (1-J(s))h_j^-(s)dN_j(s) + \int_0^\cdot J(s) \frac{(h_1(s)Y_1(s)+h_2(s)Y_2(s))^-}{Y_2(s)}dN_2(s) \\
			&\phantom{:=}+ \sum_{j \in \{1,2\}}\int_0^\cdot k_j^-(s)dN_j^c(s) + \int_0^\cdot \Sigma(s)ds + C.
		\end{aligned}
		\end{equation}
		The process $A$ is adapted and nondecreasing, so:
		\begin{equation}
			E \leq 1 + \int_0^{\cdot\wedge \tau} V(s)dX(s)
		\end{equation}
		up to indistinguishability.
		The final steps of the proof of Theorem~\ref{thm:completeness} show that $1+ \int_0^{\cdot \wedge \tau}V(s)dX(s)$ is a Dol{\'e}ans-Dade exponential of the form \eqref{eq:dd-app} with $W$ an admissible weight.
		\end{proof}

\subsection{E-processes}
\label{s:completeness-eproc}
The following example shows that not every e-process is bounded from above (up to indistinguishability) by a test martingale.
Some valid tests are therefore neither obtained nor dominated by a test that thresholds a Dol{\'e}ans-Dade exponential $\mathcal{E}(Z)$ at $1/\alpha$.
\begin{example}
	Let $n_1=n_2=1$, let $R := \{N_1(1)=1, \ \text{and} \ Y_2(1) = 1\}$, and let $E_t := 4\mathbf{1}\{R\} \mathbf{1}\{t \geq 1\}$.
	For any bounded stopping time $\sigma$ and any $\P \in H_0$, $\E[E_\sigma] \leq 4\P(R) \leq 1$, since $\P(R) \leq \P(T_1 \leq 1 < T_2) = \P(T_1 \leq 1)(1-\P(T_2 \leq 1))$, with $T_j$ the event time in group $j=1,2$, which are independent and identically distributed under $\P$.
	Thus, $E$ is an e-process.
	Test martingales of the form \eqref{eq:dd-app} can become at most $2$, while $E$ can become $4$ with positive probability.
	Indeed, there is no test martingale that bounds $E$ from above.
\end{example}

\section{Growth rate and the oracle weight}
\label{s:growth}

We study the test martingale under an alternative with hazards $\alpha_1$ and $\alpha_2$.
We work under the same assumptions as in the main text.

\subsection{Likelihood-ratio form}
\label{s:lr-form}

We derive the likelihood-ratio form of Section~\ref{s:lr} from the product form of Section~\ref{s:construction}.
An event in group~1 at time $t$ multiplies the process by $1+W(t)/Y_1(t)$, and an event in group~2 by $1-W(t)/Y_2(t)$.
We can therefore write the test martingale in terms of the probabilities $p_W$ and $p_0$:
\begin{equation}\label{eq:LR-app}
\begin{aligned}
\mathcal{E}(Z)_t
&=\prod_{s\le t\wedge\tau}\left(1+\frac{W(s)}{Y_1(s)}\right)^{\Delta N_1(s)}\left(1-\frac{W(s)}{Y_2(s)}\right)^{\Delta N_2(s)} \\
&=\prod_{s\le t\wedge\tau}\left(\frac{(Y_1(s)+W(s))/Y(s)}{Y_1(s)/Y(s)}\right)^{\Delta N_1(s)}\left(\frac{(Y_2(s)-W(s))/Y(s)}{Y_2(s)/Y(s)}\right)^{\Delta N_2(s)} \\
&=\prod_{s\le t\wedge\tau}\left(\frac{p_W(s)}{p_0(s)}\right)^{\Delta N_1(s)}\left(\frac{1-p_W(s)}{1-p_0(s)}\right)^{\Delta N_2(s)}.
\end{aligned}
\end{equation}
The last step uses $1-p_W=(Y_2-W)/Y$ and $1-p_0=Y_2/Y$.
The admissibility condition $-Y_1\le W\le Y_2$ is equivalent to $p_W\in[0,1]$.

\subsection{Growth rate}
\label{s:growth-rate}
We examine the expected growth rate, $\E\log \mathcal{E}(Z)_\sigma$, of the process stopped at the stopping time $\sigma$.
Because $\mathcal{E}(Z)$ is bounded from above by $n^n$, $\E\log \mathcal{E}(Z)_\sigma$ is always well defined as an element of $[-\infty, n\log(n)]$.
At most one of $\Delta N_1(t),\Delta N_2(t)\in\{0,1\}$ equals one at each time $t$.
We can therefore write the logarithm of \eqref{eq:LR-app} as a sum over the event times:
\begin{equation}\label{eq:logE-N}
\begin{aligned}
\log\mathcal{E}(Z)_t
&=\sum_{s\le t\wedge\tau}\left[\Delta N_1(s)\log\left(\frac{p_W(s)}{p_0(s)}\right)+\Delta N_2(s)\log\left(\frac{1-p_W(s)}{1-p_0(s)}\right)\right]\\
&=\int_0^{t\wedge\tau}\ell_1\,dN_1+\int_0^{t\wedge\tau}\ell_2\,dN_2 \\
&=\int_0^{t\wedge\tau}\ell_1^+\,dN_1 - \int_0^{t\wedge\tau}\ell_1^-\,dN_1+\int_0^{t\wedge\tau}\ell_2^+ \,dN_2 -\int_0^{t\wedge\tau}\ell_2^- \,dN_2, 
\end{aligned}
\end{equation}
where we define:
\begin{equation}
\ell_1:=\log\left(\frac{p_W}{p_0}\right),
\qquad
\ell_2:=\log\left(\frac{1-p_W}{1-p_0}\right),
\end{equation}
and $x^+$ and $x^-$ denote the positive and negative part of $x \in [-\infty,\infty]$.
For $t < \tau$, both groups still have at least one subject at risk, so $p_0(t) \in [1/n, 1-1/n]$.
Hence $\ell_1^+$ and $\ell_2^+$ are bounded from above by $\log n$ on $[0,\tau]$.
This gives:
\begin{equation}
	\E\log \mathcal{E}(Z)_\sigma = \E\int_0^{\sigma\wedge\tau}\ell_1^+\,dN_1 - \E\int_0^{\sigma\wedge\tau}\ell_1^-\,dN_1+\E\int_0^{\sigma\wedge\tau}\ell_2^+ \,dN_2 -\E\int_0^{\sigma\wedge\tau}\ell_2^- \,dN_2,
\end{equation}
because only the negative summands of the right-hand side of \eqref{eq:logE-N} can be infinite.
Because $\ell_j^\pm$ is nonnegative, \citet[Theorem~II.T8]{bremaud1981} gives:
\begin{equation}
	\E\int_0^{\sigma\wedge\tau}\ell_j^\pm\,dN_j = \E \int_0^{\sigma \wedge \tau} Y_j(t)\alpha_j(t) \ell_j^\pm(t) \, dt,
\end{equation}
which, by the boundedness of $\ell_j^+$, implies:
\begin{equation}
	\E\log \mathcal{E}(Z)_\sigma = \E\int_0^{\sigma \wedge \tau}(Y_1(t)\alpha_1(t)\ell_1(t) + Y_2(t)\alpha_2(t)\ell_2(t)) \, dt.
\end{equation}
We express this in terms of the Kullback--Leibler divergences between the probabilities $p$, $p_0$, and $p_W$:
\begin{equation}\label{eq:growth-app}
\begin{aligned}
\E\log \mathcal{E}(Z)_\sigma
&=\E\int_0^{\sigma\wedge\tau}(Y_1(t)\alpha_1(t)\ell_1(t)+Y_2(t)\alpha_2(t)\ell_2(t))dt\\
&=\E\int_0^{\sigma\wedge\tau}\lambda(t)\left[p(t)\log\left(\frac{p_W(t)}{p_0(t)}\right)+(1-p(t))\log\left(\frac{1-p_W(t)}{1-p_0(t)}\right)\right]dt\\
&=\E\int_0^{\sigma\wedge\tau}\lambda(t)\left[p(t)\log\left(\frac{p(t)}{p_0(t)}\right)+(1-p(t))\log\left(\frac{1-p(t)}{1-p_0(t)}\right)\right.\\
&\hphantom{{}=\E\int_0^{\sigma\wedge\tau}\lambda(t)[}\left.{}-p(t)\log\left(\frac{p(t)}{p_W(t)}\right)-(1-p(t))\log\left(\frac{1-p(t)}{1-p_W(t)}\right)\right]dt\\
&=\E\int_0^{\sigma\wedge\tau}\lambda(t)[\mathrm{KL}(p(t)\,\|\,p_0(t))-\mathrm{KL}(p(t)\,\|\,p_W(t))]dt,
\end{aligned}
\end{equation}
where $\lambda=Y_1\alpha_1+Y_2\alpha_2$ is the intensity of $N = N_1+N_2$.
We used $Y_1\alpha_1=\lambda p$ and $Y_2\alpha_2=\lambda(1-p)$ and the Kullback--Leibler divergence between Bernoulli distributions $\mathrm{KL}(q\,\|\,r)=q\log(q/r)+(1-q)\log[(1-q)/(1-r)]$.
This gives the growth rate of Section~\ref{s:oracle}.

\subsection{The oracle weight}
\label{s:oracle-weight}

The representation \eqref{eq:growth-app} depends on the chosen weight $W$ only through the term $-\mathrm{KL}(p\,\|\,p_W)$.
The term is nonpositive and equals zero if and only if $p_W=p$.
The oracle weight sets $p_W=p$, that is $W^\ast=Yp-Y_1$.
With the hazard ratio $\theta(t)=\alpha_2(t)/\alpha_1(t)$ we obtain:
\begin{equation}\label{eq:oracle-app}
\begin{aligned}
W^\ast(t)
&=Y(t)p(t)-Y_1(t) \\
&=\frac{Y_1(t)Y_2(t)(\alpha_1(t)-\alpha_2(t))}{Y_1(t)\alpha_1(t)+Y_2(t)\alpha_2(t)} \\
&=\begin{cases}
	0, \ &\text{if} \ \alpha_1(t) = \alpha_2(t) = 0, \\
	-Y_1(t), \ &\text{if} \ \alpha_1(t) = 0 < \alpha_2(t), \\
	Y_2(t), \ &\text{if} \ \alpha_2(t) = 0 < \alpha_1(t), \\
	\frac{(1-\theta(t))Y_1(t)Y_2(t)}{Y_1(t)+\theta(t)Y_2(t)}, \ &\text{else.}
\end{cases}
\end{aligned}
\end{equation}
The oracle weight maximizes the integrand in \eqref{eq:growth-app} pointwise in $t$, so it maximizes $\E\log\mathcal{E}(Z)_\sigma$ simultaneously for every bounded stopping time $\sigma$, and the maximal expected growth rate is $\E\int_0^{\sigma\wedge\tau}\lambda(t)\,\mathrm{KL}(p(t)\,\|\,p_0(t))dt$.

\section{The time-varying prequential estimator}
\label{s:prequential}

We propose an estimate of the hazard ratio $\theta(t)$ that serves as a plug-in for the oracle weight \eqref{eq:oracle-app}.
We aim to devise a good test, not per se the most efficient estimator of the time-varying hazard ratio.
The test requires a predictable estimate.
A nonparametric estimate of a time-varying hazard ratio may be volatile.
We adapt the generalized rank estimators of a constant hazard ratio~\citep{andersen1983comparing,begun1983estimating} to a hazard ratio that changes over time.

\subsection{The estimator}
\label{s:preq-estimator}

Let $h\in(0,\infty]$ be a width and $a>0$ a shrinkage constant.
Write $R:=Y_1Y_2/Y$.
Then $p_0=R/Y_2$ and $1-p_0=R/Y_1$.
The prequential estimate of the time-varying hazard ratio at time $t$ is:
\begin{equation}\label{eq:preq-app}
\widehat{\theta}_h(t)=\frac{a+Q_2(t)}{a+Q_1(t)},
\qquad
Q_j(t):=\int_{[0,t)}e^{-(t-u)/h}\,\frac{R(u)}{Y_j(u)}\,dN_j(u),\qquad j=1,2.
\end{equation}
The estimate uses only the events before $t$.
It is left-continuous and adapted, so it is predictable.
We write $\mathcal{E}(Z^h)$ for the test martingale with the weight \eqref{eq:oracle-app} at $\theta=\widehat{\theta}_h$.

The optimal width is not known a priori.
We average the test martingales over a grid $\mathcal{H}=\{h_1,\ldots,h_m\}$ of widths:
\begin{equation}
\mathcal{E}(Z^{\mathcal{H}})_t:=\frac{1}{m}\sum_{k=1}^m\mathcal{E}(Z^{h_k})_t.
\end{equation}
An average of test martingales is again a test martingale.
The time-varying prequential test rejects when $\mathcal{E}(Z^{\mathcal{H}})$ exceeds $1/\alpha$.
In the simulations, we use $a=1/2$ and $\mathcal{H}=\{Ln^{-1/3},\allowbreak L/12,\allowbreak L/6,\allowbreak L/3,\allowbreak\infty\}$, where $L$ is the planned length of follow-up and $n$ the total sample size.
The integral $Q_j(t)$ is a sum over the events in group~$j$ before $t$:
\begin{equation}
Q_j(t)=\sum_{u<t}e^{-(t-u)/h}\,\frac{R(u)}{Y_j(u)}\,\Delta N_j(u).
\end{equation}
The sums satisfy a recursion over the event times $t_1<t_2<\cdots$:
\begin{equation}
Q_j(t)=e^{-(t-t_k)/h}\left[Q_j(t_k)+\frac{R(t_k)}{Y_j(t_k)}\Delta N_j(t_k)\right],\qquad t_k<t\le t_{k+1}.
\end{equation}
Each event updates the estimate in a constant number of operations.

\subsection{Derivation}
\label{s:preq-derivation}

We derive the estimate as a member of the class of generalized rank estimators.
Let $K\ge0$ be a predictable process that is locally bounded and vanishes whenever $Y_1Y_2=0$.
The generalized rank estimator with weight $K$ is~\citep{andersen1983comparing}:
\begin{equation}\label{eq:gre}
\widehat{\theta}_K(t):=\frac{\int_0^tK\,d\widehat{A}_2}{\int_0^tK\,d\widehat{A}_1}.
\end{equation}
The Nelson--Aalen estimator $\widehat{A}_j$ jumps by $1/Y_j$ at an event in group~$j$.
Both integrals are sums over the event times.
We substitute $dN_j=dM_j+Y_j\alpha_j\,ds$ and obtain:
\begin{equation}\label{eq:gre-decomp}
\int_0^tK\,d\widehat{A}_j=\sum_{s\le t}\frac{K(s)}{Y_j(s)}\,\Delta N_j(s)=\int_0^tK(s)\alpha_j(s)\,ds+\int_0^t\frac{K}{Y_j}\,dM_j,\qquad j=1,2.
\end{equation}
The last term is a mean-zero martingale~\citep[sec.~II.3]{andersen1993statistical}.
The estimator therefore targets a weighted average of $\theta(s)$ over $s\le t$ with weights $K(s)\alpha_1(s)$.

The class contains the Mantel--Haenszel estimator and is closely linked to the oracle weight.
Its weights are those of the weighted log-rank statistics $\int K\,dX$ of Section~\ref{s:construction}.
The log-rank weight $K=R$ gives the Mantel--Haenszel estimator~\citep{mantel1966evaluation,crowley1975estimation}:
\begin{equation}\label{eq:gre-mh}
\widehat{\theta}_R(t)=\frac{\sum_{s\le t}p_0(s)\Delta N_2(s)}{\sum_{s\le t}(1-p_0(s))\Delta N_1(s)}.
\end{equation}
The weight $K_\theta:=Y_1Y_2/(Y_1+\theta Y_2)$ minimizes the asymptotic variance of $\widehat{\theta}_K$ under a constant hazard ratio~\citep{andersen1983comparing}.
It equals $R$ at $\theta=1$ and satisfies $W^\ast=(1-\theta)K_\theta$ for the oracle weight \eqref{eq:oracle-app}.

We fix the evaluation time $t$ and take the weight $K_t(u):=\mathbf{1}\{u<t\}\,e^{-(t-u)/h}R(u)$.
Equation \eqref{eq:gre-decomp} gives $Q_j(t)=\int_0^tK_t\,d\widehat{A}_j$.
The estimate \eqref{eq:preq-app} with $a=0$ is the generalized rank estimator $\widehat{\theta}_{K_t}(t)$.
The factor $e^{-t/h}$ of $K_t$ does not depend on $u$ and cancels in the ratio.
We define the weight $K_h(u):=e^{u/h}R(u)$ and obtain:
\begin{equation}\label{eq:preq-gre}
\widehat{\theta}_h(t)=\frac{a\,e^{t/h}+\int_{[0,t)}K_h\,d\widehat{A}_2}{a\,e^{t/h}+\int_{[0,t)}K_h\,d\widehat{A}_1}.
\end{equation}
The estimate with $a=0$ is the generalized rank estimator with the single weight $K_h$ on the events before $t$.
The recent events dominate both sums.

The estimate combines three ingredients:
\begin{itemize}
  \item The factor $R$ is the efficient weight at $\theta=1$.
  \item The exponential factor makes the estimate local.
  It targets an average of $\theta(u)$ over the recent past (Proposition~\ref{prop:preq-unif}).
  All widths target the same $\theta$ under proportional hazards.
  Different widths target different averages when the hazard ratio varies.
  \citet{gill1987simple} use this fact to test proportional hazards.
  Our grid of widths uses it to follow a hazard ratio that changes.
  The estimate with $h=\infty$ and $a=0$ is the Mantel--Haenszel estimate \eqref{eq:gre-mh}.
  \item The shrinkage constant $a>0$ shrinks the estimate toward one, the value under the null hypothesis, when the window contains few events.
  Its influence vanishes as $n$ grows.
  The value $a=1/2$ acts like one additional event in each group when the risk sets have equal size.
  The estimate can be zero or infinite when $a=0$.
  The plug-in weight is then $Y_2$ or $-Y_1$, and a single event can set the test martingale to zero.
\end{itemize}

\subsection{Uniform consistency}
\label{s:preq-consistency}

We prove that the estimate converges to a local average of the hazard ratio.
We consider a sequence of trials indexed by the total sample size $n$ and fix a time $T>0$.

We assume:
\begin{itemize}
  \item[(A1)] The hazard $\alpha_1$ is bounded and positive almost everywhere on $[0,T]$.
  There is a constant $c\in(0,1]$ with $c\le\theta(t)\le1/c$ for all $t\in[0,T]$.
  \item[(A2)] There are continuous functions $y_1$ and $y_2$ on $[0,T]$ that are bounded away from zero, such that $\sup_{s\le T}|Y_j(s)/n-y_j(s)|\overset{\P}{\to}0$ for $j=1,2$.
\end{itemize}

Assumption (A2) is the second condition of Proposition~\ref{prop:consistency}, and Example~\ref{ex:oracle-weights} gives sufficient conditions for it.
It implies $\sup_{s\le T}|R(s)/n-r(s)|\overset{\P}{\to}0$, with $r:=y_1y_2/(y_1+y_2)$.

The estimate converges to the local average:
\begin{equation}\label{eq:preq-limit}
\overline{\theta}_h(t):=\frac{\int_0^te^{-(t-u)/h}r(u)\alpha_1(u)\theta(u)\,du}{\int_0^te^{-(t-u)/h}r(u)\alpha_1(u)\,du},\qquad t\in(0,T].
\end{equation}

\begin{proposition}[Uniform consistency]\label{prop:preq-unif}
Assume (A1) and (A2) and fix $h\in(0,\infty]$.
The estimate converges uniformly on $[\delta,T]$ for every $\delta\in(0,T)$:
\begin{equation}\label{eq:preq-unif}
\sup_{t\in[\delta,T]}|\widehat{\theta}_h(t)-\overline{\theta}_h(t)|\overset{\P}{\to}0.
\end{equation}
The limit satisfies $\overline{\theta}_h=\theta$ for every $h$ under proportional hazards.
\end{proposition}

\begin{proof}

Let $q_j(t):=\int_0^te^{-(t-u)/h}r(u)\alpha_j(u)\,du$, so that $\overline{\theta}_h=q_2/q_1$.
It suffices to show that $\sup_{t\le T}|Q_j(t)/n-q_j(t)|\overset{\P}{\to}0$ for $j=1,2$ and that $\inf_{t\in[\delta,T]}q_1(t)>0$, because $a/n\to0$.
We substitute $dN_j=Y_j\alpha_j\,du+dM_j$ into $Q_j(t)$:
\begin{equation}\label{eq:preq-decomp}
\frac{1}{n}Q_j(t)=\frac{1}{n}\int_0^te^{-(t-u)/h}R(u)\alpha_j(u)\,du+\frac{1}{n}\int_{[0,t)}e^{-(t-u)/h}\frac{R(u)}{Y_j(u)}\,dM_j(u).
\end{equation}
The first term converges to $q_j(t)$ uniformly over $[0,T]$, because $e^{-(t-u)/h}\le1$:
\begin{equation}\label{eq:preq-drift}
\sup_{t\le T}\left|\int_0^te^{-(t-u)/h}\left(\frac{R(u)}{n}-r(u)\right)\alpha_j(u)\,du\right|
\le A_j(T)\,\sup_{u\le T}\left|\frac{R(u)}{n}-r(u)\right|\overset{\P}{\to}0.
\end{equation}
The second term equals:
\begin{equation}\label{eq:preq-noise}
\frac{1}{n}\int_{[0,t)}e^{-(t-u)/h}\frac{R(u)}{Y_j(u)}\,dM_j(u)=\frac{e^{-t/h}}{n}\int_{[0,t)}e^{u/h}\frac{R(u)}{Y_j(u)}\,dM_j(u).
\end{equation}
The integrand $e^{u/h}R/Y_j$ is predictable and bounded by $e^{T/h}$ on $[0,T]$, so the integral is a square-integrable martingale with:
\begin{equation}\label{eq:preq-var}
\left\langle\int_0^\cdot e^{u/h}\frac{R}{Y_j}\,dM_j\right\rangle_T=\int_0^Te^{2u/h}\left(\frac{R(u)}{Y_j(u)}\right)^2Y_j(u)\alpha_j(u)\,du\le e^{2T/h}\,n\,A_j(T).
\end{equation}
Doob's inequality gives:
\begin{equation}\label{eq:preq-doob}
\E\left[\sup_{t\le T}\left|\int_0^te^{u/h}\frac{R(u)}{Y_j(u)}\,dM_j(u)\right|^2\right]\le4e^{2T/h}\,n\,A_j(T),
\end{equation}
so the second term of \eqref{eq:preq-decomp} is $O_\P(n^{-1/2})$ uniformly over $[0,T]$.
For $t\in[\delta,T]$, (A1) and (A2) give:
\begin{equation}\label{eq:preq-lower}
q_1(t)\ge e^{-T/h}\inf_{u\le T}r(u)\int_0^\delta\alpha_1(u)\,du=e^{-T/h}A_1(\delta)\inf_{u\le T}r(u)>0.
\end{equation}
\end{proof}

\section{Asymptotic power}
\label{s:power}

\subsection{General conditions}
\label{s:power-general}

We give conditions under which the power of the test tends to one as the sample size grows.
We consider a sequence of trials indexed by the total sample size $n=n_1+n_2$.
The $n$th trial has an admissible weight $W_n$, a test martingale $\mathcal{E}(Z_n)$ and a time $\tau_n$, defined as $\tau$ in Section~\ref{s:construction}.
We suppress the index $n$ in the counting processes, the at-risk processes and their martingales.
All probabilities are under the alternative with hazards $\alpha_1$ and $\alpha_2$.

We first decompose $\log\mathcal{E}(Z_n)$ into a martingale and a drift.
Theorem~\ref{thm:consistency-general} shows that the test rejects with probability tending to one when the drift dominates the martingale.
Proposition~\ref{prop:consistency} verifies this condition when $Y_j/n$ and $W_n/n$ have deterministic limits.

We assume that there is a sequence of times $t_n\in(0,\infty)$ such that:
\begin{equation} \label{eq:as-finite-predictable-variation}
\begin{aligned}
	& \int_0^{t_n \wedge \tau_n} \alpha_1(s)Y_1(s)\log^2\left(1+\frac{W_n(s)}{Y_1(s)}\right)ds \\
	&+ \int_0^{t_n \wedge \tau_n} \alpha_2(s)Y_2(s)\log^2\left(1-\frac{W_n(s)}{Y_2(s)}\right)ds < \infty \quad \text{almost surely.}
\end{aligned}
\end{equation}
This condition ensures that the martingale part of the decomposition has a finite predictable variation.
It excludes weights that reach the bound $-Y_1$ or $Y_2$ at a time at which an event in the corresponding group can occur.
Such a weight can set $\mathcal{E}(Z_n)$ to zero, and $\log\mathcal{E}(Z_n)$ is then $-\infty$.

The condition holds when the weight keeps a margin from the bounds.
That is, for each $n$ there is a possibly random $\varepsilon_n\in(0,1]$ such that:
\begin{equation}\label{eq:margin}
-(1-\varepsilon_n)Y_1(t)\le W_n(t)\le(1-\varepsilon_n)Y_2(t),\qquad t\le t_n\wedge\tau_n.
\end{equation}
The factors $1+W_n/Y_1$ and $1-W_n/Y_2$ then lie in $[\varepsilon_n,n]$, so their squared logarithms are at most $\max(\log^2\varepsilon_n,\log^2n)$.

The process $Y_j\alpha_j$ is locally integrable, and the left-hand side of \eqref{eq:as-finite-predictable-variation} is therefore finite almost surely.
The margin $\varepsilon_n$ may tend to zero as $n\to\infty$.
Condition \eqref{eq:as-finite-predictable-variation} concerns each $n$ separately, and only the conditions of Theorem~\ref{thm:consistency-general} concern the limit $n\to\infty$.

The weights of the main text often have such a margin.
A weight of the form \eqref{eq:oracle-app} with a hazard ratio in $[c_n,1/c_n]$ on $[0,t_n]$, where $c_n\in(0,1]$, satisfies \eqref{eq:margin} with $\varepsilon_n=c_n$.
The prequential estimate \eqref{eq:preq-app} lies in this range with $c_n=a/(a+n)$, because the sums $Q_1$ and $Q_2$ of Appendix~\ref{s:preq-estimator} are at most $n$.
A mixture $\mathcal{E}(Z^\pi)$ of test martingales whose weights $W_\eta$ share the margin $\varepsilon_n$ has this margin too.
Its weight $W_\pi(t)=\int W_\eta(t)\,\pi_{t-}(d\eta)$ of Section~\ref{s:mixtures} is an average of the weights $W_\eta(t)$, and averaging preserves the bounds in \eqref{eq:margin}.

For $t\in[0,t_n]$ we decompose the logarithm of the test martingale:
\begin{equation}
\begin{aligned}
	\log \mathcal{E}(Z_n)_t &= \int_0^{t \wedge \tau_n} \log\left(1+\frac{W_n(s)}{Y_1(s)}\right)dN_1(s) + \int_0^{t \wedge \tau_n} \log\left(1-\frac{W_n(s)}{Y_2(s)}\right)dN_2(s) \\
	&= \mu_n(t) + \Lambda_n(t).
\end{aligned}
\end{equation}
The martingale part is:
\begin{equation}
	\mu_n(t) := \int_0^{t \wedge \tau_n} \log\left(1+\frac{W_n(s)}{Y_1(s)}\right)dM_1(s) + \int_0^{t \wedge \tau_n} \log\left(1-\frac{W_n(s)}{Y_2(s)}\right)dM_2(s),
\end{equation}
which is a locally square-integrable mean-zero martingale on $[0,t_n]$~\citep[Proposition~I.4.50]{jacod2002}.
The drift is:
\begin{equation}
	\Lambda_n(t) := \int_0^{t\wedge\tau_n} \left[\alpha_1(s)Y_1(s)\log\left(1+\frac{W_n(s)}{Y_1(s)}\right) + \alpha_2(s)Y_2(s)\log\left(1-\frac{W_n(s)}{Y_2(s)}\right)\right]ds.
\end{equation}
The predictable variation $\langle\mu_n\rangle$ of $\mu_n$ is:
\begin{equation}
\begin{aligned}
	V_n(t) &:= \int_0^{t \wedge \tau_n} \alpha_1(s)Y_1(s)\log^2\left(1+\frac{W_n(s)}{Y_1(s)}\right)ds \\
	&\phantom{:=}+ \int_0^{t \wedge \tau_n} \alpha_2(s)Y_2(s)\log^2\left(1-\frac{W_n(s)}{Y_2(s)}\right)ds.
\end{aligned}
\end{equation}

\begin{theorem}\label{thm:consistency-general}

Let $t_n\in(0,\infty)$ be a sequence for which \eqref{eq:as-finite-predictable-variation} holds.
Suppose that there are a sequence $r_n\to\infty$ and a constant $\beta>0$ such that, as $n\to\infty$:
\begin{enumerate}
	\item $\P(\Lambda_n(t_n) \geq \beta r_n) \to 1$;
	\item $V_n(t_n)/r_n^2 \overset{\P}{\to} 0$.
\end{enumerate}
Then:
\begin{equation}\label{eq:asymptotics-log-test-martingale}
	\frac{\log \mathcal{E}(Z_n)_{t_n} - \Lambda_n(t_n)}{r_n} \overset{\P}{\to} 0,
\end{equation}
and $\P(\sup_{t\geq 0}\mathcal{E}(Z_n)_t \geq 1/\alpha) \to 1$ for every $\alpha \in (0,1]$.

\end{theorem}
\begin{proof}

Let $c,\zeta>0$.
Lenglart's inequality~\citep[Lemma~I.3.30]{jacod2002} gives:
\begin{equation}\label{eq:Lenglart}
	\P(|\mu_n(t_n)| > c r_n) \leq \frac{\zeta}{c^2} + \P(V_n(t_n) \geq \zeta r_n^2).
\end{equation}
By the second condition, $\mu_n(t_n)/r_n\overset{\P}{\to}0$, which is \eqref{eq:asymptotics-log-test-martingale}.
The first condition then gives the last claim, because $r_n\to\infty$.

\end{proof}

We state Theorem~\ref{thm:power} as Proposition~\ref{prop:consistency}, with its mild regularity assumption written out as the first condition.
\begin{proposition}\label{prop:consistency}
Let $T > 0$, and suppose that:
\begin{enumerate}
	\item Condition \eqref{eq:as-finite-predictable-variation} holds with $t_n = T$ for all $n$ large enough.
	\item There exist deterministic functions $y_1, y_2$ on $[0,T]$ that are continuous and bounded away from zero, such that:
	\begin{equation}
		\sup_{t \in [0,T]} |Y_j(t)/n - y_j(t)| \overset{\P}{\to} 0, \quad j=1,2.
	\end{equation}
	\item For every $\zeta > 0$, there exists some $\varepsilon \in (0,1)$, such that:
	\begin{equation}
		\liminf_{n \to \infty} \P(\forall t \in [0,T]:-(1-\varepsilon)Y_1(t) \leq W_n(t) \leq (1-\varepsilon)Y_2(t)) \geq 1 - \zeta.
	\end{equation}
	\item There exists some deterministic and measurable function $w$ on $[0,T]$, such that:
	\begin{equation}
		W_n(t)/n \overset{\P}{\to} w(t), \quad \text{for almost every $t \in [0,T]$}.
	\end{equation}
\end{enumerate}
Then $n^{-1} \log \mathcal{E}(Z_n)_T \overset{\P}{\to} G(T)$, where:
\begin{equation}
	G(T) := \int_0^T \left[\alpha_1(s)y_1(s)\log\left(1+\frac{w(s)}{y_1(s)}\right) + \alpha_2(s)y_2(s)\log\left(1-\frac{w(s)}{y_2(s)}\right)\right]ds.
\end{equation}
If $G(T) > 0$, then $\P(\sup_{t\ge0}\mathcal{E}(Z_n)_t\ge1/\alpha)\to1$ for every $\alpha \in (0,1]$.
\end{proposition}
\begin{proof}

Let $\zeta\in(0,1)$, let $\varepsilon$ be as in the third condition, and let $\kappa:=\min_{j}\inf_{t\le T}y_j(t)/2$.
Let $F_n$ be the event on which $\sup_{t \le T}|Y_j(t)/n - y_j(t)| < \kappa$ for $j=1,2$ and $-(1-\varepsilon)Y_1 \leq W_n \leq (1-\varepsilon)Y_2$ on $[0,T]$, so that $\liminf_{n} \P(F_n) \geq 1 - \zeta$.
On $F_n$ we have $T\wedge\tau_n=T$, and the logarithms in $\Lambda_n$ and $V_n$ are bounded by $C:=\max(|\log\varepsilon|,\log(1+1/\kappa))$ on $[0,T]$, as are those in $G(T)$.
We define:
\begin{equation}
\begin{aligned}
	g_n(s) &:= \frac{1}{n}\mathbf{1}\{F_n\}\left[\alpha_1(s)Y_1(s)\log\left(1+\frac{W_n(s)}{Y_1(s)}\right) + \alpha_2(s)Y_2(s)\log\left(1-\frac{W_n(s)}{Y_2(s)}\right)\right] + \mathbf{1}\{F_n^c\}\,g(s), \\
	g(s) &:= \alpha_1(s)y_1(s)\log\left(1+\frac{w(s)}{y_1(s)}\right) + \alpha_2(s)y_2(s)\log\left(1-\frac{w(s)}{y_2(s)}\right).
\end{aligned}
\end{equation}
Then $|g_n|,|g|\le C(\alpha_1+\alpha_2)$, which is integrable on $[0,T]$, and $g_n(s) \overset{\P}{\to} g(s)$ for almost every $s$.
Dominated convergence gives:
\begin{equation}
	\E\left[\left|\int_0^T [g_n(s) - g(s)]\,ds\right|\right] \leq \int_0^T \E[|g_n(s) - g(s)|]\,ds \to 0.
\end{equation}
Since $\Lambda_n(T)/n=\int_0^Tg_n(s)\,ds$ on $F_n$ and $\zeta$ is arbitrary, $\Lambda_n(T)/n \overset{\P}{\to} G(T)$.
Similarly, $V_n(T)/n \le C^2[A_1(T)+A_2(T)]$ on $F_n$, so $V_n(T)/n^2 \overset{\P}{\to} 0$.

The proof of Theorem~\ref{thm:consistency-general} with $r_n=n$ and $t_n=T$ gives the first claim, and the theorem with $\beta=G(T)/2$ gives the second.

\end{proof}

\begin{example}[Oracle weights]\label{ex:oracle-weights}

Let $W_n$ be the oracle weight \eqref{eq:oracle-app}, and suppose that the hazard ratio $\theta$ is bounded and bounded away from zero on $[0,T]$.
Suppose also that $n_j/n\to\gamma_j\in(0,1)$, and that the follow-up times in each group are independent and identically distributed with a continuous distribution.
The Glivenko--Cantelli theorem~\Citep[Theorem~19.1]{vandervaart1998} then gives the second condition of Proposition~\ref{prop:consistency}:
\begin{equation}\label{eq:Glivenko-Cantelli}
	\sup_{t \in [0,T]} |Y_j(t)/n - y_j(t)| \overset{\P}{\to} 0, \quad j=1,2,
\end{equation}
with $y_j(t) := \gamma_j \P(\widetilde{T}_{1j} \geq t)$.
The functions $y_j$ are continuous, and they are bounded away from zero on $[0,T]$ when $\P(\widetilde{T}_{1j}\ge T)>0$.
The oracle weight then satisfies \eqref{eq:margin} with a constant $\varepsilon_n$, so the first and third conditions hold.
The continuous mapping theorem gives the fourth condition with $w:=(1-\theta)y_1y_2/(y_1+\theta y_2)$.
Substitution of $w$ into $G(T)$ gives:
\begin{equation}
	G(T) = \int_0^T \overline{\lambda}(t)\mathrm{KL}(\overline{p}(t)\,\|\,\overline{p}_0(t)) \, dt,
\end{equation}
with $\overline{\lambda} := \alpha_1y_1 + \alpha_2y_2$, $\overline{p}_0 := y_1/(y_1+y_2)$ and $\overline{p} := (y_1+w)/(y_1+y_2)$.
The Kullback--Leibler divergence is nonnegative, and it vanishes if and only if $\overline{p}(t) = \overline{p}_0(t)$, that is, if and only if $\theta(t)=1$.
Hence $G(T) > 0$ if and only if $\alpha_1 > 0$ and $\theta \neq 1$ on a subset of $[0,T]$ with positive Lebesgue measure.

\end{example}

\subsection{Mixtures over the parameter}
\label{s:power-mixtures}

We consider a family of oracle weights $\{W_\eta:\eta\in H\}$ with hazard ratios $\theta_\eta(t)\in(0,\infty)$.
We write $\mathcal{E}(Z_n^\eta)$ for the test martingale with weight $W_\eta$, and, for a probability measure $\pi$ on $H$:
\begin{equation}\label{eq:mixture-app}
\mathcal{E}(Z_n^\pi)_t:=\int\mathcal{E}(Z_n^\eta)_t\,\pi(d\eta),
\end{equation}
which is the mixture of Section~\ref{s:mixtures}.
We assume that $(t,\eta)\mapsto\theta_\eta(t)$ is measurable, so that \eqref{eq:mixture-app} is well defined, and that $t\mapsto\theta_\eta(t)$ is right-continuous for every $\eta$.
For a fixed $T>0$ we define the following pseudometric on $H$:
\begin{equation}\label{eq:d-def}
\rho(\eta,\eta'):=2\sup_{t\in[0,T]}|\log\theta_\eta(t)-\log\theta_{\eta'}(t)|\in[0,\infty],
\end{equation}
and the balls $B_\delta(\eta_0):=\{\eta\in H:\rho(\eta,\eta_0)<\delta\}$.
By right-continuity, the supremum in \eqref{eq:d-def} can be taken over rational $t$, so the balls are measurable.

\begin{lemma}\label{lem:lipschitz}
For all $\eta,\eta'\in H$, all $n$ and all $t\le T$:
\begin{equation}\label{eq:lipschitz}
|\log\mathcal{E}(Z_n^\eta)_t-\log\mathcal{E}(Z_n^{\eta'})_t|
\leq n\,\rho(\eta,\eta').
\end{equation}
Consequently:
\begin{enumerate}
	\item If $n^{-1}\log\mathcal{E}(Z_n^\eta)_T\overset{\P}{\to}G(\eta)$ and $n^{-1}\log\mathcal{E}(Z_n^{\eta'})_T\overset{\P}{\to}G(\eta')$, then $|G(\eta)-G(\eta')|\le \rho(\eta,\eta')$.
	\item If $(H,\rho)$ is totally bounded and $n^{-1}\log\mathcal{E}(Z_n^\eta)_T\overset{\P}{\to}G(\eta)$ for every $\eta\in H$, then:
	\begin{equation}
		\sup_{\eta\in H}|n^{-1}\log\mathcal{E}(Z_n^\eta)_T-G(\eta)|\overset{\P}{\to}0.
	\end{equation}
\end{enumerate}
\end{lemma}
\begin{proof}
By \eqref{eq:logE-N}, $\log\mathcal{E}(Z_n^\eta)_t=\int_0^{t\wedge\tau_n}\ell_1^\eta\,dN_1+\int_0^{t\wedge\tau_n}\ell_2^\eta\,dN_2$, where:
\begin{equation}
\ell_1^\eta:=\log\left(\frac{Y}{Y_1+\theta_\eta Y_2}\right),\qquad
\ell_2^\eta:=\log\theta_\eta+\log\left(\frac{Y}{Y_1+\theta_\eta Y_2}\right).
\end{equation}
For fixed $y_1,y_2>0$ the function $u\mapsto\log(y_1+e^uy_2)$ has derivative $e^uy_2/(y_1+e^uy_2)\in(0,1)$, so it is $1$-Lipschitz.
Hence, at every $s\le\tau_n$:
\begin{equation}
|\ell_1^\eta(s)-\ell_1^{\eta'}(s)|\le|\log\theta_\eta(s)-\log\theta_{\eta'}(s)|,\qquad
|\ell_2^\eta(s)-\ell_2^{\eta'}(s)|\le2|\log\theta_\eta(s)-\log\theta_{\eta'}(s)|.
\end{equation}

A sum over the $N(t) \leq n$ events in $[0,t\wedge\tau_n]$ gives \eqref{eq:lipschitz}.

The first assertion follows by dividing \eqref{eq:lipschitz} by $n$ and letting $n\to\infty$.
For the second assertion, let $B_\delta(\eta_1),\ldots,B_\delta(\eta_m)$ be a finite covering of $H$.
For $\eta\in H$ pick $k$ with $\rho(\eta,\eta_k)<\delta$, so that, thanks to \eqref{eq:lipschitz} and the first assertion:
\begin{equation}
|n^{-1}\log\mathcal{E}(Z_n^\eta)_T-G(\eta)|
\leq 2\delta+|n^{-1}\log\mathcal{E}(Z_n^{\eta_k})_T-G(\eta_k)|.
\end{equation}

Hence:
\begin{equation}
	\sup_{\eta \in H}|n^{-1}\log\mathcal{E}(Z_n^\eta)_T-G(\eta)| \leq 2\delta+\max_{k \leq m}|n^{-1}\log\mathcal{E}(Z_n^{\eta_k})_T-G(\eta_k)|,
\end{equation}
so $\sup_{\eta \in H}|n^{-1}\log\mathcal{E}(Z_n^\eta)_T-G(\eta)| \overset{\P}{\to} 0$ as $\delta \in (0,1)$ is arbitrary.
\end{proof}

A totally bounded pseudometric space is separable.
The support of $\pi$ with respect to $\rho$,
\begin{equation}
\operatorname{supp}\pi:=\{\eta\in H:\pi(B_\delta(\eta))>0\text{ for all }\delta>0\},
\end{equation}
is therefore closed and has $\pi(\operatorname{supp}\pi)=1$, because its complement is a countable union of $\pi$-null balls.
\begin{proposition}\label{prop:mixture}
Let $T>0$, let $(H,\rho)$ be totally bounded, and suppose that $n^{-1}\log\mathcal{E}(Z_n^\eta)_T\overset{\P}{\to}G(\eta)$ for every $\eta\in H$, for some function $G:H\to\mathbb{R}$.
Then, for every probability measure $\pi$ on $H$:
\begin{equation}
n^{-1}\log\mathcal{E}(Z_n^\pi)_T\overset{\P}{\to}G_\pi:=\sup_{\eta\in\operatorname{supp}\pi}G(\eta).
\end{equation}
If $G_\pi>0$, then $\P(\sup_{t\ge0}\mathcal{E}(Z_n^\pi)_t\ge1/\alpha)\to1$ for every $\alpha\in(0,1]$.
\end{proposition}
\begin{proof}
Since $\pi(\operatorname{supp}\pi)=1$, \eqref{eq:mixture-app} gives $\mathcal{E}(Z_n^\pi)_T\le\sup_{\eta\in\operatorname{supp}\pi}\mathcal{E}(Z_n^\eta)_T$, and by the second assertion of Lemma~\ref{lem:lipschitz}:
\begin{equation}
n^{-1}\log\mathcal{E}(Z_n^\pi)_T
\le\sup_{\eta\in\operatorname{supp}\pi}n^{-1}\log\mathcal{E}(Z_n^\eta)_T
\le G_\pi+\sup_{\eta\in H}|n^{-1}\log\mathcal{E}(Z_n^\eta)_T-G(\eta)|
=G_\pi+o_\P(1).
\end{equation}

For a lower bound, let $\delta > 0$ be arbitrary, and let $\eta_0\in\operatorname{supp}\pi$ be such that $G(\eta_0) \geq G_\pi -\delta$.
Because $\pi(B_r(\eta_0))>0$ for every $r>0$, there is a sequence $r_n\downarrow0$ with $n^{-1}\log\pi(B_{r_n}(\eta_0))\to0$.
For $\eta\in B_{r_n}(\eta_0)$, Lemma~\ref{lem:lipschitz} gives $\log\mathcal{E}(Z_n^\eta)_T\ge\log\mathcal{E}(Z_n^{\eta_0})_T-nr_n$, so:
\begin{equation}
\begin{aligned}
n^{-1}\log\mathcal{E}(Z_n^\pi)_T
&\ge n^{-1}\log\int_{B_{r_n}(\eta_0)}\mathcal{E}(Z_n^\eta)_T\,\pi(d\eta)
\ge n^{-1}\log\mathcal{E}(Z_n^{\eta_0})_T-r_n+n^{-1}\log\pi(B_{r_n}(\eta_0))\\
&=G(\eta_0)+o_\P(1) \\
&\geq G_\pi - \delta + o_\P(1).
\end{aligned}
\end{equation}
Since $\delta$ is arbitrary, the two bounds give $n^{-1}\log\mathcal{E}(Z_n^\pi)_T \overset{\P}{\to} G_\pi$.
The last claim follows as in Theorem~\ref{thm:consistency-general}.
\end{proof}

Proposition~\ref{prop:mixture} requires a parameter space that is totally bounded with respect to $\rho$, and it identifies the growth rate of the mixture exactly.
Power one needs much less.
The mixture distribution only has to assign positive mass to every neighborhood of a single parameter value with a positive growth rate.
\begin{proposition}\label{prop:mixture-general}
Let $T>0$, let $\pi$ be a probability measure on $H$, and let $\eta_0\in H$ be such that
\begin{enumerate}
	\item $n^{-1}\log\mathcal{E}(Z_n^{\eta_0})_T\overset{\P}{\to}G_0$ for some $G_0\in\mathbb{R}$, and
	\item $\pi(B_\delta(\eta_0))>0$ for every $\delta>0$.
\end{enumerate}
Then:
\begin{equation}\label{eq:mixture-lower}
n^{-1}\log\mathcal{E}(Z_n^\pi)_T\ge G_0+o_\P(1),
\end{equation}
and if $G_0>0$, then $\P(\sup_{t\ge0}\mathcal{E}(Z_n^\pi)_t\ge1/\alpha)\to1$ for every $\alpha\in(0,1]$.
If in addition
\begin{enumerate}
	\item[3.] $\sup_{\eta\in H}n^{-1}\log\mathcal{E}(Z_n^\eta)_T\le n^{-1}\log\mathcal{E}(Z_n^{\eta_0})_T+o_\P(1)$,
\end{enumerate}
then $n^{-1}\log\mathcal{E}(Z_n^\pi)_T\overset{\P}{\to}G_0$.
\end{proposition}
\begin{proof}
The lower bound is the second half of the proof of Proposition~\ref{prop:mixture}, which uses only Lemma~\ref{lem:lipschitz} on the balls $B_{r_n}(\eta_0)$, condition~2 to choose $r_n\downarrow0$ with $n^{-1}\log\pi(B_{r_n}(\eta_0))\to0$, and condition~1 for the limit.
If $G_0>0$, the power tends to one as in Theorem~\ref{thm:consistency-general}.
Under condition~3, $n^{-1}\log\mathcal{E}(Z_n^\pi)_T\le\sup_{\eta}n^{-1}\log\mathcal{E}(Z_n^\eta)_T\le G_0+o_\P(1)$ by \eqref{eq:mixture-app}, which with \eqref{eq:mixture-lower} gives the convergence.
\end{proof}

Condition~3 is not automatic when $H$ is large, and it is where the size of the family enters.
By Lemma~\ref{lem:lipschitz}, it holds when a maximizer $\widehat{\eta}_n$ of $\eta\mapsto\log\mathcal{E}(Z_n^\eta)_T$ satisfies $\rho(\widehat{\eta}_n,\eta_0)\overset{\P}{\to}0$.

Condition~2 is a statement about $\pi$ alone.
It holds for a finite mixture with $\eta_0$ among its atoms.
It also holds for a Euclidean parameter $\eta$ with $\eta\mapsto\log\theta_\eta(t)$ continuous uniformly in $t$, when $\pi$ has a Lebesgue density that is continuous and positive at $\eta_0$.
Neither condition restricts the values of $\eta$ away from $\eta_0$: the mixture may spread its mass over parameters with negative growth rate, or over infinitely many dimensions, without affecting \eqref{eq:mixture-lower}.

\begin{example}[Proportional hazards]

Let $W_\theta$ be the oracle weight for the constant hazard ratio $\theta$, and let the data have hazards $\alpha_1$ and $\alpha_2=\theta^\ast\alpha_1$ with $\theta^\ast \in (0, \infty)$.
Under the assumptions of Example~\ref{ex:oracle-weights}, Proposition~\ref{prop:consistency} with $w_\theta := (1-\theta)y_1y_2/(y_1+\theta y_2)$ gives:
\begin{equation}
	n^{-1}\log \mathcal{E}(Z_n^\theta)_T \overset{\P}{\to} G(\theta) = \int_0^T \overline{\lambda}(t)[\mathrm{KL}(\overline{p}_{\theta^\ast}(t)\,\|\,\overline{p}_0(t)) - \mathrm{KL}(\overline{p}_{\theta^\ast}(t)\,\|\,\overline{p}_\theta(t))]dt,
\end{equation}
with $\overline{\lambda} = \alpha_1y_1 + \alpha_2y_2$, $\overline{p}_0 = y_1/(y_1+y_2)$ and $\overline{p}_\theta := (y_1 + w_\theta)/(y_1+y_2) = y_1/(y_1+\theta y_2)$.
At $\theta = \theta^\ast$ this is the growth rate of Example~\ref{ex:oracle-weights}.
The pseudometric $\rho(\theta, \theta') = 2|\log \theta - \log\theta'|$ is a metric on $(0,\infty)$ that is bounded on compact sets, and the $\rho$-support of $\pi$ is its Euclidean support.
If $\pi$ has compact support, Proposition~\ref{prop:mixture} gives:
\begin{equation}
	n^{-1}\log \mathcal{E}(Z_n^\pi)_T \overset{\P}{\to} \sup_{\theta \in \operatorname{supp}\pi}G(\theta),
\end{equation}
which is positive if $G(\theta) > 0$ for some $\theta \in \operatorname{supp} \pi$, for instance if $\theta^\ast \in \operatorname{supp} \pi$ and $\theta^\ast\neq1$.
If $\pi$ assigns positive mass to every neighborhood of $\theta^\ast$, for instance through a continuous and positive Lebesgue density, Proposition~\ref{prop:mixture-general} gives:
\begin{equation}
	n^{-1}\log \mathcal{E}(Z_n^\pi)_T \geq  G(\theta^\ast) + o_\P(1).
\end{equation}
In either case, $\P(\sup_{t \geq 0} \mathcal{E}(Z_n^\pi)_t \geq 1/\alpha) \to 1$ when $\theta^\ast \neq 1$.
\end{example}

\subsection{The time-varying prequential test}
\label{s:power-preq}

We show that the power of the time-varying prequential test tends to one when the grid contains a width that shrinks with $n$.
The oracle test martingale $\mathcal{E}(Z^\ast)$ has the growth rate of Example~\ref{ex:oracle-weights}:
\begin{equation}\label{eq:preq-Gstar}
G^\ast(T):=\int_0^T\overline{\lambda}(t)\,\mathrm{KL}(\overline{p}(t)\,\|\,\overline{p}_0(t))dt,
\end{equation}
with $\overline{p}=y_1/(y_1+\theta y_2)$.
It is positive if and only if $\theta$ differs from one on a set of positive measure in $[0,T]$.

\begin{theorem}[Asymptotic power]\label{thm:preq-shrink}
Assume (A1) and (A2) and that $a>0$.
Suppose that $\alpha_1$ is bounded away from zero on $[0,T]$.
Let $h_n>0$ be deterministic widths with:
\begin{equation}\label{eq:preq-rates}
h_n\to0,\qquad nh_n^2\to\infty.
\end{equation}
Let $\mathcal{H}_n$ be a grid of $m$ widths in $(0,\infty]$ that contains $h_n$, with $m$ fixed.
Then:
\begin{itemize}
  \item[(i)] $\widehat{\theta}_{h_n}(t)\overset{\P}{\to}\theta(t)$ for almost every $t\in(0,T]$.
  \item[(ii)] $n^{-1}\log\mathcal{E}(Z^{h_n})_T\overset{\P}{\to}G^\ast(T)$.
  \item[(iii)] If $\theta$ differs from one on a set of positive measure in $[0,T]$, then $\P(\sup_{t\ge0}\mathcal{E}(Z^{\mathcal{H}_n})_t\ge1/\alpha)\to1$ for every $\alpha\in(0,1]$.
\end{itemize}
\end{theorem}

\begin{proof}

\emph{Part (i).}
Fix $t\in(0,T]$ with $\delta^{-1}\int_{t-\delta}^{t}|\alpha_j(u)-\alpha_j(t)|\,du\to0$ as $\delta\downarrow0$ for $j=1,2$.
Almost every $t$ has this property by the Lebesgue differentiation theorem.
As in the proof of Proposition~\ref{prop:preq-unif}, we substitute $dN_j=Y_j\alpha_j\,du+dM_j$ into $Q_j(t)$ with $h=h_n$:
\begin{equation}\label{eq:preq-decomp-hn}
\frac{Q_j(t)}{nh_n}=\frac{1}{nh_n}\int_0^te^{-(t-u)/h_n}R(u)\alpha_j(u)\,du+\frac{1}{nh_n}\int_{[0,t)}e^{-(t-u)/h_n}\frac{R(u)}{Y_j(u)}\,dM_j(u).
\end{equation}
The integral in the second term has second moment at most $nh_n\sup_{u\le T}\alpha_j(u)/2$, because $R^2/Y_j\le n$, so the second term is $O_\P((nh_n)^{-1/2})$.
After the substitution $u=t-h_nx$, the first term is:
\begin{equation}\label{eq:preq-drift-hn}
\int_0^{t/h_n}e^{-x}\,\frac{R(t-h_nx)}{n}\,\alpha_j(t-h_nx)\,dx,
\end{equation}
which converges to $r(t)\alpha_j(t)$ by (A2) and the choice of $t$.
Statement (i) follows from the continuous mapping theorem, because $r(t)\alpha_1(t)>0$ and $a/(nh_n)\to0$.

\emph{Part (ii).}
We verify the conditions of Proposition~\ref{prop:consistency} for the weight of $\mathcal{E}(Z^{h_n})$.
Condition~1 holds because $\widehat{\theta}_{h_n}\in[a/(a+n),(a+n)/a]$, condition~2 is (A2), and part (i) gives condition~4 with $w^\ast:=(1-\theta)y_1y_2/(y_1+\theta y_2)$.
For condition~3 we bound $\widehat{\theta}_{h_n}$ on $[h_n,T]$ and on $[0,h_n]$ separately.

On $[h_n,T]$ we split $Q_j$ as in \eqref{eq:preq-decomp-hn}:
\begin{equation}\label{eq:preq-DL}
Q_j(t)=\underbrace{\int_0^te^{-(t-u)/h_n}R(u)\alpha_j(u)\,du}_{=:D_j(t)}+\underbrace{\int_{[0,t)}e^{-(t-u)/h_n}\frac{R(u)}{Y_j(u)}\,dM_j(u)}_{=:L_j(t)}.
\end{equation}
By (A1), $cD_1\le D_2\le D_1/c$.
Because $e^{-(t-u)/h_n}\ge e^{-1}$ for $u\in[t-h_n,t]$, (A2) gives $D_1(t)\ge\kappa\,nh_n$ for all $t\in[h_n,T]$ with probability tending to one, where $\kappa:=\inf_{u\le T}\alpha_1(u)\inf_{u\le T}r(u)/(2e)$.
Integration by parts and Doob's inequality give $\sup_{t\le T}|L_j(t)|=O_\P(\sqrt{n})$, so $|L_j|\le cD_1/3$ on $[h_n,T]$ with probability tending to one by \eqref{eq:preq-rates}.
On this event, for all $t\in[h_n,T]$:
\begin{equation}\label{eq:preq-WHAT}
\frac{c}{2}\le\frac{a+(2c/3)D_1(t)}{a+(1+c/3)D_1(t)}\le\widehat{\theta}_{h_n}(t)=\frac{a+D_2(t)+L_2(t)}{a+D_1(t)+L_1(t)}\le\frac{a+(1/c+c/3)D_1(t)}{a+(1-c/3)D_1(t)}\le\frac{2}{c}.
\end{equation}

On $[0,h_n]$ we have $e^{-(t-u)/h_n}\in[e^{-1},1]$ for $u<t$, and therefore:
\begin{equation}\label{eq:preq-early}
e^{-1}\int_{[0,t)}\frac{R}{Y_j}\,dN_j\le Q_j(t)\le\int_{[0,t)}\frac{R}{Y_j}\,dN_j.
\end{equation}
For $\nu\in\mathbb{R}$ the process
\begin{equation}\label{eq:preq-expmart}
\exp\left(\nu\int_0^t\frac{R}{Y_j}\,dN_j-\int_0^t(e^{\nu R(u)/Y_j(u)}-1)Y_j(u)\alpha_j(u)\,du\right)
\end{equation}
is the Dol\'eans-Dade exponential of $\int_0^\cdot(e^{\nu R/Y_j}-1)dM_j$ by \eqref{eq:ddgeneral}, and hence a nonnegative supermartingale with initial value one.
Let $x>0$ and $C_x:=(e/c)(1+2x/a)$.
Because $e^{\nu y}-1\le y(e^{\nu}-1)$ for $y=R/Y_j\in[0,1]$, Ville's inequality~\citep{ville1939} with $\nu=\pm1$ gives, with probability at least $1-4e^{-x}$, for $j=1,2$ and all $t\in[0,T]$:
\begin{equation}\label{eq:preq-ville}
\int_{[0,t)}\frac{R}{Y_j}\,dN_j\le(e-1)\int_0^tR(u)\,\alpha_j(u)\,du+x,
\qquad
\int_0^tR(u)\,\alpha_j(u)\,du\le\frac{e}{e-1}\left(\int_{[0,t)}\frac{R}{Y_j}\,dN_j+x\right).
\end{equation}
With $c\alpha_1\le\alpha_2\le\alpha_1/c$ from (A1), these bounds give, for all $t\in[0,T]$:
\begin{equation}\label{eq:preq-early-ratio}
\frac{1}{C_x}\le\frac{a+\int_{[0,t)}(R/Y_2)\,dN_2}{a+\int_{[0,t)}(R/Y_1)\,dN_1}\le C_x.
\end{equation}
With \eqref{eq:preq-early}, $\widehat{\theta}_{h_n}(t)\in[1/(eC_x),eC_x]$ for all $t\in[0,h_n]$ on this event.

Let $\zeta>0$, $x:=\log(8/\zeta)$ and $\varepsilon:=1/(eC_x)\le c/2$.
The estimate then lies in $[\varepsilon,1/\varepsilon]$ on $[0,T]$ with limiting probability at least $1-\zeta/2$, which gives condition~3.
Proposition~\ref{prop:consistency} gives $n^{-1}\log\mathcal{E}(Z^{h_n})_T\overset{\P}{\to}G(T)$ with $w=w^\ast$, and $G(T)=G^\ast(T)$ by Example~\ref{ex:oracle-weights}.

\emph{Part (iii).}
The assumption on $\theta$ gives $G^\ast(T)>0$.
Part (ii) gives $\mathcal{E}(Z^{\mathcal{H}_n})_T\ge\mathcal{E}(Z^{h_n})_T/m\ge\exp(nG^\ast(T)/2)/m$ with probability tending to one, and the right-hand side exceeds $1/\alpha$ for $n$ large enough.
\end{proof}

The width $h_n=Ln^{-1/3}$ satisfies the rate conditions in \eqref{eq:preq-rates}.
The width ranges from about $L/6$ at $n=200$ to about $L/13$ at $n=2000$.
The fixed widths in the grid do not affect the first-order rate, but they explain the finite-sample behavior.
It can be shown along the same lines, with part (i) replaced by Proposition~\ref{prop:preq-unif} and $h_n$ by a time $\delta_n$ with $A_1(\delta_n)=n^{-1/4}$, that $n^{-1}\log\mathcal{E}(Z^h)_T\overset{\P}{\to}G_h(T)$ for every fixed $h\in(0,\infty]$ under (A1) and (A2) with $a>0$, where:
\begin{equation}\label{eq:preq-Gh}
G_h(T):=G^\ast(T)-\int_0^T\overline{\lambda}(t)\,\mathrm{KL}(\overline{p}(t)\,\|\,\overline{p}_h(t))dt,\qquad\overline{p}_h:=\frac{y_1}{y_1+\overline{\theta}_hy_2}.
\end{equation}
The rate is the oracle rate minus a penalty for predicting with the lagged average $\overline{\theta}_h$ instead of $\theta$, and a grid of fixed widths grows at the rate of its best width.

\section{Tied event times}
\label{s:ties}

The main text assumes that no two events occur at the same time.
Ties occur in practice.
We break ties at random and average over the random orders.
This returns to the setting without ties, so all tests of the main text apply.

Ties arise from atoms in the distribution of the event times.
We let the cumulative hazard $A_j$ of group~$j$ be any nondecreasing right-continuous function with $A_j(0)=0$ and jumps $\Delta A_j(t):=A_j(t)-A_j(t-)\le1$.
The jump $\Delta A_j(t)$ is the probability of an event at $t$ for a subject at risk at $t$.
We keep the random censorship model and the processes $N_j$ and $Y_j$ of Section~\ref{s:setup}.
The event indicator of Section~\ref{s:setup} counts a tie between $T_{ij}$ and $C_{ij}$ as an event, so a subject censored at $t$ belongs to the risk set $Y_j(t)$.
This convention is standard for tied survival data and is implicit in the methods of Breslow and Efron~\citep{breslow1974covariance,efron1977efficiency}.
Independent censoring makes $M_j(t):=N_j(t)-\int_0^tY_j(s)\,dA_j(s)$ a martingale~\citep{andersen1993statistical}.
The null hypothesis is $H_0:A_1=A_2$, with common cumulative hazard $A$.

Under $H_0$ the group counts at a tied time are hypergeometric.
We fix a time $t$ with $d:=\Delta N(t)$ events, of which $d_j:=\Delta N_j(t)$ fall in group~$j$.
Given $\mathcal{F}_{t-}$, the subjects at risk at $t$ have events at $t$ independently, each with probability $\Delta A(t)$.
So $d_1$ and $d_2$ are independent binomial counts with sizes $Y_1(t)$ and $Y_2(t)$ and the same success probability.
Given the total $d$, the common jump $\Delta A(t)$ cancels and $d_1$ is hypergeometric:
\begin{equation}\label{eq:hyp}
\P(d_1=m\mid\mathcal{F}_{t-},\,d)=\binom{Y_1(t)}{m}\binom{Y_2(t)}{d-m}\binom{Y(t)}{d}^{-1}.
\end{equation}
Equivalently, the set of subjects with an event at $t$ is a uniformly random subset of size $d$ of the risk set.

We order the $d$ tied events uniformly at random and process them one at a time.
Let $\ell_1,\ldots,\ell_d\in\{1,2\}$ be the group labels in this order.
The risk sets shrink along the order:
\begin{equation}\label{eq:risk-shrink}
y_j^{(1)}:=Y_j(t),\qquad y_j^{(m+1)}:=y_j^{(m)}-\mathbf{1}\{\ell_m=j\},\qquad y^{(m)}:=y_1^{(m)}+y_2^{(m)}.
\end{equation}
The tie-broken data have no ties, so we apply the construction of the main text to this sequence of labels and risk sets.
The weight $W^{(m)}$ at step $m$ may depend on $\mathcal{F}_{t-}$ and on $\ell_1,\ldots,\ell_{m-1}$, and satisfies $-y_1^{(m)}\le W^{(m)}\le y_2^{(m)}$.
The factor for the tied events at $t$ is the product of the one-event factors of Section~\ref{s:construction} along the order:
\begin{equation}\label{eq:seq-factor}
F(\ell):=\prod_{m=1}^{d}\left(1+W^{(m)}\left(\frac{\mathbf{1}\{\ell_m=1\}}{y_1^{(m)}}-\frac{\mathbf{1}\{\ell_m=2\}}{y_2^{(m)}}\right)\right).
\end{equation}
The average over all orders removes the external randomization:
\begin{equation}\label{eq:avg-factor}
\overline{F}:=\binom{d}{d_1}^{-1}\sum_{\ell}F(\ell),
\end{equation}
where the sum runs over all label sequences with $d_1$ ones and $d_2$ twos.
For $d=1$ both factors equal the factor of the main text.

\begin{proposition}\label{prop:ties}
Under $H_0$, the tie-broken events satisfy for every $t$ and every $m\le d$:
\begin{equation}\label{eq:seq-null}
\P(\ell_m=1\mid\mathcal{F}_{t-},\,d,\,\ell_1,\ldots,\ell_{m-1})=\frac{y_1^{(m)}}{y^{(m)}}.
\end{equation}
Consequently $F(\ell)$ and $\overline{F}$ are nonnegative and have conditional mean one given $\mathcal{F}_{t-}$ and $d$.
Their products over the event times are test martingales, and Ville's inequality bounds the running supremum as in the main text.
\end{proposition}

\begin{proof}
Given $\mathcal{F}_{t-}$ and $d$, the set of subjects with an event at $t$ is a uniformly random subset of size $d$ of the risk set.
A uniformly random ordering of such a subset has the law of the first $d$ entries of a uniformly random permutation of the risk set.
So the labels are draws without replacement, which is \eqref{eq:seq-null}.
The $m$-th factor in \eqref{eq:seq-factor} has conditional mean $1+W^{(m)}(1/y^{(m)}-1/y^{(m)})=1$ given the first $m-1$ labels, because $W^{(m)}$ is fixed by them.
Induction on $m$ with the tower property gives $\E[F(\ell)\mid\mathcal{F}_{t-},d]=1$.
Admissibility of $W^{(m)}$ ensures that each factor is nonnegative.
The averaged factor is the conditional expectation of $F(\ell)$ given the data, so it inherits both properties.
The product of these factors over the event times is therefore a nonnegative martingale with mean one, and Ville's inequality applies.
\end{proof}

Display \eqref{eq:seq-null} is the probability $p_0=Y_1/Y$ under $H_0$ of Section~\ref{s:lr}, evaluated on the tie-broken data.
The likelihood-ratio form of Section~\ref{s:lr} therefore carries over to tied data.

In practice we use the averaged factor $\overline{F}$, which depends on the data alone.
By concavity of the logarithm, it grows at least as fast in expectation as a single random order.
Within a block of tied events we evaluate the weight on the shrinking risk sets \eqref{eq:risk-shrink}, or we freeze it at its value at $t-$.
A fixed order, such as that of the data file, is not valid when it depends on the group, because \eqref{eq:seq-null} then fails.

The sum in \eqref{eq:avg-factor} has $\binom{d}{d_1}$ terms.
When $W^{(m)}$ depends on the earlier labels only through $y^{(m)}_1$ and $y^{(m)}_2$, a recursion over the lattice paths from $(0,0)$ to $(d_1,d_2)$ computes $\overline{F}$ in $O(d_1d_2)$ operations.
This covers the weights of the main text.
For other weights, a Monte Carlo average of $F(\ell)$ over independent random orders is a valid factor.
The R package \texttt{esurvival} on CRAN computes $\overline{F}$ through this recursion by default.

\section{Competing risks}
\label{s:competing}

The construction of Section~\ref{s:construction} extends to competing risks.
We consider $K$ mutually exclusive causes of failure~\citep{andersen1993statistical,putter2007}.
Subject~$i$ in group~$j$ has event time $T_{ij}$ and cause $D_{ij}\in\{1,\ldots,K\}$.
We observe $\widetilde{T}_{ij}$ and $\delta_{ij}$ as in Section~\ref{s:setup}, and the cause $D_{ij}$ when $\delta_{ij}=1$.
The cause-specific hazard of cause~$k$ in group~$j$ is:
\begin{equation}
\alpha_{j,k}(t):=\lim_{h\downarrow0}\frac{1}{h}\P(t\le T_{ij}<t+h,\ D_{ij}=k\mid T_{ij}\ge t),
\end{equation}
with cumulative hazard $A_{j,k}(t):=\int_0^t\alpha_{j,k}(s)\,ds$.
The cause-specific hazards of group~$j$ sum to its hazard $\alpha_j$.
We work with the cause-specific hazards only, so we need no latent failure times and no assumption on their dependence.

The cause-specific counting processes are $N_{j,k}(t):=\sum_{i=1}^{n_j}\mathbf{1}\{\widetilde{T}_{ij}\le t,\ \delta_{ij}=1,\ D_{ij}=k\}$, so $N_j=\sum_{k=1}^KN_{j,k}$.
The at-risk process $Y_j$ is that of Section~\ref{s:setup}.
We work in the filtration generated by the processes $N_{j,k}$ and $N_j^c$, and assume independent censoring and no tied event times.
The compensated counting processes $M_{j,k}(t):=N_{j,k}(t)-\int_0^tY_j(s)\alpha_{j,k}(s)\,ds$ are then mean-zero martingales~\citep{andersen1993statistical}.
Events of the other causes enter $M_{j,k}$ only through the at-risk process $Y_j$.

For a set $S\subseteq\{1,\ldots,K\}$ of causes we consider the null hypothesis:
\begin{equation}\label{eq:cr-null}
H_{0,S}:\ \alpha_{1,k}(t)=\alpha_{2,k}(t)\text{ for all }t\ge0\text{ and all }k\in S.
\end{equation}
The cause-specific null $H_{0,k}:=H_{0,\{k\}}$ compares the hazards of cause~$k$ and leaves the other causes unrestricted.
The global null $H_{0,\{1,\ldots,K\}}$ compares all cause-specific hazards, so the pair $(T_{ij},D_{ij})$ has the same distribution in both groups.
The global null implies the null hypothesis $H_0$ of the main text for the all-cause hazards, but the converse does not hold.

We let $\widehat{A}_{j,k}$ be the Nelson--Aalen estimator of $A_{j,k}$ and $X_k(t):=\widehat{A}_{1,k}(t\wedge\tau)-\widehat{A}_{2,k}(t\wedge\tau)$, with $\tau$ as in Section~\ref{s:construction}.
We choose a predictable weight $W_k$ for each cause and define:
\begin{equation}
Z(t):=\sum_{k=1}^K\int_0^{t\wedge\tau}W_k(s)\,dX_k(s).
\end{equation}
As in Lemma~\ref{lem:product}, $\mathcal{E}(Z)$ is the product of $1+\Delta Z$ over the event times.
Each event has a single cause and a single group, so $\Delta Z$ is a single term of the sum at every event time.
The Dol\'eans-Dade exponential of $Z$ is therefore the product of the cause-specific exponentials:
\begin{equation}\label{eq:cr-dd}
\mathcal{E}(Z)_t=\prod_{k=1}^K\prod_{s\le t\wedge\tau}(1+W_k(s)(\Delta\widehat{A}_{1,k}(s)-\Delta\widehat{A}_{2,k}(s))).
\end{equation}
We call $W_k$ admissible if $-Y_1\le W_k\le Y_2$ on $[0,\tau]$, which is the condition of Section~\ref{s:construction}.

\begin{theorem}\label{thm:cr}
Let $S\subseteq\{1,\ldots,K\}$, let $W_k$ be admissible for $k\in S$ and let $W_k=0$ for $k\notin S$.
Then $\mathcal{E}(Z)$ is a test martingale for $H_{0,S}$.
\end{theorem}

\begin{proof}
We follow the proof of Theorem~\ref{thm:validity} in Appendix~\ref{s:validity}.
Substitution of $dN_{j,k}(s)=dM_{j,k}(s)+Y_j(s)\alpha_{j,k}(s)\,ds$ gives as in Lemma~\ref{lem:X-mart}:
\begin{equation}
X_k(t)=\int_0^t\frac{J(s)}{Y_1(s)}\,dM_{1,k}(s)-\int_0^t\frac{J(s)}{Y_2(s)}\,dM_{2,k}(s)+\int_0^tJ(s)(\alpha_{1,k}(s)-\alpha_{2,k}(s))ds.
\end{equation}
Under $H_{0,S}$ the last term vanishes for every $k\in S$.
An event of cause~$k$ in group~1 gives $\Delta Z=W_k/Y_1\ge-1$, and an event of cause~$k$ in group~2 gives $\Delta Z=-W_k/Y_2\ge-1$.
So every factor in \eqref{eq:cr-dd} is nonnegative, and $\mathcal{E}(Z)_0=1$.
Admissibility also bounds every factor by $n$, and there are at most $n$ events, so $0\le\mathcal{E}(Z)_t\le n^n$.
The equation $\mathcal{E}(Z)_t=1+\int_0^t\mathcal{E}(Z)_{s-}\,dZ(s)$ gives under $H_{0,S}$:
\begin{equation}
\mathcal{E}(Z)_t=1+\sum_{k\in S}\left(\int_0^t\frac{J(s)\mathcal{E}(Z)_{s-}W_k(s)}{Y_1(s)}\,dM_{1,k}(s)-\int_0^t\frac{J(s)\mathcal{E}(Z)_{s-}W_k(s)}{Y_2(s)}\,dM_{2,k}(s)\right).
\end{equation}
The integrands are predictable and bounded by $n^{n+1}$, so each integral is a mean-zero martingale~\citep[sec.~II.3]{andersen1993statistical}.
Hence $\mathcal{E}(Z)$ is a nonnegative martingale with initial value one, that is, a test martingale for $H_{0,S}$.
\end{proof}

Ville's inequality applies as in Appendix~\ref{s:validity}, so we may monitor $\mathcal{E}(Z)$ continuously and reject $H_{0,S}$ once it exceeds $1/\alpha$.

For $S=\{k\}$ the test martingale is the construction of the main text applied to the cause-$k$ counting processes.
Events of the other causes then remove subjects from the risk set as censoring does.
A rejection of $H_{0,k}$ is evidence that the groups differ in the cause-$k$ hazard among subjects who are still event-free.
It is not on its own evidence about the cumulative incidence of cause~$k$, which depends on the hazards of all causes~\citep{putter2007,andersen2012competing}.

For the global null, a common weight $W_k=W$ gives $Z=\int_0^{\cdot\wedge\tau}W\,dX$, since $\sum_{k=1}^KX_k=X$.
The test martingale is then that of the main text for the all-cause hazards.
Cause-specific weights target alternatives under which the causes respond differently to treatment.
Suppose the treatment lowers the hazard of death from cancer and raises the hazard of death from other causes.
Weights of opposite sign then accumulate evidence from both causes, whereas the common weight lets the two effects cancel.

The weight $W_k$ affects only the events of cause~$k$.
The compensator of $\log\mathcal{E}(Z)$ is a sum over the causes:
\begin{equation}
\sum_{k=1}^K\int_0^{t}J(s)\left[\alpha_{1,k}(s)Y_1(s)\log\left(1+\frac{W_k(s)}{Y_1(s)}\right)+\alpha_{2,k}(s)Y_2(s)\log\left(1-\frac{W_k(s)}{Y_2(s)}\right)\right]ds.
\end{equation}
Each term is the drift in the proof of Theorem~\ref{thm:power} with $\alpha_j$ replaced by $\alpha_{j,k}$.
We therefore choose each $W_k$ with the methods of Sections~\ref{s:oracle} and~\ref{s:mixtures}, with the cause-specific hazard ratio $\theta_k:=\alpha_{2,k}/\alpha_{1,k}$ in place of $\theta$.

\section{Additional simulation results}
\label{s:sm-sim}

Unless stated otherwise, the scenarios of this appendix share the following design.
Both groups have the same number $n_1=n_2$ of subjects, which takes the values $20,40,\ldots,500$.
A subject is censored at $C_i=\min(D_i,L)$, where the dropout time $D_i$ is exponential with rate $0.1$ and follow-up ends at $L=1$.
We run $50{,}000$ replications for each scenario and sample size.
All tests have the level $\alpha=0.05$, and we monitor the test martingales continuously.
We report rejection rates and, where stated, the median of the final value $\mathcal{E}_L$ of a test martingale without stopping at a rejection.

\subsection{Null scenarios}
\label{s:sim-null}

Under the null hypothesis both groups share the hazard $\alpha(t)$.
Group~1 has $n_1$ subjects and group~2 has $n_2=rn_1$ subjects.
A subject in group~$j$ is censored at $C_i=\min(D_i,L_j)$, where $L_j$ is the end of follow-up.
The dropout time $D_i$ is exponential with rate $\nu_j$ and independent of the event time.
The five scenarios cover equal and unequal allocation, frequent and rare events, and equal and unequal censoring:
\begin{itemize}
  \item Scenario~1 has equal group sizes and the constant hazard $\alpha(t)=1$.
  Both groups have the dropout rate $\nu_1=\nu_2=0.1$, and follow-up continues until each subject has an event or drops out.
  About 91\% of the subjects have an event.
  \item Scenario~2 equals scenario~1 with the allocation ratio $r=4$.
  \item Scenario~3 has the allocation ratio $r=4$ and the low constant hazard $\alpha(t)=0.05$.
  Both groups have the dropout rate $0.1$.
  Follow-up ends at $L_1=0.3$ in group~1 and at $L_2=1$ in group~2.
  After $t=0.3$ group~1 has nobody at risk, so the later events in group~2 carry no information.
  The scenario has few events: about 15 at $n_1=200$.
  \item Scenario~4 has the allocation ratio $r=9$ and the low constant hazard $\alpha(t)=0.05$.
  Group~1, the smaller group, has the heavy dropout rate $\nu_1=2$, and group~2 has $\nu_2=0.1$.
  Follow-up continues until each subject has an event or drops out.
  About 2\% of group~1 and 33\% of group~2 have an event.
  \item Scenario~5 has equal group sizes and the inverted bathtub hazard:
  \begin{equation}
  \alpha(t)=
  \begin{cases}
  0.2, & t<0.5,\\
  1, & 0.5\le t<2.5,\\
  0.3, & t\ge2.5.
  \end{cases}
  \end{equation}
  Follow-up ends at $L_1=L_2=5$.
  A common dropout rate gives 30\% censoring in both groups.
  We find this rate by root finding on a Monte Carlo estimate of the censoring fraction from $10^5$ draws.
\end{itemize}
The group size $n_1$ takes 20 values, equally spaced on the log scale from 5 to 200.
We run $50{,}000$ replications for each scenario and sample size.
Table~\ref{tab:null-size} gives the rejection rates per scenario.
The log-rank test and MaxCombo exceed the nominal level in small samples, with rejection rates up to 0.089 and 0.094, whereas the two test martingales have rejection rates of at most 0.040.

\begin{table}[ht]
\centering
\small
\setlength{\tabcolsep}{4pt}
\begin{tabular}{llrrrrrrr}
\toprule
 & & \multicolumn{6}{c}{$n_1$} & \\
Scenario & Test & 5 & 11 & 24 & 51 & 112 & 200 & Largest \\
\midrule
1 & Log-rank & 0.073 & 0.063 & 0.057 & 0.053 & 0.052 & 0.050 & 0.073 \\
 & MaxCombo & 0.077 & 0.068 & 0.060 & 0.055 & 0.054 & 0.050 & 0.077 \\
 & Anytime-valid log-rank & 0.003 & 0.010 & 0.022 & 0.026 & 0.030 & 0.032 & 0.033 \\
 & Time-varying prequential & 0.000 & 0.006 & 0.017 & 0.025 & 0.032 & 0.035 & 0.036 \\
\addlinespace
2 & Log-rank & 0.072 & 0.062 & 0.054 & 0.053 & 0.051 & 0.053 & 0.072 \\
 & MaxCombo & 0.088 & 0.073 & 0.061 & 0.056 & 0.051 & 0.051 & 0.088 \\
 & Anytime-valid log-rank & 0.010 & 0.021 & 0.026 & 0.030 & 0.033 & 0.032 & 0.033 \\
 & Time-varying prequential & 0.004 & 0.015 & 0.027 & 0.034 & 0.038 & 0.039 & 0.040 \\
\addlinespace
3 & Log-rank & 0.041 & 0.072 & 0.088 & 0.064 & 0.037 & 0.041 & 0.089 \\
 & MaxCombo & 0.041 & 0.071 & 0.081 & 0.060 & 0.048 & 0.042 & 0.084 \\
 & Anytime-valid log-rank & 0.000 & 0.000 & 0.002 & 0.007 & 0.013 & 0.016 & 0.016 \\
 & Time-varying prequential & 0.000 & 0.000 & 0.000 & 0.000 & 0.001 & 0.003 & 0.003 \\
\addlinespace
4 & Log-rank & 0.070 & 0.066 & 0.053 & 0.046 & 0.040 & 0.045 & 0.076 \\
 & MaxCombo & 0.078 & 0.093 & 0.088 & 0.075 & 0.059 & 0.053 & 0.094 \\
 & Anytime-valid log-rank & 0.003 & 0.008 & 0.011 & 0.016 & 0.020 & 0.021 & 0.022 \\
 & Time-varying prequential & 0.000 & 0.000 & 0.000 & 0.001 & 0.003 & 0.017 & 0.017 \\
\addlinespace
5 & Log-rank & 0.072 & 0.062 & 0.057 & 0.053 & 0.052 & 0.051 & 0.072 \\
 & MaxCombo & 0.067 & 0.068 & 0.062 & 0.057 & 0.054 & 0.053 & 0.069 \\
 & Anytime-valid log-rank & 0.001 & 0.009 & 0.019 & 0.026 & 0.029 & 0.031 & 0.032 \\
 & Time-varying prequential & 0.000 & 0.007 & 0.017 & 0.025 & 0.029 & 0.032 & 0.033 \\
\bottomrule
\end{tabular}
\caption{Rejection rates under the null hypothesis per scenario, with $\alpha=0.05$, for selected numbers $n_1$ of subjects in group~1. The last column gives the largest rate over all 20 sample sizes. The Monte Carlo standard error is at most 0.0013.}
\label{tab:null-size}
\end{table}

\subsection{Delayed effect}
\label{s:sim-delayed}

The control group has the constant hazard 2.
The treatment group has the same hazard up to the onset $t_0=0.7$ and the hazard ratio $\theta^\ast=0.4$ afterwards:
\begin{equation}
\alpha_1(t)=2,
\qquad
\alpha_2(t)=
\begin{cases}
2, & t<0.7,\\
0.8, & t\ge0.7.
\end{cases}
\end{equation}

\begin{figure}[tb]
\centering
\begin{tikzpicture}[x=5cm,y=2cm]
  \fill[gray!15] (0.25,0) rectangle (0.75,2.4);
  \node[above] at (0.5,2.4) {\small onsets in the mixture};
  \draw[->] (0,0) -- (1.1,0) node[below] {$t$};
  \draw[->] (0,0) -- (0,2.6) node[left] {$\alpha_j(t)$};
  \foreach \x in {0,0.5,1} \draw (\x,0.04) -- (\x,-0.04) node[below] {\small $\x$};
  \foreach \y in {0.8,2} \draw (0.02,\y) -- (-0.02,\y) node[left] {\small $\y$};
  \draw[dotted] (0.7,0) -- (0.7,2.4);
  \node[below right] at (0.7,0.6) {\small $t_0$};
  \draw[dotted] (1,0) -- (1,2.4);
  \draw[very thick] (0,2) -- (1,2);
  \node[above] at (0.88,2) {\small control};
  \draw[thick,dashed,red] (0,1.97) -- (0.7,1.97);
  \draw[thick,dashed,red] (0.7,0.8) -- (1,0.8);
  \node[above,red] at (0.85,0.8) {\small treatment};
\end{tikzpicture}
\hfill
\begin{tikzpicture}[x=5cm,y=4.8cm]
  \fill[gray!15] (0.25,0) rectangle (0.75,1);
  \draw[->] (0,0) -- (1.1,0) node[below] {$t$};
  \draw[->] (0,0) -- (0,1.08) node[left] {$S_j(t)$};
  \foreach \x in {0,0.5,1} \draw (\x,0.02) -- (\x,-0.02) node[below] {\small $\x$};
  \foreach \y in {0.5,1} \draw (0.02,\y) -- (-0.02,\y) node[left] {\small $\y$};
  \draw[dotted] (0.7,0) -- (0.7,1);
  \node[below right] at (0.7,0.5) {\small $t_0$};
  \draw[dotted] (1,0) -- (1,1);
  \draw[very thick,domain=0:1,samples=60] plot (\x,{exp(-2*\x)});
  \draw[thick,dashed,red,domain=0:0.7,samples=40] plot (\x,{exp(-2*\x)});
  \draw[thick,dashed,red,domain=0.7:1,samples=20] plot (\x,{exp(-1.4-0.8*(\x-0.7))});
  \node[below] at (0.9,0.16) {\small control};
  \node[above,red] at (0.9,0.21) {\small treatment};
\end{tikzpicture}
\caption{Hazards (left) and survival functions (right) of the event times in the delayed-effect scenario of the main text. The control group (solid) has hazard 2 and survival function $e^{-2t}$. The treatment group (dashed) has hazard 2 before the onset $t_0=0.7$ and hazard $0.4\times2=0.8$ afterwards. Its survival function equals that of the control group up to $t_0$ and then decreases more slowly, with $S_2(1)=0.19$ against $S_1(1)=0.14$. The shaded band marks the onsets of the mixture. Follow-up ends at $L=1$.}
\label{fig:delayed-dgp}
\end{figure}
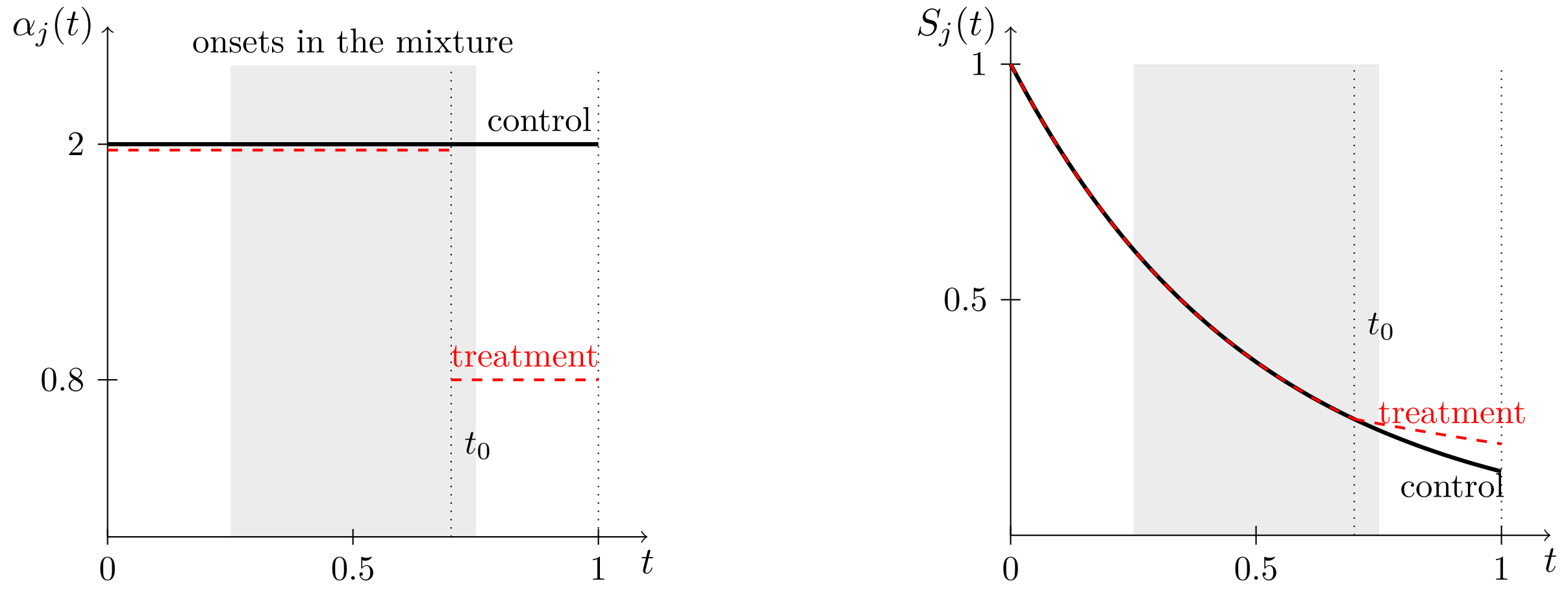

About 81\% of the subjects have an event, and about 90\% of these events occur before the onset (Figure~\ref{fig:delayed-dgp}).

The delayed-effect mixture combines the onsets $s\in\{0.25,0.30,\ldots,0.75\}$ with the hazard ratios:
\begin{equation}
\log\theta_g:=\sigma\,\Phi^{-1}\left(\frac{g-1/2}{G}\right),
\qquad
g=1,\ldots,G,
\end{equation}
with $\sigma=0.5$ and $G=20$.
These values are equally spaced quantiles of the normal distribution with mean zero and standard deviation $\sigma$.
The mixture averages the $11\times20=220$ test martingales with onset $s$ and hazard ratio $\theta_g$ with equal weights.
The mixture distribution is discrete and fixed in advance, so the mixture has no Monte Carlo error.
The time-varying prequential test uses the estimate \eqref{eq:preq-app} with $a=1/2$ and the grid $\mathcal{H}$ of Appendix~\ref{s:preq-estimator}, with $L=1$.
The anytime-valid log-rank test uses the smoothed Cox estimate of \Citet{terschure2024anytime} from all events.
The oracle uses the true onset and hazard ratio.
MaxCombo combines the Fleming--Harrington statistics FH(0,0), FH(1,0), FH(0,1) and FH(1,1)~\citep{harrington1982class,lee2007versatility}, with weights from the left-continuous Kaplan--Meier estimate of the pooled survival function.
It takes the maximum of the four absolute standardized statistics and computes its $p$-value from their joint normal distribution.

\subsection{Crossing hazards}
\label{s:sim-crossing}

\begin{figure}[tb]
\centering
\begin{tikzpicture}[x=5cm,y=1.4cm]
  \draw[->] (0,0) -- (1.1,0) node[below] {$t$};
  \draw[->] (0,0) -- (0,1.9) node[left] {$\alpha_j(t)$};
  \foreach \x in {0,0.5,1} \draw (\x,0.04) -- (\x,-0.04) node[below] {\small $\x$};
  \foreach \y in {1,1.58} \draw (0.02,\y) -- (-0.02,\y) node[left] {\small $\y$};
  \draw[dotted] (0.4,0) -- (0.4,1.8);
  \node[below right] at (0.4,0.3) {\small $t^\ast$};
  \draw[dotted] (1,0) -- (1,1.8);
  \draw[very thick] (0,1) -- (1,1);
  \node[above] at (0.2,1) {\small control};
  \draw[thick,dashed,red,domain=0:1,samples=80] plot (\x,{sqrt(\x/0.4)});
  \node[below right,red] at (0.1,0.5) {\small treatment};
\end{tikzpicture}
\hfill
\begin{tikzpicture}[x=5cm,y=4.8cm]
  \draw[->] (0,0) -- (1.1,0) node[below] {$t$};
  \draw[->] (0,0) -- (0,1.08) node[left] {$S_j(t)$};
  \foreach \x in {0,0.5,1} \draw (\x,0.02) -- (\x,-0.02) node[below] {\small $\x$};
  \foreach \y in {0.5,1} \draw (0.02,\y) -- (-0.02,\y) node[left] {\small $\y$};
  \draw[dotted] (0.4,0) -- (0.4,1);
  \node[below right] at (0.4,0.3) {\small $t^\ast$};
  \draw[dotted] (0.9,0) -- (0.9,1);
  \draw[dotted] (1,0) -- (1,1);
  \draw[very thick,domain=0:1,samples=60] plot (\x,{exp(-\x)});
  \draw[thick,dashed,red,domain=0.001:1,samples=80] plot (\x,{exp(-(0.4/1.5)*(\x/0.4)^1.5)});
  \node[below left] at (0.35,0.70) {\small control};
  \node[above right,red] at (0.35,0.79) {\small treatment};
\end{tikzpicture}
\caption{Hazards (left) and survival functions (right) of the event times in the crossing-hazards scenario of the main text. The control group (solid) has hazard 1 and survival function $e^{-t}$. The treatment group (dashed) has the Weibull hazard $(t/0.4)^{1/2}$, which is below the control hazard before $t^\ast=0.4$ and above it afterwards. The survival functions cross at $t=0.9$, with $S_2(1)=0.35$ against $S_1(1)=0.37$. Follow-up ends at $L=1$.}
\label{fig:crossing-dgp}
\end{figure}
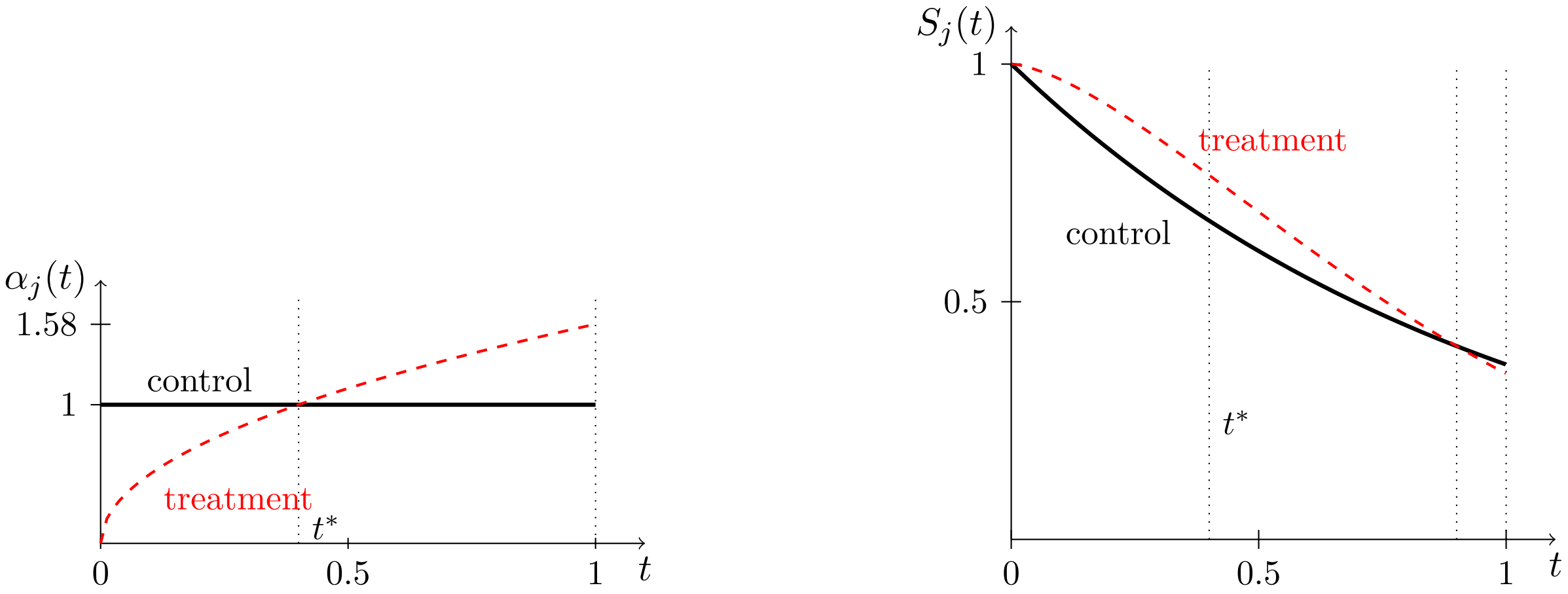

The control group has the constant hazard 1.
The treatment group has a Weibull hazard with shape $3/2$ that equals the control hazard at $t^\ast=0.4$:
\begin{equation}
\alpha_1(t)=1,
\qquad
\alpha_2(t)=\left(\frac{t}{0.4}\right)^{1/2},
\qquad
\theta(t)=\frac{\alpha_2(t)}{\alpha_1(t)}=\left(\frac{t}{0.4}\right)^{1/2}.
\end{equation}
This is the Weibull model of Section~\ref{s:crossing} with shapes $k_1=1$ and $k_2=3/2$, so $\gamma=k_1-k_2=-1/2$.
The hazard ratio rises from zero at $t=0$ through one at $t^\ast=0.4$ to $\theta(1)=1.58$ at the end of follow-up.
The treatment thus lowers the hazard early and raises it late.
The cumulative hazards are $A_1(t)=t$ and $A_2(t)=(0.4/1.5)(t/0.4)^{3/2}$.
They are equal at $t=0.4\times1.5^2=0.9$, where the survival functions cross (Figure~\ref{fig:crossing-dgp}).
At the crossing of the hazards the survival probabilities are $S_1(0.4)=0.67$ and $S_2(0.4)=0.77$.
At the end of follow-up they are $S_1(1)=0.37$ and $S_2(1)=0.35$.

About 61\% of the subjects have an event, and about 45\% of these events occur before $t^\ast$.

The crossing mixture averages the test martingales $\mathcal{E}(Z^{(t^\ast,\gamma)})$ of Section~\ref{s:crossing} with equal weights over the crossing times $t^\ast\in\{0.05,0.15,\ldots,0.95\}$ and the exponents $\gamma\in\{-2,-1.75,\ldots,2\}$.
It thus averages $10\times17=170$ test martingales.
The crossing times cover the follow-up period uniformly.
The grid of exponents is symmetric around zero, so the mixture targets both directions and the test is two-sided.
The time-varying prequential test, the anytime-valid log-rank test and MaxCombo are as in Appendix~\ref{s:sim-delayed}.
The oracle uses the true hazard ratio $\theta(t)=(t/0.4)^{1/2}$.

\subsection{Waning treatment effect}
\label{s:sim-waning}

The effect of a treatment can wane over time, for example when patients stop the treatment or when the disease develops resistance.
A waning effect is the mirror image of a delayed effect: the hazard ratio starts away from one and returns to one.
We model the log hazard ratio as constant up to a time $t_1$, linear between $t_1$ and a time $t_2\ge t_1$, and zero afterwards:
\begin{equation}\label{eq:waning}
\log\theta_\eta(t)=\omega(t)\log\theta^\ast,
\qquad
\omega(t):=
\begin{cases}
1, & t<t_1,\\
(t_2-t)/(t_2-t_1), & t_1\le t<t_2,\\
0, & t\ge t_2,
\end{cases}
\end{equation}
with parameters $\eta=(\theta^\ast,t_1,t_2)$.
The treatment has its full effect $\theta^\ast$ before $t_1$ and no effect after $t_2$.
For $t_1=t_2$ the effect stops abruptly and $\omega(t)=\mathbf{1}\{t<t_1\}$.
For $t_1=0$ the effect wanes from the start of follow-up.
For $t_1\ge L$ the model gives proportional hazards during follow-up.

The oracle weight of Section~\ref{s:oracle} with $\theta(t)=\theta_\eta(t)$ is:
\begin{equation}
W_\eta(t)=\frac{(1-\theta_\eta(t))Y_1(t)Y_2(t)}{Y_1(t)+\theta_\eta(t)Y_2(t)}.
\end{equation}
The weight shrinks toward zero between $t_1$ and $t_2$ and vanishes after $t_2$.
The oracle weight is thus zero once the effect has waned, and the test martingale keeps the evidence from the earlier events.

The waning period and the full effect are unknown in practice.
We mix uniformly over the waning periods $(t_1,t_2)$ on a grid and over $\log\theta^\ast$ with a normal distribution.
The grid contains all pairs $t_1\le t_2$ with $t_1,t_2\in\{0,L/10,\ldots,L\}$ and $t_2>0$, which gives 65 waning periods.
It includes an abrupt stop at each grid point and proportional hazards at $t_1=t_2=L$.
The uniform grid encodes no knowledge about the time at which the effect wanes.
The values of $\log\theta^\ast$ are the $G=20$ normal quantiles $\log\theta_g$ of Appendix~\ref{s:sim-delayed} with $\sigma=0.5$.
The waning mixture averages the $65\times20=1300$ test martingales $\mathcal{E}(Z^{(\theta_g,t_1,t_2)})$ with equal weights.
The normal distribution is symmetric around zero, so the mixture targets both directions and the test is two-sided.

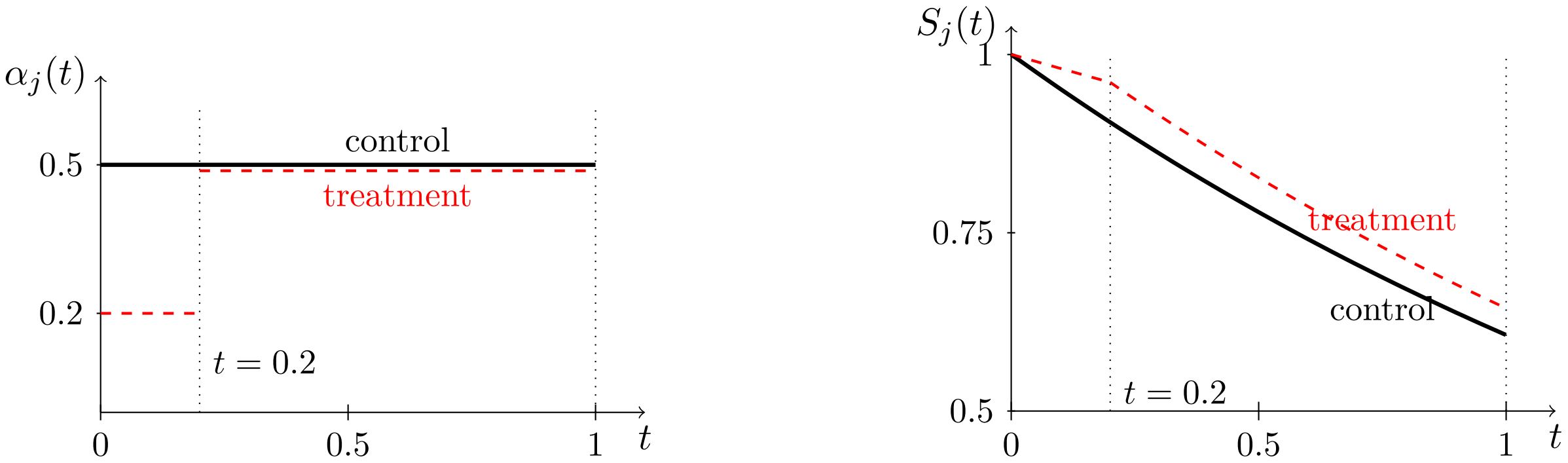
\begin{figure}[tb]
\centering
\begin{tikzpicture}[x=5cm,y=5cm]
  \draw[->] (0,0) -- (1.1,0) node[below] {$t$};
  \draw[->] (0,0) -- (0,0.68) node[left] {$\alpha_j(t)$};
  \foreach \x in {0,0.5,1} \draw (\x,0.016) -- (\x,-0.016) node[below] {\small $\x$};
  \foreach \y in {0.2,0.5} \draw (0.008,\y) -- (-0.008,\y) node[left] {\small $\y$};
  \draw[dotted] (0.2,0) -- (0.2,0.62);
  \node[below right] at (0.2,0.15) {\small $t=0.2$};
  \draw[dotted] (1,0) -- (1,0.62);
  \draw[very thick] (0,0.5) -- (1,0.5);
  \node[above] at (0.6,0.5) {\small control};
  \draw[thick,dashed,red] (0,0.2) -- (0.2,0.2);
  \draw[thick,dashed,red] (0.2,0.488) -- (1,0.488);
  \node[below,red] at (0.6,0.488) {\small treatment};
\end{tikzpicture}
\hfill
\begin{tikzpicture}[x=5cm,y=7.2cm]
  \draw[->] (0,0) -- (1.1,0) node[below] {$t$};
  \draw[->] (0,0) -- (0,0.54) node[left] {$S_j(t)$};
  \foreach \x in {0,0.5,1} \draw (\x,0.013) -- (\x,-0.013) node[below] {\small $\x$};
  \foreach \y/\l in {0/0.5,0.25/0.75,0.5/1} \draw (0.008,\y) -- (-0.008,\y) node[left] {\small $\l$};
  \draw[dotted] (0.2,0) -- (0.2,0.5);
  \node[below right] at (0.2,0.06) {\small $t=0.2$};
  \draw[dotted] (1,0) -- (1,0.5);
  \draw[very thick,domain=0:1,samples=60] plot (\x,{exp(-0.5*\x)-0.5});
  \draw[thick,dashed,red,domain=0:0.2,samples=20] plot (\x,{exp(-0.2*\x)-0.5});
  \draw[thick,dashed,red,domain=0.2:1,samples=60] plot (\x,{exp(-0.04-0.5*(\x-0.2))-0.5});
  \node[below] at (0.75,0.18) {\small control};
  \node[above,red] at (0.75,0.235) {\small treatment};
\end{tikzpicture}
\caption{Hazards (left) and survival functions (right) of the event times in the waning-effect scenario. The control group (solid) has hazard 0.5 and survival function $e^{-0.5t}$. The treatment group (dashed) has hazard $0.4\times0.5=0.2$ before $t=0.2$ and hazard 0.5 afterwards. Its survival function lies above that of the control group, with $S_2(1)=0.64$ against $S_1(1)=0.61$. The vertical axis of the survival functions starts at 0.5. Follow-up ends at $L=1$.}
\label{fig:waning-dgp}
\end{figure}

We simulate an effect that stops abruptly, which is the model \eqref{eq:waning} with $\theta^\ast=0.4$ and $t_1=t_2=0.2$.
The control group has the constant hazard 0.5.
The treatment lowers the hazard to 0.2 until $t=0.2$ and has no effect afterwards:
\begin{equation}
\alpha_1(t)=0.5,
\qquad
\alpha_2(t)=
\begin{cases}
0.2, & t<0.2,\\
0.5, & t\ge0.2.
\end{cases}
\end{equation}
The hazard ratio is $\theta(t)=0.4$ before $t=0.2$ and $\theta(t)=1$ afterwards.
The survival functions separate before $t=0.2$ and run parallel on the log scale afterwards (Figure~\ref{fig:waning-dgp}).
At $t=0.2$ the survival probabilities are $S_1(0.2)=0.90$ and $S_2(0.2)=0.96$.
At the end of follow-up they are $S_1(1)=0.61$ and $S_2(1)=0.64$.

About 36\% of the subjects have an event, and about 19\% of these events occur before the effect stops.
The events after $t=0.2$ carry no information about the treatment.

We compare the waning mixture with the time-varying prequential test, the anytime-valid log-rank test, the log-rank test and MaxCombo of Appendix~\ref{s:sim-delayed}.
The oracle uses the true hazard ratio.
Its weight vanishes after $t=0.2$, so it keeps the evidence from the earlier events.

\begin{figure}[tb]
\centering
\includegraphics[width=0.85\textwidth]{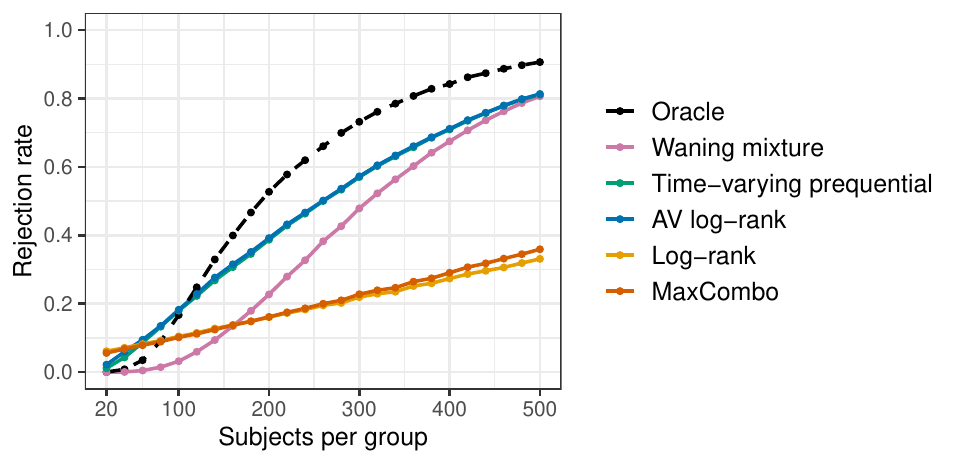}
\caption{Rejection rates under the waning effect against the number of subjects per group. The oracle (dashed black line) uses the true hazard ratio, 0.4 before $t=0.2$ and 1 afterwards.}
\label{fig:waning-power}
\end{figure}

\begin{figure}[tb]
\centering
\includegraphics[width=0.85\textwidth]{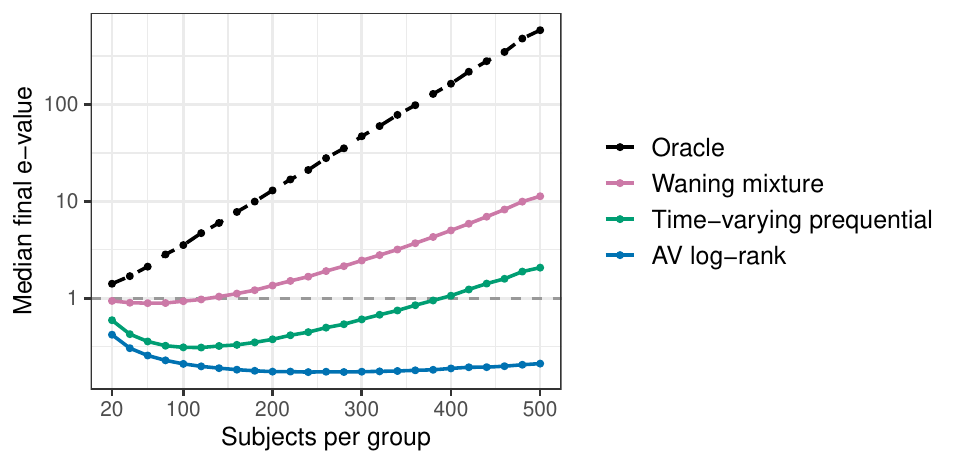}
\caption{Median of the final value $\mathcal{E}_L$ of the test martingales under the waning effect against the number of subjects per group, on a logarithmic scale. The dashed gray line marks the initial value one.}
\label{fig:waning-evidence}
\end{figure}

Figures~\ref{fig:waning-power} and~\ref{fig:waning-evidence} give the rejection rates and the median of the final value $\mathcal{E}_L$, without stopping at a rejection.
At 500 subjects per group the waning mixture, the time-varying prequential test and the anytime-valid log-rank test have a rejection rate of 0.81, against 0.36 for MaxCombo and 0.33 for the log-rank test.
The waning mixture has less power at smaller sample sizes, but it retains the most evidence at the end of follow-up among the tests that do not know the true hazard ratio.

\subsection{Proportional hazards}
\label{s:sim-ph}

The control group has the constant hazard 2, and the treatment halves it:
\begin{equation}
\alpha_1(t)=2,
\qquad
\alpha_2(t)=1,
\qquad
\theta(t)=0.5.
\end{equation}
The survival functions are $S_1(t)=e^{-2t}$ and $S_2(t)=e^{-t}$, with $S_1(1)=0.14$ and $S_2(1)=0.37$.

About 72\% of the subjects have an event.

We compare the time-varying prequential test, the anytime-valid log-rank test, the log-rank test and MaxCombo of Appendix~\ref{s:sim-delayed}.
Under proportional hazards the anytime-valid log-rank test is the scenario-specific test martingale, so we add no other one.
The oracle uses the true hazard ratio $\theta=0.5$.

\begin{figure}[tb]
\centering
\includegraphics[width=0.85\textwidth]{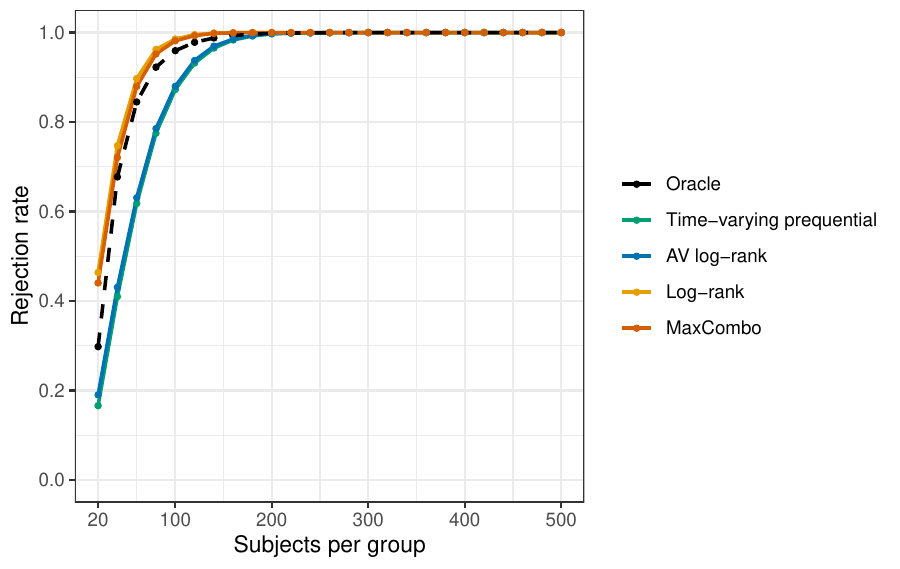}
\caption{Rejection rates under proportional hazards with hazard ratio $\theta=0.5$ against the number of subjects per group. The oracle (dashed black line) uses the true hazard ratio.}
\label{fig:ph-power}
\end{figure}

The log-rank test has the most power under proportional hazards (Figure~\ref{fig:ph-power}).
It reaches power 0.80 at about 47 subjects per group, against about 83 for the anytime-valid log-rank test and 55 for the oracle.
The time-varying prequential test stays within 0.025 of the anytime-valid log-rank test at every sample size.
With stopping at a rejection, the anytime-valid log-rank test uses on average 51\% of the events at 100 subjects per group.

\subsection{Additional scenarios}
\label{s:sim-additional}

We report additional scenarios that differ from the scenarios above.
For every scenario we report the rejection rate and the median of the final value $\mathcal{E}_L$.

\subsubsection{Delayed and waning effects}
\label{s:sim-add-delayed}

We consider four scenarios, each with a constant control hazard:
\begin{itemize}
  \item Scenario~1 is a delayed effect with a weaker effect: control hazard 2, onset $t_0=0.7$ and hazard ratio $\theta^\ast=0.5$ after the onset.
  About 81\% of the subjects have an event.
  \item Scenario~2 is a delayed effect with fewer events: control hazard 1, onset $t_0=0.7$ and hazard ratio $\theta^\ast=0.4$ after the onset.
  About 57\% of the subjects have an event.
  \item Scenario~3 is a delayed effect with an earlier onset: control hazard 2, onset $t_0=0.5$ and hazard ratio $\theta^\ast=0.4$ after the onset.
  About 78\% of the subjects have an event.
  \item Scenario~4 is a gradually waning effect: control hazard 0.5 and hazard ratio $\theta(t)=0.3^{\,1-t/0.5}$ until $t=0.5$, and $\theta(t)=1$ afterwards.
  This is the model \eqref{eq:waning} with $\theta^\ast=0.3$, $t_1=0$ and $t_2=0.5$.
  About 34\% of the subjects have an event.
\end{itemize}
The scenario-specific mixture is the delayed-effect mixture of Appendix~\ref{s:sim-delayed} in scenarios 1 to 3 and the waning mixture of Appendix~\ref{s:sim-waning} in scenario 4.
The other tests are as in Appendix~\ref{s:sim-delayed}.

Tables~\ref{tab:additional} and~\ref{tab:additional-evidence} give the rejection rates and the evidence at the end of follow-up.
In all four scenarios the scenario-specific mixture retains the most evidence among the tests that do not know the true hazard ratio, whereas the median final value of the anytime-valid log-rank test often lies below one.

\begin{table}[ht]
\centering
\small
\setlength{\tabcolsep}{4pt}
\begin{tabular}{rrrrrrrr}
\toprule
Scenario & $n_1$ & Oracle & Mixture & Time-varying & AV log-rank & Log-rank & MaxCombo \\
\midrule
1 & 100 & 0.08 & 0.01 & 0.03 & 0.03 & 0.07 & 0.09 \\
 & 300 & 0.58 & 0.16 & 0.06 & 0.04 & 0.11 & 0.17 \\
 & 500 & 0.81 & 0.42 & 0.12 & 0.04 & 0.16 & 0.27 \\
\addlinespace
2 & 100 & 0.28 & 0.03 & 0.04 & 0.03 & 0.11 & 0.16 \\
 & 300 & 0.83 & 0.41 & 0.16 & 0.05 & 0.22 & 0.40 \\
 & 500 & 0.96 & 0.78 & 0.39 & 0.06 & 0.34 & 0.62 \\
\addlinespace
3 & 100 & 0.65 & 0.17 & 0.10 & 0.04 & 0.21 & 0.34 \\
 & 300 & 0.97 & 0.90 & 0.60 & 0.11 & 0.52 & 0.82 \\
 & 500 & 1.00 & 0.99 & 0.92 & 0.22 & 0.74 & 0.97 \\
\addlinespace
4 & 100 & 0.36 & 0.10 & 0.29 & 0.31 & 0.21 & 0.21 \\
 & 300 & 0.87 & 0.74 & 0.78 & 0.79 & 0.52 & 0.55 \\
 & 500 & 0.97 & 0.96 & 0.95 & 0.96 & 0.75 & 0.79 \\
\bottomrule
\end{tabular}
\caption{Rejection rates in the additional scenarios, for $n_1$ subjects per group. Mixture is the scenario-specific mixture and time-varying is the time-varying prequential test. AV log-rank is the anytime-valid log-rank test.}
\label{tab:additional}
\end{table}

\begin{table}[ht]
\centering
\small
\setlength{\tabcolsep}{4pt}
\begin{tabular}{rrrrrr}
\toprule
Scenario & $n_1$ & Oracle & Mixture & Time-varying & AV log-rank \\
\midrule
1 & 100 & 2.5 & 0.90 & 0.15 & 0.13 \\
 & 300 & 16 & 2.0 & 0.16 & 0.083 \\
 & 500 & 108 & 7.3 & 0.32 & 0.074 \\
\addlinespace
2 & 100 & 5.1 & 1.2 & 0.24 & 0.17 \\
 & 300 & 139 & 8.2 & 0.68 & 0.14 \\
 & 500 & $3.9\times10^{3}$ & 111 & 4.2 & 0.17 \\
\addlinespace
3 & 100 & 25 & 3.2 & 0.53 & 0.20 \\
 & 300 & $1.8\times10^{4}$ & 516 & 23 & 0.44 \\
 & 500 & $1.3\times10^{7}$ & $2.0\times10^{5}$ & $2.9\times10^{3}$ & 1.3 \\
\addlinespace
4 & 100 & 6.4 & 1.5 & 0.57 & 0.30 \\
 & 300 & 248 & 18 & 4.8 & 0.67 \\
 & 500 & $9.7\times10^{3}$ & 366 & 72 & 2.1 \\
\bottomrule
\end{tabular}
\caption{Median of the final value $\mathcal{E}_L$, without stopping at a rejection, in the additional scenarios, for $n_1$ subjects per group. Values above one mean that evidence against $H_0$ remains at the end of the study.}
\label{tab:additional-evidence}
\end{table}

\subsubsection{Crossing hazards}
\label{s:sim-add-crossing}

We consider three crossing scenarios, each with a constant control hazard.
In all three the treatment raises the hazard early and lowers it late, the reverse of the scenario of the main text:
\begin{itemize}
  \item Scenario~1 is a mild crossing: control hazard 1 and hazard ratio $\theta(t)=(0.4/t)^{1/4}$, the Weibull family of Section~\ref{s:crossing} with $t^\ast=0.4$ and $\gamma=1/4$.
  About 62\% of the subjects have an event.
  \item Scenario~2 is an early crossing with many events: control hazard 2 and hazard ratio $\theta(t)=(0.2/t)^{1/4}$, the Weibull family with $t^\ast=0.2$ and $\gamma=1/4$.
  About 82\% of the subjects have an event.
  \item Scenario~3 is an abrupt crossing: control hazard 1 and hazard ratio $\theta(t)=1.5$ before $t=0.4$ and $\theta(t)=0.5$ afterwards.
  The crossing mixture is misspecified here, because it assumes the Weibull family.
  About 59\% of the subjects have an event.
\end{itemize}
The other tests are as in Appendix~\ref{s:sim-delayed}.

Tables~\ref{tab:additional-crossing} and~\ref{tab:additional-crossing-evidence} give the rejection rates and the evidence at the end of follow-up.
The time-varying prequential test has at least as much power as the classical tests in all three scenarios.
The crossing mixture retains the most evidence in scenarios 1 and 2, and the time-varying prequential test in scenario 3.
The median final value of the anytime-valid log-rank test lies below one in all three scenarios.

\begin{table}[ht]
\centering
\small
\setlength{\tabcolsep}{4pt}
\begin{tabular}{rrrrrrrr}
\toprule
Scenario & $n_1$ & Oracle & Mixture & Time-varying & AV log-rank & Log-rank & MaxCombo \\
\midrule
1 & 100 & 0.38 & 0.24 & 0.29 & 0.29 & 0.13 & 0.17 \\
 & 300 & 0.88 & 0.64 & 0.76 & 0.77 & 0.28 & 0.45 \\
 & 500 & 0.97 & 0.87 & 0.94 & 0.94 & 0.43 & 0.69 \\
\addlinespace
2 & 100 & 0.50 & 0.26 & 0.30 & 0.29 & 0.06 & 0.18 \\
 & 300 & 0.93 & 0.70 & 0.78 & 0.76 & 0.07 & 0.47 \\
 & 500 & 0.99 & 0.91 & 0.95 & 0.94 & 0.08 & 0.73 \\
\addlinespace
3 & 100 & 0.74 & 0.13 & 0.24 & 0.18 & 0.06 & 0.19 \\
 & 300 & 0.99 & 0.42 & 0.79 & 0.55 & 0.06 & 0.49 \\
 & 500 & 1.00 & 0.75 & 0.98 & 0.82 & 0.07 & 0.76 \\
\bottomrule
\end{tabular}
\caption{Rejection rates in the additional crossing scenarios, for $n_1$ subjects per group. Mixture is the crossing mixture and time-varying is the time-varying prequential test.}
\label{tab:additional-crossing}
\end{table}

\begin{table}[ht]
\centering
\small
\setlength{\tabcolsep}{4pt}
\begin{tabular}{rrrrrr}
\toprule
Scenario & $n_1$ & Oracle & Mixture & Time-varying & AV log-rank \\
\midrule
1 & 100 & 6.5 & 0.45 & 0.30 & 0.17 \\
 & 300 & 281 & 11 & 1.6 & 0.17 \\
 & 500 & $1.2\times10^{4}$ & 346 & 16 & 0.25 \\
\addlinespace
2 & 100 & 11 & 0.44 & 0.27 & 0.12 \\
 & 300 & $1.2\times10^{3}$ & 21 & 1.9 & 0.074 \\
 & 500 & $1.3\times10^{5}$ & $1.8\times10^{3}$ & 30 & 0.059 \\
\addlinespace
3 & 100 & 49 & 0.41 & 0.82 & 0.15 \\
 & 300 & $1.1\times10^{5}$ & 5.2 & 75 & 0.086 \\
 & 500 & $2.6\times10^{8}$ & 109 & $2.0\times10^{4}$ & 0.067 \\
\bottomrule
\end{tabular}
\caption{Median of the final value $\mathcal{E}_L$, without stopping at a rejection, in the additional crossing scenarios, for $n_1$ subjects per group. Values above one mean that evidence against $H_0$ remains at the end of the study.}
\label{tab:additional-crossing-evidence}
\end{table}

\subsubsection{Proportional hazards}
\label{s:sim-add-ph}

We consider four scenarios with the hazard ratio $\theta=0.6$, which vary the design of Appendix~\ref{s:sim-ph}.
The event times in the control group are Weibull with cumulative hazard $c\,t^k$, and the treatment multiplies the hazard by $\theta$:
\begin{itemize}
  \item Scenario~1 has few events: $c=0.5$ and $k=1$.
  About 31\% of the subjects have an event.
  \item Scenario~2 has a decreasing baseline hazard: $c=2$ and $k=1/2$.
  About 77\% of the subjects have an event.
  \item Scenario~3 has unequal allocation: $c=2$ and $k=1$, with twice as many subjects in the treatment group.
  About 73\% of the subjects have an event.
  \item Scenario~4 has unequal dropout: $c=2$ and $k=1$, with the dropout rate 1 in the treatment group.
  About 66\% of the subjects have an event.
\end{itemize}
The tests are as in Appendix~\ref{s:sim-ph}.

Tables~\ref{tab:additional-ph} and~\ref{tab:additional-ph-evidence} give the rejection rates and the evidence at the end of follow-up.
The log-rank test has the most power in all four scenarios, and the time-varying prequential test stays within 0.03 of the anytime-valid log-rank test.

\begin{table}[ht]
\centering
\small
\setlength{\tabcolsep}{4pt}
\begin{tabular}{rrrrrrr}
\toprule
Scenario & $n_1$ & Oracle & Time-varying & AV log-rank & Log-rank & MaxCombo \\
\midrule
1 & 100 & 0.40 & 0.23 & 0.24 & 0.51 & 0.49 \\
 & 200 & 0.76 & 0.48 & 0.49 & 0.81 & 0.79 \\
 & 400 & 0.95 & 0.83 & 0.84 & 0.98 & 0.97 \\
\addlinespace
2 & 100 & 0.84 & 0.59 & 0.59 & 0.89 & 0.87 \\
 & 200 & 0.97 & 0.92 & 0.92 & 0.99 & 0.99 \\
 & 400 & 1.00 & 1.00 & 1.00 & 1.00 & 1.00 \\
\addlinespace
3 & 100 & 0.91 & 0.71 & 0.74 & 0.96 & 0.95 \\
 & 200 & 0.99 & 0.97 & 0.98 & 1.00 & 1.00 \\
 & 400 & 1.00 & 1.00 & 1.00 & 1.00 & 1.00 \\
\addlinespace
4 & 100 & 0.77 & 0.50 & 0.51 & 0.82 & 0.79 \\
 & 200 & 0.96 & 0.85 & 0.86 & 0.98 & 0.98 \\
 & 400 & 1.00 & 0.99 & 1.00 & 1.00 & 1.00 \\
\bottomrule
\end{tabular}
\caption{Rejection rates in the additional proportional-hazards scenarios, for $n_1$ subjects in the control group. Time-varying is the time-varying prequential test.}
\label{tab:additional-ph}
\end{table}

\begin{table}[ht]
\centering
\small
\setlength{\tabcolsep}{4pt}
\begin{tabular}{rrrrr}
\toprule
Scenario & $n_1$ & Oracle & Time-varying & AV log-rank \\
\midrule
1 & 100 & 7.3 & 1.0 & 1.1 \\
 & 200 & 54 & 4.8 & 5.8 \\
 & 400 & $3.0\times10^{3}$ & 172 & 229 \\
\addlinespace
2 & 100 & 136 & 11 & 13 \\
 & 200 & $1.9\times10^{4}$ & $1.0\times10^{3}$ & $1.3\times10^{3}$ \\
 & 400 & $3.6\times10^{8}$ & $1.4\times10^{7}$ & $1.7\times10^{7}$ \\
\addlinespace
3 & 100 & 566 & 37 & 50 \\
 & 200 & $3.2\times10^{5}$ & $1.4\times10^{4}$ & $2.0\times10^{4}$ \\
 & 400 & $1.0\times10^{11}$ & $3.2\times10^{9}$ & $4.5\times10^{9}$ \\
\addlinespace
4 & 100 & 64 & 5.9 & 6.9 \\
 & 200 & $4.0\times10^{3}$ & 242 & 303 \\
 & 400 & $1.7\times10^{7}$ & $7.1\times10^{5}$ & $9.1\times10^{5}$ \\
\bottomrule
\end{tabular}
\caption{Median of the final value $\mathcal{E}_L$, without stopping at a rejection, in the additional proportional-hazards scenarios, for $n_1$ subjects in the control group. Values above one mean that evidence against $H_0$ remains at the end of the study.}
\label{tab:additional-ph-evidence}
\end{table}

\subsection{Comparison of hazard-ratio estimators}
\label{s:sim-estimators}

We compare the time-varying prequential test with plug-in tests based on classical estimators of a time-varying hazard ratio.
Each test plugs a predictable estimate $\widehat{\theta}(t)$ into the oracle weight \eqref{eq:oracle-app}.
The tests differ only in this estimate.
We consider six classical estimators:
\begin{itemize}
  \item RH: the ratio of the kernel estimates of the two hazards~\citep{ramlau1983smoothing}, with the one-sided kernel $e^{-x/h}$ and the shrinkage constant $a/R(t)$;
  \item LPL: the local partial likelihood estimate~\citep{cai2003local,tian2005cox} with the same kernel;
  \item Log~$t$: the Cox model with $\log\theta(t)=\beta_0+\beta_1\log t$~\citep{cox1972regression,grambsch1994proportional};
  \item PC: the Cox model with a piecewise-constant hazard ratio~\citep{murphy1991time} and cut points at $L/4$, $L/2$ and $3L/4$;
  \item RP: the flexible parametric model of \citet{royston2002flexible} with three degrees of freedom for the baseline hazard and two for the time-varying effect;
  \item MW: the ratio of the kernel estimates of the two hazards of \citet{muller1994hazard}, with boundary kernels and local bandwidths.
\end{itemize}
The shrinkage constant $a/R(t)$ puts RH on the scale of our estimate, and the two estimates coincide when $R$ is constant.
RH and LPL use the widths in $\mathcal{H}$, and we average their test martingales over the widths as for our estimate.
We fit LPL, log~$t$ and PC by the partial likelihood.
We fit RP with the R package \texttt{rstpm2} and MW with the R package \texttt{muhaz}, both with their default settings.

We update our estimate and RH at every event.
The other estimators need a new fit for every update.
We refit them at the times $L/50,2L/50,\ldots,49L/50$, and each fit applies until the next refit.
A refitted estimator uses $\widehat{\theta}(t)=1$, and hence the weight zero, before each group has 10 events and after a failed fit.
To isolate the effect of the refits, we also report our estimate with the same refit times.

We use the four scenarios of Appendices~\ref{s:sim-delayed}--\ref{s:sim-ph}: a delayed effect, crossing hazards, a waning effect and proportional hazards.
We simulate 1000 trials per scenario with 100, 300, 500 and 1000 subjects per group.
We monitor the test martingales continuously at the level $\alpha=0.05$.
The Monte Carlo standard error of a rejection rate is at most 0.016.
Table~\ref{tab:preq-power} gives the rejection rates and Table~\ref{tab:preq-time} the computation times.
Tables~\ref{tab:preq-a} and~\ref{tab:preq-h} show the effect of the shrinkage constant $a$ and of the widths in $\mathcal{H}$ on our estimate.
MW failed in at most 5\% of the refits and RP in at most 0.3\%.
The other fits never failed.

Our estimate performs well in all four scenarios (Table~\ref{tab:preq-power}).
Under proportional hazards our estimate, RH, LPL and PC have almost the same rejection rates.
Log~$t$, RP and MW lose power at 100 subjects per group.
Under crossing hazards and the waning effect our estimate and RH have by far the highest rejection rates.
Much of the evidence in these two scenarios comes from the first events.
Our estimate uses the evidence from the first event onward, and the shrinkage constant keeps the early weights small.
The refitted estimators wait for 10 events per group and miss part of this evidence.
Under the delayed effect LPL has the highest rejection rate, with 0.40 against 0.30 for our estimate at 500 subjects per group.
RH matches our estimate in every scenario.
MW has the lowest rejection rates overall.
It estimates both hazards at the right end of the data, where a kernel estimate has a large variance.
The refit times cost our estimate power under crossing hazards and the waning effect, but they increase its power under the delayed effect.

Our estimate and RH need a few milliseconds per trial (Table~\ref{tab:preq-time}).
LPL needs about 80 times as long, and RP and MW between 450 and 1300 times as long.
These estimators are refitted only 49 times per trial, so an update at every event would widen the gap further.

A larger shrinkage constant increases the power under proportional hazards and the delayed effect (Table~\ref{tab:preq-a}).
It costs power under crossing hazards and the waning effect at 100 subjects per group.
The value $a=1/2$ is a compromise between these scenarios.
The widths matter only under the delayed effect (Table~\ref{tab:preq-h}).
There the small widths $Ln^{-1/3}$ and $L/12$ have the highest power.
The average over the grid stays at most 0.09 below the best single width in every scenario.
The best width is unknown in practice, and the average protects against a poor choice.

The results of Appendices~\ref{s:preq-consistency} and~\ref{s:power-preq} are asymptotic and do not guarantee good performance in finite samples.
The simulations show that the estimate also performs well at moderate sample sizes, with a computation time that is negligible in practice.

\begin{table}[ht]
\centering
\small
\setlength{\tabcolsep}{4pt}
\begin{tabular}{lrrrrrrrrr}
\toprule
Scenario & $n_1$ & Ours & RH & LPL & Log $t$ & PC & RP & MW & Ours, refits \\
\midrule
Delayed & 100 & 0.05 & 0.05 & 0.05 & 0.04 & 0.04 & 0.04 & 0.03 & 0.05 \\
 & 300 & 0.12 & 0.13 & 0.16 & 0.05 & 0.10 & 0.06 & 0.05 & 0.13 \\
 & 500 & 0.30 & 0.33 & 0.40 & 0.08 & 0.28 & 0.09 & 0.05 & 0.38 \\
 & 1000 & 0.77 & 0.79 & 0.82 & 0.15 & 0.69 & 0.20 & 0.06 & 0.81 \\
\addlinespace
Crossing & 100 & 0.43 & 0.43 & 0.06 & 0.06 & 0.06 & 0.06 & 0.05 & 0.39 \\
 & 300 & 0.92 & 0.92 & 0.44 & 0.37 & 0.43 & 0.34 & 0.23 & 0.84 \\
 & 500 & 0.99 & 0.99 & 0.73 & 0.69 & 0.69 & 0.68 & 0.41 & 0.94 \\
 & 1000 & 1.00 & 1.00 & 0.94 & 0.96 & 0.91 & 0.94 & 0.73 & 0.99 \\
\addlinespace
Waning & 100 & 0.17 & 0.17 & 0.01 & 0.02 & 0.01 & 0.03 & 0.04 & 0.16 \\
 & 300 & 0.58 & 0.58 & 0.12 & 0.12 & 0.12 & 0.12 & 0.10 & 0.56 \\
 & 500 & 0.81 & 0.81 & 0.54 & 0.46 & 0.55 & 0.46 & 0.35 & 0.79 \\
 & 1000 & 0.99 & 0.99 & 0.96 & 0.92 & 0.96 & 0.89 & 0.75 & 0.99 \\
\addlinespace
Proportional & 100 & 0.88 & 0.87 & 0.84 & 0.76 & 0.85 & 0.72 & 0.42 & 0.87 \\
 & 300 & 1.00 & 1.00 & 1.00 & 1.00 & 1.00 & 0.99 & 0.77 & 1.00 \\
 & 500 & 1.00 & 1.00 & 1.00 & 1.00 & 1.00 & 0.99 & 0.90 & 1.00 \\
 & 1000 & 1.00 & 1.00 & 1.00 & 1.00 & 1.00 & 1.00 & 0.99 & 1.00 \\
\bottomrule
\end{tabular}
\caption{Rejection rates of the plug-in tests for $n_1$ subjects per group. Ours is the time-varying prequential test. RH, LPL, log~$t$, PC, RP and MW are the classical estimators of Appendix~\ref{s:sim-estimators}. Ours, refits uses our estimate with the refit times of the classical estimators.}
\label{tab:preq-power}
\end{table}

\begin{table}[ht]
\centering
\small
\setlength{\tabcolsep}{4pt}
\begin{tabular}{rrrrrrrr}
\toprule
$n_1$ & Ours & RH & LPL & Log $t$ & PC & RP & MW \\
\midrule
100 & 1.1 & 0.7 & 91.6 & 36.2 & 36.1 & 1247 & 496 \\
300 & 1.5 & 1.1 & 141 & 51.8 & 49.7 & 1914 & 1338 \\
500 & 1.9 & 1.4 & 165 & 59.3 & 53.3 & 2292 & 2064 \\
1000 & 2.9 & 2.4 & 217 & 73.6 & 58.0 & 2977 & 3713 \\
\bottomrule
\end{tabular}
\caption{Computation time per trial in milliseconds for $n_1$ subjects per group, averaged over the four scenarios. For our estimate and RH the time covers an update at every event for the five widths in $\mathcal{H}$. For the other estimators it covers the 49 refits, for LPL at the five widths. All times are wall-clock times on the same compute node.}
\label{tab:preq-time}
\end{table}

\begin{table}[ht]
\centering
\small
\setlength{\tabcolsep}{4pt}
\begin{tabular}{lrrrrrr}
\toprule
Scenario & $n_1$ & $a=0.1$ & $a=0.25$ & $a=0.5$ & $a=1$ & $a=2$ \\
\midrule
Delayed & 100 & 0.05 & 0.04 & 0.05 & 0.04 & 0.03 \\
 & 300 & 0.10 & 0.11 & 0.12 & 0.12 & 0.11 \\
 & 500 & 0.23 & 0.27 & 0.30 & 0.33 & 0.33 \\
 & 1000 & 0.69 & 0.74 & 0.77 & 0.80 & 0.81 \\
\addlinespace
Crossing & 100 & 0.42 & 0.42 & 0.43 & 0.39 & 0.31 \\
 & 300 & 0.88 & 0.91 & 0.92 & 0.92 & 0.92 \\
 & 500 & 0.99 & 0.99 & 0.99 & 1.00 & 1.00 \\
 & 1000 & 1.00 & 1.00 & 1.00 & 1.00 & 1.00 \\
\addlinespace
Waning & 100 & 0.18 & 0.17 & 0.17 & 0.13 & 0.08 \\
 & 300 & 0.50 & 0.56 & 0.58 & 0.59 & 0.56 \\
 & 500 & 0.72 & 0.77 & 0.81 & 0.82 & 0.82 \\
 & 1000 & 0.98 & 0.98 & 0.99 & 0.99 & 1.00 \\
\addlinespace
Proportional & 100 & 0.79 & 0.85 & 0.88 & 0.89 & 0.90 \\
 & 300 & 1.00 & 1.00 & 1.00 & 1.00 & 1.00 \\
 & 500 & 1.00 & 1.00 & 1.00 & 1.00 & 1.00 \\
 & 1000 & 1.00 & 1.00 & 1.00 & 1.00 & 1.00 \\
\bottomrule
\end{tabular}
\caption{Rejection rates of the time-varying prequential test for $n_1$ subjects per group and five values of the shrinkage constant $a$. The other tests use $a=0.5$.}
\label{tab:preq-a}
\end{table}

\begin{table}[ht]
\centering
\small
\setlength{\tabcolsep}{4pt}
\begin{tabular}{lrrrrrrr}
\toprule
Scenario & $n_1$ & $Ln^{-1/3}$ & $L/12$ & $L/6$ & $L/3$ & $\infty$ & Average \\
\midrule
Delayed & 100 & 0.05 & 0.06 & 0.05 & 0.04 & 0.04 & 0.05 \\
 & 300 & 0.13 & 0.15 & 0.10 & 0.06 & 0.05 & 0.12 \\
 & 500 & 0.37 & 0.39 & 0.21 & 0.08 & 0.04 & 0.30 \\
 & 1000 & 0.84 & 0.84 & 0.65 & 0.23 & 0.05 & 0.77 \\
\addlinespace
Crossing & 100 & 0.42 & 0.42 & 0.42 & 0.42 & 0.42 & 0.43 \\
 & 300 & 0.93 & 0.92 & 0.92 & 0.91 & 0.91 & 0.92 \\
 & 500 & 1.00 & 0.99 & 1.00 & 0.99 & 0.99 & 0.99 \\
 & 1000 & 1.00 & 1.00 & 1.00 & 1.00 & 1.00 & 1.00 \\
\addlinespace
Waning & 100 & 0.17 & 0.16 & 0.17 & 0.17 & 0.18 & 0.17 \\
 & 300 & 0.59 & 0.58 & 0.58 & 0.58 & 0.58 & 0.58 \\
 & 500 & 0.80 & 0.80 & 0.81 & 0.81 & 0.81 & 0.81 \\
 & 1000 & 0.99 & 0.99 & 0.99 & 0.99 & 0.99 & 0.99 \\
\addlinespace
Proportional & 100 & 0.88 & 0.85 & 0.88 & 0.88 & 0.88 & 0.88 \\
 & 300 & 1.00 & 1.00 & 1.00 & 1.00 & 1.00 & 1.00 \\
 & 500 & 1.00 & 1.00 & 1.00 & 1.00 & 1.00 & 1.00 \\
 & 1000 & 1.00 & 1.00 & 1.00 & 1.00 & 1.00 & 1.00 \\
\bottomrule
\end{tabular}
\caption{Rejection rates of the plug-in test with our estimate for $n_1$ subjects per group, for each width in $\mathcal{H}$ and for the average over the widths. Here $n$ in $Ln^{-1/3}$ is the total sample size.}
\label{tab:preq-h}
\end{table}

\clearpage

\end{document}